\documentclass[11pt,letterpaper]{article}

\usepackage[utf8]{inputenc}
\usepackage[T1]{fontenc}
\usepackage{microtype}

\usepackage[margin=1in]{geometry}
\usepackage{mathtools}
\usepackage{amsthm}
\ifdefined\newcounteralias\else
  \usepackage{thmtools}
\fi

\usepackage{amssymb}
\usepackage{bm,dsfont}
\usepackage{csquotes}

\usepackage{xcolor}

\usepackage{enumitem}

\usepackage[small]{caption}
\usepackage{subcaption}
\usepackage{tikz}
\usetikzlibrary{decorations.pathreplacing}
\usepackage{pgfplots}
\pgfplotsset{compat=newest}

\usepackage{booktabs,tabularx}
\usepackage[para]{threeparttable}

\usepackage[ruled,linesnumbered,noline]{algorithm2e}

\usepackage{array}

\usepackage[skip=5pt plus 3pt minus 1pt,parfill=0pt]{parskip}
\makeatletter
\def\thm@space@setup{%
  \thm@preskip=\parskip \thm@postskip=0pt
}
\makeatother

\usepackage[
 backend=biber,
 style=alphabetic,
 citetracker,
 hyperref=auto,
 maxcitenames=10, 
 minalphanames=3,
 maxalphanames=4,
 sortcites=true, 
 sorting=ynt,    
 maxbibnames=12, 
 date=year,      
 isbn=false,     
 url=false,      
 doi=false,      
 eprint=false,   
]{biblatex}
\newbibmacro{string+doiurl}[1]{%
  \iffieldundef{doi}{%
    \iffieldundef{url}{%
      #1
    }{%
      \href{\thefield{url}}{#1}%
    }%
  }{%
    \href{http://dx.doi.org/\thefield{doi}}{#1}%
  }%
}

\renewbibmacro*{volume+number+eid}{%
  \printfield{volume}%
  \setunit*{\adddot}%
  \printfield{number}}

\newbibmacro*{eid-or-pages}{%
  \iffieldundef{eid}
    {\printfield{pages}}%
    {\printfield{eid}}}

\renewbibmacro*{note+pages}{%
  \printfield{note}%
  \setunit{\bibpagespunct}%
  \usebibmacro{eid-or-pages}%
  \newunit}

\renewbibmacro*{chapter+pages}{%
  \printfield{chapter}%
  \setunit{\bibpagespunct}%
  \usebibmacro{eid-or-pages}%
  \newunit}

\AtEveryCitekey{%
  \ifciteseen
    {\defcounter{maxnames}{2}}
    {}%
}

\DeclareFieldFormat%
[article,inbook,incollection,inproceedings,patent,thesis,unpublished]
  {title}{\usebibmacro{string+doiurl}{#1}}

\usepackage[colorlinks]{hyperref}
\hypersetup{citecolor=green!60!black,linkcolor=blue!60!black,urlcolor=blue!60!black}
\usepackage[capitalize, noabbrev,nameinlink]{cleveref}
\crefname{property}{Property}{Properties}
\crefname{condition}{Condition}{Conditions}
\Crefname{condition}{Condition}{Conditions}
\usepackage{xurl}
\hypersetup{breaklinks=true}

\usepackage{xspace}

\newtheorem{theorem}{Theorem}
\newtheorem{lemma}[theorem]{Lemma}
\newtheorem{proposition}[theorem]{Proposition}
\newtheorem{fact}[theorem]{Fact}

\newtheorem{observation}[theorem]{Observation}
\newtheorem{corollary}[theorem]{Corollary}
\theoremstyle{remark}

\theoremstyle{definition}
\newtheorem{definition}[theorem]{Definition}
\theoremstyle{plain}
\crefname{fact}{Fact}{Facts}
\Crefname{fact}{Fact}{Facts}
\crefname{observation}{Observation}{Observations}
\Crefname{observation}{Observation}{Observations}
\crefname{claim}{Claim}{Claims}
\Crefname{claim}{Claim}{Claims}

\DeclarePairedDelimiter\ceil{\lceil}{\rceil}
\DeclarePairedDelimiter\floor{\lfloor}{\rfloor}
\DeclarePairedDelimiter{\abs}{\lvert}{\rvert}

\newcommand{\RR}{\mathbb{R}}

\newcommand{\ex}{\mathbb{E}}

\newcommand{\ones}{\ensuremath{\mathds{1}}}

\newcommand{\psp}{\relax\ifmmode{\mathrm{PSP}}\else PSP\xspace\fi}

\newcommand{\ALG}{{\mathrm{ALG}}}

\newcommand{\pf}{\mathrm{PF}\xspace}

\newcommand{\OPT}{{\mathrm{OPT}}}
\newcommand{\CPA}{{\mathrm{CPA}}}
\newcommand{\LAPS}{{\mathrm{LAPS}}}
\newcommand{\WRPS}{{\mathrm{WRPS}}}

\newcommand{\dd}{\,\mathrm{d}}

\newcommand{\cP}{\mathcal{P}}

\newcommand{\cQ}{\mathcal{Q}}

\newcommand{\eps}{\varepsilon}
\newcommand{\In}{\mathsf{Inc}}
\newcommand{\Ex}{\mathsf{Ex}}

\definecolor{bluegreen}{HTML}{33615E}
\definecolor{lime}{HTML}{56A778}
\definecolor{yellow}{HTML}{E5CB6D}
\definecolor{orange}{HTML}{FB8318}
\definecolor{lightred}{HTML}{DD6143}

\definecolor{job1}{HTML}{A6CEE3}
\definecolor{job2}{HTML}{1F78B4}
\definecolor{job5}{HTML}{B2DF8A}
\definecolor{job6}{HTML}{33A02C}
\definecolor{job3}{HTML}{FB9A99}
\definecolor{job4}{HTML}{E31A1C}

\definecolor{col1}{HTML}{56b3e9}
\definecolor{col2}{HTML}{e69f00}
\definecolor{col3}{HTML}{009e74}
\definecolor{col4}{HTML}{cc79a7}
\definecolor{col5}{HTML}{d55e00}
\definecolor{col6}{HTML}{0071b2}

\usepackage[colorinlistoftodos,prependcaption,textsize=scriptsize]{todonotes}

\title{Nonclairvoyant Polytope Scheduling via Monotone Prices}
\author{%
  Sven Jäger\thanks{Institut für Mathematik, Technische Universität Berlin, Germany (\texttt{jaeger@tu-berlin.de}). }
  \and
  Alexander Lindermayr\thanks{Institut für Mathematik, Technische Universität Berlin, Germany (\texttt{alexander.lindermayr@tu-berlin.de}). }
  \and
  Bart Zondervan\thanks{Faculty of Mathematics and Computer Science, University of Bremen, Germany (\texttt{bart@uni-bremen.de}).}
}
\date{}

\bibliography{literature}

\begin{document}

\maketitle

\begin{abstract}
We study nonclairvoyant online algorithms for the polytope scheduling problem (PSP) that minimize total weighted flow time.
In this problem, the scheduler allocates processing rates from a packing polytope at every time.
When a job is released, the scheduler learns its weight and resource requirements, but it learns its processing requirement only when the job completes.
Even on a single machine, a constant competitive ratio requires the nonclairvoyant scheduler to have a higher speed than the optimal schedule.
We aim to achieve the smallest possible speed, ideally with a \emph{scalable} algorithm, which is~$O_\eps(1)$-competitive at speed~$1+\eps$ for every~$\eps>0$.
The main general-purpose algorithm is Proportional Fairness, which is not scalable, since it needs speed at least~$2$, even on a single machine.

We develop a framework that designs and analyzes algorithms for any polytope by means of \emph{prices}.
The scheduler sells processing to the active jobs, where no job pays more than its weight per unit of time, and it buys the resources.
We show that if the prices are \emph{monotone}, that is, the price of a job never increases while the job is active, then a schedule is $O(1)$-competitive whenever it is \emph{profitable} at every time:
its income from the jobs exceeds its expenses for the resources by a constant fraction of the total weight of the active jobs.
This criterion explains the speed of known algorithms, such as~$2+\eps$ for Proportional Fairness and~$1+\eps$ for Latest Arrival Processor Sharing on a single machine.

The criterion also suggests a novel algorithm, \emph{Capped Price Allocation} (CPA), which allocates the rates that maximize the income at the current prices.
We construct suitable prices for which CPA is scalable on support-submodular polytopes, which include unrelated machines, where a scalable algorithm was known, and polymatroids, where the best known speed was~$2+\eps$.
We also show that the prices on which this guarantee rests can be maintained online only on these polytopes.
For graph scheduling, we improve the speed from~$4+\eps$ to~$2+\eps$, which matches the best known clairvoyant guarantee.
On arbitrary polytopes, if every job appears in at most~$\Delta$ of the~$D$ packing constraints, for a known bound~$\Delta\ge2$, the algorithm is $O(1)$-competitive at speed~$O(\log\Delta)$, and hence~$O(\log D)$ in general.
We complement this with a lower bound of~$\Omega(\sqrt{\log D})$ on the speed of every $O(1)$-competitive online algorithm, even if it is randomized and knows all release dates and processing requirements in advance, so that only the resource requirements of the jobs are revealed online.
\end{abstract}

\thispagestyle{empty}
\newpage
\pagenumbering{arabic}

\section{Introduction}

We study nonclairvoyant online scheduling to minimize total weighted flow time.
Every job~$j$ arrives at its release date~$r_j$ with a weight~$w_j$ and a processing requirement~$p_j$, and its weighted flow time is~$w_j(C_j-r_j)$, where~$C_j$ is the time it completes.
A \emph{nonclairvoyant} scheduler~\cite{MotwaniPT94} learns~$p_j$ only when the job completes.
Even on a single machine, no online scheduler is $O(1)$-competitive~\cite{MotwaniPT94,BansalC09,Lindermayr26}.
We therefore let the algorithm run at speed~$\eta\ge1$ and compare its schedule with an optimal schedule of speed~$1$~\cite{KalyanasundaramP00}.
The goal is a constant competitive algorithm at the smallest possible speed; ideally, it is \emph{scalable}, that is, $(1+\eps)$-speed $O_\eps(1)$-competitive for every~$\eps>0$.

In many systems, such as data centers, jobs need several resources at the same time, for example processors, memory, and network bandwidth~\cite{GhodsiZHKSS10}.
The polytope scheduling problem (\psp) of Im, Kulkarni, and Munagala~\cite{ImKM18} captures this and many other scheduling environments at once.
At every time~$t$, the scheduler chooses rates~$y(t)$ for the \emph{active} jobs, which are released but not yet completed, from a polytope~$\cP=\{y\in\RR^n_{\ge0}\mid By\le\ones\}$ with~$B\in\RR^{D\times n}_{\ge0}$, where~$n$ is the number of jobs.
At speed~$\eta$, job~$j$ then receives~$\eta\cdot y_j(t)$ units of processing per unit of time.
The rows of~$B$ correspond to~$D$ resources of unit capacity, and the column of a job, which describes its resource requirements, is revealed together with its weight when the job arrives.
Special cases of PSP include unrelated machines~\cite{AnandGK12,ImKMP14}, polymatroids, flow routing to a single sink~\cite{Megiddo74}, multidimensional scheduling~\cite{GhodsiZHKSS10}, fractional broadcast scheduling~\cite{BansalKN14,EdmondsP03}, and graph scheduling~\cite{DinitzM20,RohwedderS25,LindermayrLM26,RohwedderS26}; see~\cite{ImKM18,ChenIP25,JLM2026} for an overview.
More generally, the rates may come from a downward-closed convex set that is not a polytope~\cite{ImKM15,ChenIP25};
we mainly work with polytopes, but our framework applies to every compact and downward-closed rate region.

The main general-purpose nonclairvoyant algorithm for \psp is Proportional Fairness (PF)~\cite{KellyMT98,ImKM18}, which chooses the rates that maximize~$\sum_{j\in A(t)}w_j\log y_j$ over the active jobs~$A(t)$.
It is $(2+\eps)$-speed $O(1/\eps)$-competitive on \emph{support-submodular} polytopes, a class that includes polymatroids and unrelated machines~\cite{JagerLZ26}.
However, PF cannot be scalable.
On a single machine, it coincides with Weighted Round Robin, which is not $O(1)$-competitive at any speed below~$2$~\cite{Edmonds00}.

Scalable nonclairvoyant algorithms are known on a single machine, for unit weights~\cite{KalyanasundaramP00,EdmondsP12} and for arbitrary weights~\cite{BansalD07,ChanLL10,BansalKN14}, but they are difficult to generalize~\cite{GuptaIKMP12}.
For unrelated machines, the algorithm SelfishMigrate is scalable~\cite{ImKMP14}, but it lets jobs migrate selfishly between machines that each run a single-machine algorithm, and a general polytope has no such machines.
The analyses of these algorithms use dual fitting~\cite{AnandGK12,Nguyen_2013,ImKMP14} or potential functions~\cite{ImMP11}, whose details have to be tailored to the problem and the algorithm.
For clairvoyant scheduling, Angelopoulos, Lucarelli, and Nguyen~\cite{AngelLN19} developed a general dual-fitting framework for a single machine, and Chen, Im, and Petety~\cite{ChenIP25} showed that gradient descent on the optimum of the remaining instance is scalable for a wide range of problems.
The latter also ask whether there is another nonclairvoyant meta-algorithm besides PF.

A natural candidate for a general analysis is the convex program of PF.
Its dual variables are resource prices at which every active job spends exactly its weight~\cite{KellyMT98,ImKM18}.
However, the price that a job pays for its processing may rise when other jobs arrive, so the prices at one time do not bound what the job pays later, and the duals may lack the structure needed for dual fitting~\cite{ImKMM16MultiClusterPSP}.
A general approach thus needs a different principle, which leads to our first question.
\begin{quote}
    \emph{Is there a common principle that explains why nonclairvoyant algorithms are scalable, and that yields scalable algorithms for broad classes of polytopes?}
\end{quote}
No deterministic nonclairvoyant algorithm can be scalable for all of \psp, since none is $o(\sqrt{\log n})$-speed $O(1)$-competitive~\cite{ImKM18}.
In terms of the number of resources $D$, this is a lower bound of~$\Omega(\sqrt{\log\log\log D})$ on the speed for constant competitiveness.
On the positive side, replacing all constraints by the single constraint~$\sum_j(\max_dB_{dj})y_j\le1$ reduces every polytope to a single machine, but only at speed~$(1+\eps)D$.
Im, Kulkarni, and Munagala~\cite{ImKM18} also ask for lower bounds for clairvoyant algorithms. 
This leads to our second question.
\begin{quote}
    \emph{How much speed does an $O(1)$-competitive algorithm need on arbitrary polytopes, and how much of it is due to nonclairvoyance?}
\end{quote}

\subsection{Our Contribution}

We answer the first question with a framework based on prices.
It leads to a single algorithm that is scalable on all support-submodular polytopes, and we show that the prices on which this guarantee rests can be maintained online on exactly these polytopes.
For the second question, we show that speed~$O(\log D)$ suffices for $O(1)$-competitiveness, compared to~$(1+\eps)D$ before, and that speed~$\Omega(\sqrt{\log D})$ is necessary, compared to~$\Omega(\sqrt{\log\log\log D})$ before.
The lower bound holds even for randomized clairvoyant algorithms, which therefore also need superconstant speed for PSP.

Our main contribution is a framework that reduces the design and the analysis of nonclairvoyant algorithms to a question about \emph{prices}.
Every active job has a price and pays the scheduler its price times its rate, \emph{capped} at its weight per unit of time.
These payments are the \emph{income} of the scheduler.
In turn, the scheduler has to buy all available resources.
The resource prices must not undercut the scheduler, that is, the resources for a unit of processing of a job must cost at least what the scheduler charges for it without the cap.
Among all such resource prices, the scheduler pays those of minimum total cost, and this cost is its \emph{expenses}.

Our main insight is that the balance of income and expenses explains speed.
At speed~$1$, the income never exceeds the expenses, because the rates use at most one unit of every resource, and the resources that a job uses cost at least what the job pays.
At speed~$\eta$, the scheduler delivers~$\eta$ times as much processing for the same payment.
It thus charges less per unit of processing by the factor~$\eta$, which lowers its expenses by the same factor, whereas its income stays the same.
An algorithm that always earns at least a fraction~$1/s$ of its expenses at speed~$1$ therefore makes a profit at every speed above~$s$.
Profit, in turn, explains the competitive ratio.
If the prices are \emph{monotone}, that is, the price of a job never increases while the job is active, then the total profit of a schedule, which is its income minus its expenses over time, is at most the weighted flow time of an optimal schedule with speed~$1$.
A schedule that makes enough profit at every time is therefore competitive.

\begin{theorem}[Framework, informal version of \Cref{thm:framework}]
    \label{thm:framework-informal}
    Suppose that the prices are monotone.
    If, at every time, the income of a feasible schedule exceeds its expenses by at least a fraction~$\delta>0$ of the total active weight, then the schedule is $1/\delta$-competitive for minimizing the total weighted flow time.
\end{theorem}

The theorem holds for every polytope and every feasible schedule, and it serves two purposes.
\begin{itemize}
    \item \textbf{Design.}
    The expenses depend on the prices and the speed, but not on the rates.
    At given prices, an algorithm therefore needs less speed the more it earns, so it should choose its rates to maximize its income.
    \item \textbf{Explanation.}
    Prices reveal how much known algorithms earn, even though these algorithms never compute a price.
    On a single machine, Weighted Round Robin earns at least half of its expenses at speed~$1$, which accounts for its speed of~$2+\eps$.
    Latest Arrival Processor Sharing (LAPS)~\cite{EdmondsP12,ChanLL10,BansalKN14} and Weighted Ranked Processor Sharing (WRPS)~\cite{ImKMP14} favor the most recently released jobs, to which we assign the highest prices.
    At a suitable fraction of these prices, they earn almost all of their expenses at speed~$1$, which makes them scalable.
\end{itemize}

\paragraph{Algorithmic results.}
Our algorithm \emph{Capped Price Allocation} (CPA) follows the design rule and allocates, at every time, rates that maximize the income at the current prices, which is a linear program.
This rule is the same for every polytope, so it remains to maintain good prices online.
Besides being monotone, the prices must satisfy two conditions for some factor~$c\ge1$.
They must be high enough that every set of active jobs could pay for its own waiting if it were served alone and payments were not capped, and low enough that the expenses at speed~$1$ are at most~$c$ times the total weight of the active jobs.
CPA then sells at a small fraction of these prices, which limits the loss caused by the caps, and it is $(1+\eps)c$-speed $O(1/\eps^2)$-competitive for every~$\eps\in(0,1]$ (\Cref{cor:cpa-eps}).

For~$c=1$, CPA is scalable, and we determine exactly which polytopes allow us to maintain such prices online.
A polytope~$\cP$ is \emph{support submodular}~\cite{JagerLZ26} if, for every~$\theta\in\RR^n_{\ge0}$, the maximum of~$\langle\theta,y\rangle$ over the rates~$y\in\cP$ that serve only the jobs in a set~$S$ is a submodular function of~$S$.
We construct prices with~$c=1$ on all support-submodular polytopes, and we show in \Cref{app:support-submodular-necessary} that no online rule for the prices achieves this on all instances of any other polytope.

\begin{theorem}
    \label{thm:main}
    For every~$\eps\in(0,1]$, Capped Price Allocation with suitable online prices is $(1+\eps)$-speed $O(1/\eps^2)$-competitive for minimizing the total weighted flow time on support-submodular polytopes.
\end{theorem}

This gives the first scalable nonclairvoyant algorithm for polymatroids, where the best known speed was~$2+\eps$~\cite{JagerLZ26}.
On unrelated machines, it matches the guarantee of~\cite{ImKMP14} without any machine-specific design.
Support submodularity is strictly weaker than the substitutes condition on the rate polytope under which clairvoyant gradient descent is known to be scalable~\cite{ChenIP25,JagerLZ26}.
Scalability under the substitutes condition therefore does not require clairvoyance, and Capped Price Allocation is a nonclairvoyant meta-algorithm other than PF, as asked for in~\cite{ChenIP25}.

\paragraph{Beyond support submodularity.}
On other polytopes, we construct prices with~$c>1$, and the same algorithm improves the best known guarantees for several classes (\Cref{tab:results}).
\begin{table}[tb]
    \centering
    \small
    \begin{tabular}{@{}llllll@{}}
        \toprule
        & \multicolumn{2}{c}{previous} & \multicolumn{3}{c}{this paper} \\
        \cmidrule(lr){2-3}\cmidrule(l){4-6}
        & speed & ratio & speed & ratio & \\
        \midrule
        support submodular & $2+\eps$ & $O(1/\eps)$~\cite{JagerLZ26} & $\bm{1+\eps}$ & $O(1/\eps^2)$ & \Cref{thm:main} \\
        graph scheduling & $4+\eps$ & $O(1/\eps)$~\cite{JagerLZ26} & $\bm{2+\eps}$ & $O(1/\eps^2)$ & \Cref{cor:flow-time-c-sparse-binary} \\
        $\Delta$-sparse binary & $2(1+\eps)\Delta$ & $O(1/\eps)$~\cite{JagerLZ26} & $\bm{(1+\eps)\Delta}$ & $O(1/\eps^2)$ & \Cref{cor:flow-time-c-sparse-binary} \\
        RS-S, $\rho<1$ & $e+\eps$ & $O(1/\eps^2)$~\cite{ImKM18} & $\bm{(1+\eps)c_\rho}$ & $O(1/\eps^2)$ & \Cref{cor:rs-s-flow-time} \\
        PF-monotone & $e+\eps$ & $O(1/\eps^2)$~\cite{ImKM18} & $e+\eps$ & $\bm{O(1/\eps)}$ & \Cref{cor:monotone-psp-cpa,cor:pf-all} \\
        $\Delta$-sparse & --- & --- & $\bm{O(\log\Delta)}$ & $4$ & \Cref{cor:power-prefix-flow} \\
        arbitrary polytopes & $(1+\eps)D$ & $O_\eps(1)$ & $\bm{O(\log D)}$ & $4$ & \Cref{cor:power-prefix-flow} \\
        \bottomrule
    \end{tabular}
    \caption{Nonclairvoyant guarantees for total weighted flow time.
    The previous bounds are for PF, except for arbitrary polytopes, where the bound follows from the reduction to a single machine.
    In a $\Delta$-sparse polytope, every job uses at most~$\Delta\ge2$ resources, and the polytope is binary if~$B$ is a binary matrix.
    Our bound for $\Delta$-sparse binary polytopes also holds for every polytope between such a polytope and its integer hull, such as the matching polytope of graph scheduling, where~$\Delta=2$.
    For resource scheduling with substitutes (RS-S), the factor~$c_\rho<e$ decreases to~$1$ as the parameter~$\rho$ of the utility functions increases to~$1$.
    Our bound for PF-monotone polytopes holds for all PF-submodular polytopes, which include them (\Cref{subsec:PF-submodular}).
    The speed~$(1+\eps)\Delta$ also suffices for $\Delta$-sparse polytopes that are not binary (\Cref{cor:sparse}).}
    \label{tab:results}
\end{table}
For graph scheduling, where the jobs are the edges of a graph and~$\cP$ is the convex hull of its matchings, we match the speed and, up to constant factors, the competitive ratio of the best known clairvoyant online algorithm~\cite{DinitzM20}.
On \emph{PF-monotone} polytopes~\cite{ImKM18}, where the PF rate of a job never increases when other jobs are added, the competitive ratio at speed~$e+\eps$ is~$O(1/\eps)$ instead of~$O(1/\eps^2)$, both for CPA and for PF itself.
Our results also apply to rate regions that are not polytopes, such as resource scheduling with substitutes (RS-S)~\cite{ImKM18}, where jobs share divisible resources that can replace each other.
There, PF is $O(1)$-competitive at every speed above~$\min\{2c_\rho,e\}$, and CPA at every speed above~$c_\rho$, where the constant~$c_\rho<e$ depends on a parameter~$\rho$ of the utility functions that CPA has to know.

Prices can also be combined.
If a job needs several kinds of resources, each with its own polytope, then we can add up its prices for the different kinds, and the factors~$c$ of the kinds that a job uses add up as well (\Cref{lem:price-intersections}).
For example, if every job needs a machine, as in unrelated machine scheduling, and bandwidth in a network that routes flow to a single sink, then CPA is $O(1/\eps^2)$-competitive at speed~$2(1+\eps)$, independently of the size of the network (\Cref{sec:price-intersections}).

\paragraph{Arbitrary polytopes.}
Our answer to the second question is a pair of bounds on the speed in terms of the number~$D$ of resources.

\begin{theorem}
    \label{thm:general}
    Consider polytopes with~$D\ge2$ resources.
    \begin{enumerate}[label=(\roman*),nosep]
        \item\label{thm:general-upper} Capped Price Allocation with suitable online prices is $O(\log D)$-speed $4$-competitive for minimizing the total weighted flow time.
        \item\label{thm:general-lower} Every $\eta$-speed $\kappa$-competitive online algorithm satisfies~$\kappa \eta^2 = \Omega(\log D)$, so it needs speed~$\Omega(\sqrt{\log D})$ if~$\kappa$ is constant, and it is $\Omega(\log D)$-competitive if~$\eta$ is constant.        
        This holds even for unit weights, a binary matrix~$B$, and randomized algorithms that know all release dates and processing requirements in advance, so that only the resource requirements of the jobs are revealed online.
    \end{enumerate}
\end{theorem}

The upper bound follows from~\Cref{cor:power-prefix-flow}, which is more precise: if every job uses at most~$\Delta$ resources, for a known bound~$\Delta \geq 2$, then Capped Price Allocation is $O(\log \Delta)$-speed $4$-competitive.
The lower bound is~\Cref{cor:speed-lower-bound}, and in terms of the number~$n$ of jobs, the same construction shows that a constant competitive ratio requires speed~$\Omega(\log n / \log\log n)$ (\Cref{sec:lb-proofs}).
At constant speed, a competitive ratio of~$\Omega(\log D)$ was known for deterministic nonclairvoyant algorithms~\cite{ImKM18}.
Since~\ref{thm:general-upper} holds for a nonclairvoyant algorithm and~\ref{thm:general-lower} even for clairvoyant ones, the speeds that the two settings need are at most quadratically apart, up to constant factors.
Whether clairvoyance reduces the necessary speed asymptotically remains open.

\paragraph{Known algorithms.}
The prices that we construct for our algorithm also yield guarantees for known algorithms (\Cref{sec:known-algorithms}).
Whenever prices with a factor~$c$ as above give speed~$(1+\eps)c$ for CPA, the same prices show that PF is $O(1/\eps)$-competitive at speed~$(2+\eps)c$.
The reason is that, at these prices and without scaling them down, PF earns at least half of the total weight of the active jobs by its first-order optimality condition.
In particular, PF is $O(1)$-competitive at speed~$O(\log\Delta)$ on arbitrary polytopes, although it knows neither the prices nor~$\Delta$ (\Cref{cor:pf-all}).
CPA, which uses the prices, in general needs only speed above~$c$ instead of~$2c$.
For support-submodular polytopes, our result for PF recovers the speed and, up to a constant factor, the competitive ratio of~\cite{JagerLZ26}.
Previous analyses of PF on PF-monotone and support-submodular polytopes used potential functions~\cite{ImKM18,JagerLZ26}.
We need neither a potential function nor the dual variables of the convex program of PF.

\subsection{Technical Overview}
\label{sec:overview}

We first explain why profitable schedules are competitive, then how CPA earns enough, and finally how to maintain the prices online.
We write~$A$ for the \emph{active set}, that is, the set of currently active jobs, and we compare all payments with the \emph{active weight}~$w(A)\coloneqq \sum_{j\in A}w_j$, which is the rate at which weighted flow time accrues.

\paragraph{Income, expenses, and profit.}
Every active job~$j$ has a price~$\theta_j\ge0$.
At rate~$y_j$, the job would pay the scheduler~$\theta_jy_j$ per unit of time.
We \emph{cap} this payment at~$w_j$, the cost of waiting for one unit of time.
By any time~$t\ge r_j$, the job has therefore paid at most~$w_j(t-r_j)$, which is its cost of waiting until~$t$.
The \emph{income} of the scheduler is the sum of these payments $\sum_{j\in A} \min\{\theta_jy_j,w_j\}$ per unit of time.

For its \emph{expenses}, the scheduler buys one unit of every resource per unit of time, at the cheapest resource prices that do not undercut its own offer.
At speed~$\eta$, this offer is~$\theta_j/\eta$ for one unit of the processing requirement of job~$j$.
By linear programming duality, the expenses are therefore~$H_\theta(A)/\eta$, where the \emph{value} of a set~$S$ of jobs at prices~$\theta$ is the most that rates serving only jobs in~$S$ can collect without caps, that is,
\begin{equation*}
    H_\theta(S) \coloneqq \max\bigl\{\langle\theta,y\rangle\bigm| y\in\cP,\ y_j=0\text{ for all }j\notin S\bigr\}.
\end{equation*}

The \emph{profit} of the scheduler is its income minus its expenses.
All our upper bounds rest on one fact, namely that the total profit of a schedule over time is at most the weighted flow time~$\OPT$ of an optimal schedule of speed~$1$, provided that the prices are monotone.

\paragraph{Competitive ratio.}
This fact turns a comparison of income and expenses into a competitive ratio.
Suppose that, at every time, the schedule earns at least a fraction~$\lambda$ of its active weight, and that the value of the active set is at most its weight, so that the expenses are at most a fraction~$1/\eta$ of the active weight.
Since the weighted flow time~$\ALG$ of the schedule is its active weight integrated over time, we obtain
\begin{equation*}
    \Bigl(\lambda-\frac1\eta\Bigr)\cdot\ALG \leq \text{total profit} \leq \OPT,
\end{equation*}
so the schedule is $\eta/(\lambda\eta-1)$-competitive at every speed~$\eta>1/\lambda$.
Prices must balance income and expenses, since higher prices can raise both.

\paragraph{Outside options.}
To see why the total profit is at most~$\OPT$, fix a job~$j$ and a time~$t\ge r_j$.
Instead of buying from the scheduler, the job could wait until time~$t$, which costs~$w_j(t-r_j)$, and then buy the resources for its entire processing requirement at the resource prices of time~$t$.
The scheduler never collects more from a job than such an \emph{outside option} costs.
Until time~$t$, the job pays at most~$w_j(t-r_j)$ by the cap.
Afterwards, as long as its price does not rise, it pays the scheduler no more for its remaining processing requirement than the resources for it cost at time~$t$, since the resource prices at~$t$ do not undercut the scheduler's offer.

This is where the prices have to be monotone.
If the price of a job rose later, then its outside option of time~$t$ could be cheaper than the scheduler, unless the resource prices of time~$t$ had anticipated the rise, which depends on arrivals and completions that are not yet known.

An optimal schedule now combines the outside options into a bound.
For every job, we average its outside options over time, weighted by the fraction of the job that the optimal schedule processes at each time~$t$.
The waiting costs then average to at most the weighted flow time of the job in the optimal schedule.
Per unit of time, the jobs together buy the resources for the work that the optimal schedule does at time~$t$, which is at most one unit of every resource, so these resources cost at most the expenses of the scheduler at time~$t$.
Hence the total income is at most~$\OPT$ plus the total expenses.
We give the proof in~\Cref{sec:framework-proof}.
It can also be phrased as dual fitting~\cite{AnandGK12,ImKMP14}, with the outside options as the dual constraints and the total profit as the dual objective.

\paragraph{Capped Price Allocation.}
At every time, CPA allocates rates that serve only active jobs and maximize the income at the current prices, which is a linear program with the caps as constraints.
At almost every time, optimal schedules follow the same rule without caps, for suitable fixed prices that may depend on the entire instance (\Cref{app:offline-prices}).
We replace this knowledge by the caps and by prices that are updated online.
On a single machine, for example, giving the entire machine to a job of highest price maximizes~$\langle\theta,y\rangle$.
A nonclairvoyant scheduler that does so risks keeping many short jobs waiting behind one long job.
The caps counteract this, because as soon as the rate of that job is high enough for it to pay its cap, the scheduler can earn more only by serving other jobs.

We ask for three properties of the prices~$\theta$ of the active set~$A$.
\begin{enumerate}[label=(P\arabic*),ref=P\arabic*,leftmargin=*,nosep]
    \item\label[property]{pp:bounded} They are \emph{bounded}, that is, the value of the active set is at most its weight, $H_\theta(A)\le w(A)$.
    Then the expenses are at most a fraction~$1/\eta$ of the active weight.
    \item\label[property]{pp:monotone} They are \emph{monotone}, that is, the price of a job never increases while the job is active.
    Then the total profit is at most~$\OPT$.
    \item\label[property]{pp:covering} They are \emph{covering}, that is, every set~$S\subseteq A$ has a value of at least its weight, $H_\theta(S)\ge w(S)$.
    Then every set of jobs could pay for its own waiting without caps, which is what lets the algorithm earn a constant fraction of the active weight.
\end{enumerate}
An online rule that maintains such prices under arrivals and completions is a \emph{monotone covering $1$-bounded pricing scheme}.
If the value of the active set is only at most~$c$ times its weight for some~$c\ge1$, then the scheme is \emph{$c$-bounded}, and all guarantees hold with the speed multiplied by~$c$.
For now, we consider~$c=1$.

Covering prices may be too high to be collected in full, because the rates that attain the value of a set may charge single jobs far more than their weight without caps.
The algorithm therefore sells at a \emph{price level}~$\gamma\in(0,1]$, that is, it maximizes its income at the prices~$\gamma\theta$.
This lowers the expenses by the factor~$\gamma$, but the algorithm still earns at least a fraction~$\gamma/(1+\gamma)$ of the active weight.
To see this, let~$S$ be the set of active jobs that do not pay their cap, so that the other active jobs pay~$w(A\setminus S)$.
The caps of the jobs in~$S$ are not tight, so the rates stay feasible if we shift them slightly towards any rates that serve only~$S$.
Since the rates are optimal and the objective is linear, the rates that we shift towards collect no more without caps than the algorithm earns.
Hence the algorithm earns at least~$\gamma\cdot H_\theta(S)$, which is at least~$\gamma\cdot w(S)$ by \cref{pp:covering}.
Both bounds hold for the same income, which is therefore at least
\begin{equation*}
    \max\{w(A\setminus S),\gamma\cdot w(S)\}
    \geq \frac{\gamma}{1+\gamma}\cdot w(A\setminus S)+\frac{1}{1+\gamma}\cdot\gamma\cdot w(S)
    = \frac{\gamma}{1+\gamma}\cdot w(A).
\end{equation*}
By \cref{pp:bounded}, the expenses are at most a fraction~$\gamma/\eta$ of the active weight, so the algorithm is $O(1)$-competitive at every speed above~$1+\gamma$.
A lower price level decreases the required speed, but the guaranteed profit vanishes as~$\gamma$ tends to zero.
For~$\eps\in(0,1]$ and~$\gamma=\eps/2$, the algorithm is $(1+\eps)$-speed $O(1/\eps^2)$-competitive (\Cref{cor:cpa-eps}).

\paragraph{Monotone pricing schemes.}
It remains to construct the prices online.
By \cref{pp:bounded,pp:covering}, the value of the active set equals its weight, and no subset has a value below its weight.
We must maintain this balance without ever raising the price of an active job.

On a single machine, the value of a set is its highest price, and we price every job at the total weight of the active jobs that were released no later than it, where ties are broken in a fixed order.
The last job of a nonempty set~$S\subseteq A$ in this order then has a price of at least~$w(S)$, with equality for~$S=A$.
An arrival does not change the prices of the other jobs, and a completion never raises a price.

These prices follow a rule that makes sense on every polytope, namely that the price of an arriving job raises the value of the active set by exactly its weight.
We use this as the arrival rule and keep the prices of the other jobs.
The rule maintains the balance if the polytope is support submodular, that is, if the set function~$H_\theta$ is submodular for all prices~$\theta$.
Every set then remains covered, because by submodularity, the new job adds at least as much to the value of a subset as to the value of the entire active set.
When a job completes, every set of remaining jobs is still covered, because its value depends only on its own prices, but the value of the remaining active set may now exceed its weight.
We call a set \emph{tight} if its value equals its weight.
We lower the prices of the remaining jobs one at a time, each just until the job belongs to a tight set.
A job that already belongs to a tight set keeps its price, so this set stays tight.
Afterwards, every job lies in a tight set, and since all sets are covered, submodularity implies that the union of two tight sets is tight, so the active set itself is tight.
No active job ever becomes more expensive, so the prices are monotone.

\paragraph{Other polytopes.}
On other polytopes, we construct $c$-bounded pricing schemes with~$c>1$ by extending the single-machine prices in two ways (\Cref{sec:pricing-schemes}).
First, we price every active job at the total weight of the active jobs that were released no later than it and share a resource with it.
These prices give~$c=2$ for graph scheduling and, more generally, $c=\Delta$ for binary constraint matrices in which every job occurs in at most~$\Delta$ resource constraints.
Second, we replace the function~$H_\theta$ in the construction above by another submodular function that certifies coverage, and we price every arriving job such that its marginal contribution to this function on the active set equals its weight.
For arbitrary polytopes, we consider the rates~$2w_j/\theta_j$, at which every job would pay twice its weight without caps.
The function credits every job this amount and deducts a convex charge for the load that the job faces on each resource it uses, and exponential charges give~$c=O(\log\Delta)$.

\subsection{Further Related Work}
\label{sec:related-work}

\paragraph{Prices and duality.}
SelfishMigrate~\cite{ImKMP14} lets every job migrate between unrelated machines to increase its \emph{virtual utility}, which never decreases over time.
On a single machine of unit speed, the virtual utility of a job is the reciprocal of its price in~\Cref{sec:overview}.
For identical machines with precedence constraints, Garg, Gupta, Kumar, and Singla~\cite{GargGKS19} bound the contribution of each time to the dual variable of a job in two ways, by a multiple of its weight and by a multiple of its (virtual) rate times the total weight of the jobs up to this job in a fixed order.
These bounds correspond to the two terms in the minimum that defines our payments.
Our framework turns this minimum into the income of a schedule on an arbitrary polytope, and our algorithm chooses the rates that maximize it.
For clairvoyant scheduling, Chen, Im, and Petety~\cite{ChenIP25} consider a Walrasian market in which the time slots buy the remaining processing requirements, and use it to show that the optimal fractional cost of the remaining instance is supermodular under a substitutes condition.

\paragraph{Flow time without speed augmentation.}
On a single machine with unit weights, processing a job with the shortest remaining processing requirement is optimal~\cite{Schrage68}, whereas the best possible competitive ratio of a randomized nonclairvoyant algorithm is~$\Theta(\log n)$~\cite{MotwaniPT94,BecchettiL04}.
Constant ratios are possible if the scheduler receives an estimate of every processing requirement up to a constant factor on arrival~\cite{AzarLT21,AzarLT22,GuptaKPW26}, if it learns the exact processing requirement of a job once only a constant fraction remains~\cite{GuptaKLSY25}, or if it receives such an estimate at some time while at least a constant fraction remains~\cite{GuptaKLSY27}.
For arbitrary weights, no online algorithm is $O(1)$-competitive, even if it is clairvoyant and randomized~\cite{BansalC09,Lindermayr26}, but there is a clairvoyant $O(\log W)$-competitive algorithm~\cite{BansalD07}, where~$W$ is the ratio of the largest to the smallest weight.
Azar and Touitou~\cite{AzarT18} gave a single algorithm whose competitive ratio is logarithmic in the smallest of~$W$ and the corresponding ratios of the processing requirements and of the densities~$w_j/p_j$.

\paragraph{Flow time with speed augmentation.}
On unrelated machines, a clairvoyant greedy algorithm is $(1+\eps)$-speed $O(1/\eps)$-competitive~\cite{AnandGK12}.
Scalable nonclairvoyant algorithms for unit weights are known for related machines~\cite{GuptaIKMP12}, for jobs with sublinear speedup curves~\cite{EdmondsP12}, and for the $\ell_k$-norms of the flow times~\cite{EdmondsIM11}.
For \psp with~$M$ job types, where feasibility depends only on the total rate of each type, Im, Kulkarni, and Munagala~\cite{ImKM15} gave a $(1+\eps)$-speed $O(M^3/\eps^3)$-competitive nonclairvoyant algorithm.
For jobs that migrate between several clusters, each of which is a PF-monotone polytope, a combination of SelfishMigrate and PF is $(e+\eps)$-speed $O(1/\eps^2)$-competitive~\cite{ImKMM16MultiClusterPSP}.

\subsection{Organization}
After the preliminaries, we develop the framework in~\Cref{sec:framework} and Capped Price Allocation in~\Cref{sec:cpa}.
In~\Cref{sec:pricing-schemes}, we construct the pricing schemes for the classes of~\Cref{tab:results}.
We apply the framework to known algorithms in~\Cref{sec:known-algorithms} and prove the lower bound in~\Cref{sec:speed-lower-bound}.
In~\Cref{app:offline-prices}, we show that fixed prices explain optimal schedules, and in~\Cref{app:support-submodular-necessary}, we show that monotone covering $1$-bounded pricing schemes require support submodularity.

\section{Preliminaries}

An instance of PSP consists of a set of jobs~$J=[n]$ and a rate polytope~$\cP=\{y\in\RR_{\ge 0}^n\mid By\le\ones\}$ where~$B\in\RR_{\ge 0}^{D\times n}$ has no zero columns.
Every job~$j\in J$ has a release date~$r_j\ge0$, a processing requirement~$p_j>0$, and a weight~$w_j>0$, and we write~$w(S)\coloneqq\sum_{j\in S}w_j$ for the weight of a set of jobs~$S\subseteq J$.
The rows of~$B$ correspond to~$D$ resources of unit capacity, and processing job~$j$ at rate~$y_j$ uses~$B_{dj}y_j$ units of resource~$d\in[D]$.
Since~$B$ is nonnegative, $\cP$ is downward-closed, that is, $y\in\cP$ and~$0\le y'\le y$ imply~$y'\in\cP$.
Moreover, since every job uses some resource, its maximum rate~$y_j^{\max}\coloneqq\max_{y\in\cP}y_j=\min_{d : B_{dj}>0}1/B_{dj}$ is positive and finite, so every job admits a positive rate and~$\cP$ is bounded.

A \emph{schedule} with speed~$\eta\ge1$ is a (measurable) function~$\bm y\colon[0,\infty)\to\cP$ that assigns rates~$y(t)$ to the jobs at every time~$t$.
We set a schedule in bold to distinguish it from its rates~$y(t)\in\cP$ at a single time.
The completion time~$C_j$ of job~$j$ is the smallest~$t\ge r_j$ with~$\eta\int_{r_j}^t y_j(s)\dd s\ge p_j$, or~$C_j=\infty$ if there is no such~$t$, and the schedule is \emph{$\eta$-speed feasible} if~$C_j<\infty$ for every~$j\in J$.
Job~$j$ \emph{arrives} at time~$r_j$, \emph{completes} or \emph{departs} at time~$C_j$, and is \emph{active} in between, so the set of active jobs at time~$t$ is~$A(t)\coloneqq\{j\in J\mid r_j\le t<C_j\}$.
The arrivals and departures of the jobs are the \emph{events} of the schedule.
The \emph{weighted flow time} of the schedule is
\begin{equation*}
    \sum_{j\in J}w_j(C_j-r_j) = \int_0^\infty w(A(t))\dd t,
\end{equation*}
so it grows at the rate of the \emph{active weight}~$w(A(t))$.
We denote by~$\OPT$ the infimum of the weighted flow times of all $1$-speed feasible schedules.

An online algorithm chooses the rates~$y(t)$ at every time~$t$ without knowledge of the jobs that arrive after~$t$.
It is \emph{nonclairvoyant} if it learns the weight~$w_j$ and the column~$B_j$ of~$B$ when job~$j$ arrives, but learns the processing requirement~$p_j$ only when the job completes.
For~$\eta\ge1$ and~$\kappa\ge1$, an algorithm is \emph{$\eta$-speed $\kappa$-competitive} if, on every instance, its schedule with speed~$\eta$ is $\eta$-speed feasible and has a weighted flow time of at most~$\kappa\cdot\OPT$.
An algorithm, which may depend on a parameter~$\eps$, is \emph{scalable} if it is $(1+\eps)$-speed $O_\eps(1)$-competitive for every~$\eps>0$.

\section{Framework}
\label{sec:framework}

Our framework analyzes a schedule by means of prices.
The scheduler sells processing to the jobs, at prices that are maintained online, and it buys all available resources.
Its income is what the jobs pay, its expenses are what the resources cost, and its profit is the difference.

\paragraph{Prices.}
\label{sec:prices}
A price vector~$\theta\in\RR^n_{\ge0}$ assigns a price~$\theta_j$ to every job~$j$.
A pricing scheme chooses the prices online and updates them only when a job arrives or completes.

\begin{definition}[Pricing Scheme]
\label{def:pricing-scheme}
A \emph{pricing scheme} maintains, over the course of a schedule, prices~$\theta(t)\in\RR^n_{\ge0}$ for every time~$t\ge0$ such that~$\theta_j(t)=0$ for every job~$j\notin A(t)$.
The prices change only at events, and~$\theta(t)$ depends only on the events up to time~$t$ and on the weights and the columns of~$B$ of the jobs that have arrived by time~$t$.
A pricing scheme is \emph{monotone} if~$\theta_j(s)\le\theta_j(t)$ for every job~$j$ and all~$r_j\le t\le s<C_j$.
\end{definition}

A pricing scheme uses no processing requirements and does not need to know~$n$.
It does use the resource requirements of the jobs that have arrived, and it is designed for a class of polytopes, such as support-submodular or graph scheduling polytopes, so it needs to know which class the instance belongs to.
This is a reasonable assumption, since a scheduler typically knows the structure of its resources.
We write the prices as a vector in~$\RR^n_{\ge0}$ with zero entries outside the active set only to simplify the notation. 
In the rest of this section, $\bm y$ is a schedule with speed~$\eta\ge1$ and active sets~$A(t)$, and~$\theta(t)$ are the prices of a pricing scheme at time~$t$.
We now define the income and the expenses of the schedule.

\paragraph{Income.}
At rate~$y_j$, job~$j$ pays the scheduler~$\theta_jy_j$ per unit of time, up to the rate~$w_j$ at which its weighted flow time accrues.
When~$\theta_jy_j\ge w_j$, processing~$j$ faster leaves its payment unchanged.
For rates~$y\in\cP$ and prices~$\theta\in\RR^n_{\ge0}$, the \emph{income} is
\begin{equation*}
    \In(\theta,y) \coloneqq \sum_{j \in J} \min\{\theta_j y_j, w_j\}.
\end{equation*}
We say that job~$j$ \emph{pays}~$\min\{\theta_jy_j,w_j\}$, that its weight~$w_j$ is its \emph{cap}, and that the rates~$y$ \emph{earn}~$\In(\theta,y)$ at the prices~$\theta$.
The income of the schedule at time~$t$ is~$\In(t)\coloneqq\In(\theta(t),y(t))$.
It depends on the prices and the rates, but not on the speed.

\paragraph{Expenses.}
We measure the \emph{work} on a job in the same units as its processing requirement, so job~$j$ completes after~$p_j$ units of work.
With speed~$\eta$, a job~$j$ that is processed at rate~$y_j$ receives~$\eta y_j$ units of work per unit of time and, without the cap, pays~$\theta_j(t)y_j$ for them.
The \emph{offer} of the scheduler to job~$j$ is thus a price of~$\theta_j(t)/\eta$ per unit of work.

To define the expenses, we keep this offer fixed and ask for the most that a schedule of speed~$1$, such as an optimal one, could collect at it from the active jobs without caps.
This maximum is what all available resources cost at the cheapest resource prices that do not undercut the offer, as we show below.
We define the expenses by the maximum, because it depends only on the rate polytope and not on the inequalities that describe it.

At prices~$\theta\in\RR^n_{\ge0}$, rates~$y\in\cP$ collect~$\langle\theta,y\rangle$ without caps, and we call this amount the \emph{priced rate} of~$y$.
For a set of jobs~$S\subseteq J$, we write~$\cP_S \coloneqq \{y\in\cP\mid y_j=0\text{ for all }j\notin S\}$ for the set of rates that serve only jobs in~$S$.
The \emph{support function}~$H_\theta$ maps every set~$S\subseteq J$ to the maximum priced rate over~$\cP_S$, that is,
\begin{equation*}
    H_\theta(S) \coloneqq \max\{ \langle\theta,y\rangle \mid y\in\cP_S \}.
\end{equation*}
We call~$H_\theta(S)$ the \emph{support value}, or simply the \emph{value}, of the set~$S$ at the prices~$\theta$.
The name refers to the support function of the polytope~$\cP_S$, which we evaluate at~$\theta$.

At speed~$1$, as in the schedules that define~$\OPT$, rates~$y\in\cP$ deliver~$y_j$ units of work to job~$j$ per unit of time.
At the offer of the scheduler, they therefore collect~$\langle\theta(t)/\eta,y\rangle$ without caps.
The \emph{expenses} of the schedule at time~$t$ are the most that rates serving only active jobs collect in this way, that is,
\begin{equation*}
    \Ex(t)
    \coloneqq H_{\theta(t)/\eta}(A(t))
    = \frac1\eta\cdot H_{\theta(t)}(A(t)).
\end{equation*}

The expenses are thus the value of the active set divided by the speed.
For fixed prices and a fixed active set, a higher speed lowers them, because the scheduler delivers more work for the same payment.
Unlike the income, the expenses at time~$t$ do not depend on the rates~$y(t)$.

\paragraph{Resource prices.}
We now show that the expenses are what the resources cost.
For this, we assign a price~$\beta_d\ge0$ to every resource~$d\in[D]$.
Linear programming duality expresses the value of a set by such \emph{resource prices}.

\begin{fact}
    \label{fact:resource-prices}
    For all~$\theta\in\RR^n_{\geq0}$ and~$S\subseteq J$,
    \begin{equation*}
        H_\theta(S)=\min\Bigl\{\sum_{d\in[D]}\beta_d\Bigm| \beta\in\RR^D_{\geq0},\ \sum_{d\in[D]}B_{dj}\beta_d\geq\theta_j\ \text{ for all }j\in S\Bigr\}.
    \end{equation*}
\end{fact}
\begin{proof}
    The value~$H_\theta(S)$ is the optimal value of the LP~$\max\{\sum_{j\in S}\theta_jy_j\mid By\leq \ones,\ y\in \RR_{\geq0}^n\}$.
    This program is feasible and bounded, since~$y=0$ is feasible and~$\cP$ is bounded.
    The claim is strong LP duality, as the minimum is the optimal value of its dual.
\end{proof}

For the set~$A(t)$ and the prices~$\theta(t)/\eta$, \Cref{fact:resource-prices} expresses the expenses by resource prices, namely
\begin{equation}
    \Ex(t) = \min\Bigl\{\sum_{d\in[D]}\beta_d\Bigm| \beta\in\RR^D_{\ge0},\ \sum_{d\in[D]}B_{dj}\beta_d\ge\frac{\theta_j(t)}{\eta}\ \text{ for all }j\in A(t)\Bigr\}.
    \label{eq:expenses-resources}
\end{equation}
The scheduler buys one unit of every resource per unit of time, which costs~$\sum_{d\in[D]}\beta_d$.
At speed~$1$, one unit of work on job~$j$ uses~$B_{dj}$ units of every resource~$d$, so the resources for it cost~$\sum_{d\in[D]}B_{dj}\beta_d$.
The constraints state that the resource prices do not undercut the offer of the scheduler, that is, for no active job~$j$ may these resources cost less than~$\theta_j(t)/\eta$.
Among all such resource prices, the scheduler pays those of minimum total cost.
For every time~$t$, we fix resource prices~$\beta(t)$ that attain the minimum in the dual program of~$\Ex(t)$ and call them the \emph{resource prices of time~$t$}, where we choose the same ones between two consecutive events.
We use resource prices only to interpret the expenses and to explain the proof in~\Cref{sec:framework-proof}.

\paragraph{The framework.}
The \emph{profit} of the schedule at time~$t$ is~$\In(t) - \Ex(t)$.
To obtain a competitive ratio, we compare the income and the expenses with the active weight~$w(A(t))$, which is the rate at which the weighted flow time of the schedule grows.

\begin{theorem}[Framework]\label{thm:framework}
    Let~$\eta \ge 1$, let~$\bm y$ be an $\eta$-speed feasible schedule with active sets~$A(t)$, and let~$\theta(t)$ be the prices of a monotone pricing scheme at time~$t$.
    Then the total profit of~$\bm y$ satisfies
    \begin{equation}
        \int_0^\infty \bigl(\In(t) - \Ex(t)\bigr) \dd t\leq \OPT.
        \label{eq:total-profit}
    \end{equation}
    In particular, if~$\lambda>0$ and~$c>0$ satisfy~$\lambda \eta > c$ and the following two conditions hold for every~$t\ge0$,
    \begin{enumerate}[label=\textup{(F\arabic*)},ref=F\arabic*,leftmargin=*]
        \item\label[condition]{eq:efficient} $\In(t) \ge \lambda\cdot w(A(t))$,
        \item\label[condition]{eq:expenses} $\Ex(t) \le \frac{c}{\eta}\cdot w(A(t))$,
    \end{enumerate}
    then the weighted flow time of~$\bm y$ is at most~$\frac{\eta}{\lambda \eta - c}\cdot\OPT$.
\end{theorem}

We call~\cref{eq:efficient} the \emph{income condition} and~\cref{eq:expenses} the \emph{expense condition}.
Under both conditions, the profit is at least a fraction~$\lambda-\frac{c}{\eta}$ of the active weight at every time, so by~\eqref{eq:total-profit}, the weighted flow time is at most~$\OPT$ divided by this fraction.
In the same way, if the profit is at least~$\delta\cdot w(A(t))$ at every time~$t$ for some~$\delta>0$, then the weighted flow time is at most~$\OPT/\delta$, which is~\Cref{thm:framework-informal}.

We state the two conditions separately because we verify them separately.
By definition of~$\Ex(t)$, the expense condition states that the value of the active set is at most~$c$ times its weight.
It is a condition on the prices alone, because the speed cancels and the rates~$y(t)$ do not occur in it.

\begin{definition}[Bounded Pricing Scheme]
\label{def:bounded}
For~$c>0$, a pricing scheme is \emph{$c$-bounded} if
\begin{equation*}
    H_{\theta(t)}(A(t))\le c\cdot w(A(t))\quad\text{for all }t\ge0.
\end{equation*}
\end{definition}

A $c$-bounded pricing scheme satisfies the expense condition with this~$c$ at every time and at every speed.

The assumption~$\lambda\eta>c$ says that the guaranteed profit is positive, and both conditions can hold with such parameters only at speeds above~$1$.
To see this, note that the income of the schedule at time~$t$ is at most the priced rate of~$y(t)$, because the caps can only lower the payments.
Since the prices vanish outside the active set and~$\cP$ is downward-closed, this priced rate is at most the value of the active set, so
\begin{equation*}
    \In(t)
    \leq \langle\theta(t),y(t)\rangle
    \leq H_{\theta(t)}(A(t))
    = \eta\cdot\Ex(t).
\end{equation*}
In particular, no schedule makes a positive profit at speed~$1$.
Together with both conditions, the display gives~$\lambda\cdot w(A(t))\leq \In(t)\leq \eta\cdot\Ex(t) \leq c\cdot w(A(t))$, and hence~$\lambda\le c$ if a job is active at some time.
The second part of the theorem thus applies only at speeds~$\eta > c/\lambda \geq 1$.

\subsection{Proof of the Framework}
\label{sec:framework-proof}

We prove~\Cref{thm:framework} in two steps.
First, we bound the total payment of every job by what it would cost the job to wait until an arbitrary time~$t$ and then to buy the resources for all its work at once (\Cref{lem:outside-option}).
Second, we average these bounds over time according to an arbitrary $1$-speed feasible schedule, which bounds the total income by the weighted flow time of that schedule plus the total expenses.
Throughout, we fix~$\eta$, $\bm y$, and~$\theta(t)$ as in~\Cref{thm:framework}, and we let~$C_j$ be the completion time of job~$j$ in~$\bm y$.

The \emph{total payment} of job~$j$ is what it pays the scheduler over time, that is,
\begin{equation*}
    \alpha_j \coloneqq \int_{r_j}^{C_j} \min\{\theta_j(s)y_j(s), w_j \} \dd s.
\end{equation*}
Instead of buying from the scheduler, job~$j$ could wait until some time~$t\ge r_j$ and then buy the resources for all its~$p_j$ units of work at once, at the resource prices~$\beta(t)$ of time~$t$.
We call this the \emph{outside option} of job~$j$ at time~$t$.
Waiting costs~$w_j$ per unit of time, and the resources for one unit of work on job~$j$ cost~$\sum_{d\in[D]}B_{dj}\beta_d(t)$, so the outside option costs
\begin{equation*}
    w_j(t-r_j)+p_j\sum_{d\in[D]}B_{dj}\beta_d(t).
\end{equation*}
It only serves as a comparison of costs, so we do not ask whether all these resources are available at time~$t$.
If job~$j$ is active at time~$t$, then the resources for one unit of its work cost at least the offer~$\theta_j(t)/\eta$ by~\eqref{eq:expenses-resources}.
Otherwise~$\theta_j(t)=0$, and the resources have a nonnegative cost.
In both cases, the outside option costs at least~$w_j(t-r_j)+\theta_j(t)p_j/\eta$.
The following lemma shows that the total payment of job~$j$ is at most this bound, so no job pays the scheduler more than any of its outside options costs.

\begin{lemma}
    \label{lem:outside-option}
    Every job~$j$ satisfies for all times~$t\geq r_j$ that
    \begin{equation*}
        \alpha_j \leq w_j(t-r_j) + \frac{\theta_j(t)}{\eta} \cdot p_j.
    \end{equation*}
\end{lemma}
\begin{proof}
    Fix a job~$j$ and a time~$t\geq r_j$.
    By the cap, job~$j$ pays at most~$w_j$ per unit of time, so the contribution of every time interval to~$\alpha_j$ is at most~$w_j$ times its length.
    If~$t\geq C_j$, this gives~$\alpha_j\leq w_j(C_j-r_j)\leq w_j(t-r_j)$, and the claim holds.
    If~$t<C_j$, the contribution of~$[r_j,t)$ is at most~$w_j(t-r_j)$.
    For the payments after~$t$, we bound the integrand on~$[t,C_j)$ by the uncapped payment~$\theta_j(s)y_j(s)$, which gives
    \begin{equation*}
        \alpha_j-w_j(t-r_j)
        \leq\int_t^{C_j}\theta_j(s)y_j(s)\dd s
        \leq\theta_j(t)\int_t^{C_j}y_j(s)\dd s
        \leq\frac{\theta_j(t)}{\eta}\cdot p_j.
    \end{equation*}
    The second inequality holds because the pricing scheme is monotone and job~$j$ is active during~$[t,C_j)$, so~$\theta_j(s)\le\theta_j(t)$ for all~$s\in[t,C_j)$.
    The third inequality holds because the work delivered to job~$j$ is continuous in time, so the schedule delivers exactly~$p_j$ units of work to job~$j$ until~$C_j$, that is, $\eta\int_{r_j}^{C_j}y_j(s)\dd s=p_j$.
\end{proof}

The lemma is the step that requires monotone prices.
The caps bound what job~$j$ pays before time~$t$ by the waiting cost.
What it pays after time~$t$ has to be bounded at the prices of time~$t$, although at a later time~$s$ at which the job is still active, it pays up to~$\theta_j(s)/\eta$ per unit of work.
Without monotonicity, our proof gives the bound for~$t<C_j$ only with the highest price of job~$j$ during~$[t,C_j)$ in place of~$\theta_j(t)$, so the expenses of time~$t$ would have to be evaluated at prices that may depend on events that are not yet known.

In the second step, we combine the outside options by means of a $1$-speed feasible schedule~$\bm y^*$.
Every job takes its outside option of time~$t$ for the fraction of its work that~$\bm y^*$ delivers at time~$t$.
The waiting costs of a job then average to at most its weighted flow time in~$\bm y^*$.
The resources that all jobs buy at the resource prices of time~$t$ are at most the resources that~$\bm y^*$ uses at time~$t$, so they cost at most as much as all available resources, which is~$\Ex(t)$.
The following proof applies this averaging directly to the bound of~\Cref{lem:outside-option}, without resource prices.

\begin{proof}[Proof of~\Cref{thm:framework}]
    Fix a $1$-speed feasible schedule~$\bm y^*$ with completion times~$C^*_j$.
    It delivers exactly~$p_j$ units of work to every job~$j$ until~$C^*_j$, that is, $\int_{r_j}^{C^*_j}y^*_j(t)\dd t=p_j$.
    We average the inequalities of~\Cref{lem:outside-option} for job~$j$ over the times~$t\in[r_j,C^*_j]$ with the weights~$y^*_j(t)/p_j$, which integrate to~$1$, and obtain
    \begin{equation*}
        \alpha_j
        \leq w_j\int_{r_j}^{C^*_j}(t-r_j)\frac{y^*_j(t)}{p_j}\dd t+\frac1\eta\int_{r_j}^{C^*_j}\theta_j(t)y^*_j(t)\dd t
        \leq w_j(C^*_j-r_j)+\frac1\eta\int_0^\infty\theta_j(t)y^*_j(t)\dd t.
    \end{equation*}
    The second inequality uses~$t-r_j\le C^*_j-r_j$ in the first integral and extends the second one, whose integrand is nonnegative.
    All integrands are nonnegative, so we may sum over the jobs and exchange the sum and the integral, which gives
    \begin{equation}
        \sum_{j\in J}\alpha_j
        \leq\sum_{j\in J}w_j(C^*_j-r_j)+\frac1\eta\int_0^\infty\langle\theta(t),y^*(t)\rangle\dd t.
        \label{eq:fw-average}
    \end{equation}

    We relate both sides to the income and the expenses of~$\bm y$.
    Recall that~$A(t)$ is the active set of~$\bm y$ at time~$t$, which may differ from that of~$\bm y^*$.
    For every time~$t \ge 0$ and every job~$j \notin A(t)$, we have~$\theta_j(t) = 0$, so job~$j$ contributes to the income~$\In(t)$ only during~$[r_j,C_j)$, and therefore~$\sum_{j\in J}\alpha_j=\int_0^\infty\In(t)\dd t$.
    For the same reason, the priced rate of~$y^*(t)$ at the prices~$\theta(t)$ does not change if we set the rates of all jobs outside~$A(t)$ to zero.
    Since~$\cP$ is downward-closed, this gives rates in~$\cP_{A(t)}$, so the definition of~$\Ex(t)$ yields
    \begin{equation*}
        \frac1\eta\cdot\langle\theta(t),y^*(t)\rangle
        \leq\frac1\eta\cdot H_{\theta(t)}(A(t))
        =\Ex(t).
    \end{equation*}
    Hence~\eqref{eq:fw-average} implies
    \begin{equation*}
        \int_0^\infty\In(t)\dd t\leq\sum_{j\in J}w_j(C^*_j-r_j)+\int_0^\infty\Ex(t)\dd t.
    \end{equation*}
    Both integrals are finite.
    For the income, this holds because the caps give~$\In(t)\le w(A(t))$ and the weighted flow time~$\int_0^\infty w(A(t))\dd t$ of~$\bm y$ is finite.
    The expenses are constant between two consecutive events, and they are zero whenever no job is active, in particular after the last completion, so their integral is finite because there are finitely many events.
    Subtracting the integral of the expenses and taking the infimum over all $1$-speed feasible schedules~$\bm y^*$ proves~$\int_0^\infty \bigl(\In(t) - \Ex(t)\bigr) \dd t\leq \OPT$.

    Now suppose that~\cref{eq:efficient,eq:expenses} hold for every time~$t\ge0$.
    Then integrating the profit $\In(t)-\Ex(t)\ge\frac{\lambda\eta-c}{\eta}\cdot w(A(t))$ yields 
    \begin{equation*}
        \frac{\lambda\eta-c}{\eta}\int_0^\infty w(A(t))\dd t\leq\OPT.
    \end{equation*}
    The integral is the weighted flow time of~$\bm y$, and~$\lambda\eta>c$, so the weighted flow time of~$\bm y$ is at most~$\frac{\eta}{\lambda\eta-c}\cdot\OPT$.
\end{proof}

With resource prices, the proof of~\Cref{thm:framework} can also be phrased as \emph{dual fitting}~\cite{AnandGK12,ImKMP14}.
The total payments~$\alpha_j$ and the resource prices~$\beta(t)$ form a feasible solution of the dual of the standard linear programming relaxation of the problem.
The constraints of this dual are the outside options, that is,
\begin{equation*}
    \alpha_j\le w_j(t-r_j)+p_j\sum_{d\in[D]}B_{dj}\beta_d(t)
    \qquad\text{for all }j\in J\text{ and }t\ge r_j,
\end{equation*}
and the objective value is the total profit.
Our direct proof avoids linear programs and thus works for general rate regions, which we further discuss in the next subsection.

\subsection{Support Functions and General Rate Regions}
\label{sec:support-functions}

We collect three further properties of support functions that we use in the later sections.

\begin{fact}
    \label{fact:support-function}
    Let~$\theta\in\RR^n_{\geq0}$ and~$S,T\subseteq J$.
    \begin{enumerate}[label=(\alph*),nosep]
        \item\label{fact:sf-monotone} $H_\theta(\emptyset)=0$, and~$S\subseteq T$ implies~$H_\theta(S)\leq H_\theta(T)$.
        \item\label{fact:sf-local} $H_\theta(S)$ depends only on the prices~$\theta_j$ of the jobs~$j\in S$.
        \item\label{fact:sf-continuous} The map~$\theta\mapsto H_\theta(S)$ is convex, nondecreasing, and continuous on~$\RR^n_{\geq0}$.
    \end{enumerate}
\end{fact}
\begin{proof}
    Property~\ref{fact:sf-monotone} holds because~$\cP_\emptyset=\{0\}$ and~$\cP_S\subseteq\cP_T$ for~$S\subseteq T$, and~\ref{fact:sf-local} holds because every vector in~$\cP_S$ vanishes outside~$S$.
    The map~$\theta\mapsto H_\theta(S)$ is a maximum of linear functions with nonnegative coefficients, one for every~$y\in\cP_S$, so it is convex and nondecreasing.
    It is continuous because~$|H_\theta(S)-H_{\theta'}(S)|\le\sum_{j\in S}y_j^{\max}\cdot|\theta_j-\theta'_j|$ for all~$\theta,\theta'\in\RR^n_{\geq0}$.
    This gives~\ref{fact:sf-continuous}.
\end{proof}

\paragraph{General rate regions.}
\label{sec:general-rate-regions}
The framework is not restricted to polytopes.
A \emph{rate region} is a compact and downward-closed set~$\cP\subseteq\RR^n_{\ge0}$ in which every job admits a positive rate.
For a rate region, we define~$\cP_S$, $H_\theta(S)$, the income, and the expenses as before.
In place of the columns of~$B$, a nonclairvoyant algorithm and a pricing scheme learn, when a job arrives, data that determine~$\cP_S$ for every set~$S$ of jobs that have arrived.
With these changes, \Cref{thm:framework} and~\Cref{fact:support-function} hold for every rate region, with the same proofs.
Compactness ensures that all maxima are attained, and downward-closedness allows us to set the rates of inactive jobs to zero.
A rate region need not be convex.
Only~\Cref{fact:resource-prices}, and with it the resource prices of time~$t$ and the dual fitting argument, uses the inequalities~$By\le\ones$ that describe a rate polytope.

\section{Capped Price Allocation}
\label{sec:cpa}

The framework applies to every feasible schedule and does not say how to choose the rates.
At given prices, the expenses do not depend on the rates, so our algorithm Capped Price Allocation chooses, at every time, rates that maximize the income, which is a linear program.
It starts from a monotone pricing scheme whose prices are neither too high nor too low.
The prices must be low enough that the expenses at speed~$1$ are at most a constant~$c$ times the active weight, and high enough that every set of active jobs could pay for its own waiting without caps.
The algorithm sells at a fraction of these prices, which limits the loss caused by the caps.
For every speed above~$c$, a suitable fraction makes Capped Price Allocation $O(1)$-competitive.

\paragraph{Covering pricing schemes.}
A $c$-bounded pricing scheme (\Cref{def:bounded}) satisfies the expense condition (\cref{eq:expenses}) of~\Cref{thm:framework}, so only the income condition (\cref{eq:efficient}) remains to be verified.
For Capped Price Allocation to satisfy it, we require that the prices are covering, that is, every set of active jobs has a value of at least its weight.

\begin{definition}[Covering Pricing Scheme]
\label{def:covering}
A price vector~$\theta$ \emph{covers} a set of jobs~$A$ if
\begin{equation}
    H_{\theta}(S)\ge w(S)\quad\text{for all }S\subseteq A.
    \label{eq:cover}
\end{equation}
A pricing scheme is \emph{covering} if, for every~$t\ge0$, the prices~$\theta(t)$ cover~$A(t)$.
\end{definition}

If~$\theta$ covers~$A$, then every job~$j\in A$ has a positive price, because~$\theta_jy_j^{\max} = H_\theta(\{j\})\ge w_j>0$.
Moreover, a covering pricing scheme can be $c$-bounded only for~$c\ge1$, because~\eqref{eq:cover} for~$S=A(t)$ states that~$H_{\theta(t)}(A(t))\ge w(A(t))$.
Throughout this section, we therefore fix~$c\ge1$ and a monotone covering $c$-bounded pricing scheme with prices~$\theta(t)$.
We construct such pricing schemes in~\Cref{sec:pricing-schemes}.
A class of PSP instances \emph{admits} a pricing scheme with given properties if one pricing scheme has these properties for every instance in the class and every schedule.

Covering prices may be too high to be collected in full.
The rates that attain the value~$H_\theta(S)\ge w(S)$ of a set~$S$ of active jobs may charge single jobs far more than their weight without caps, and the caps cut these payments off.
The algorithm therefore sells at a \emph{price level}~$\gamma>0$, that is, at the scaled prices~$\gamma\theta(t)$, where the levels of interest are those with~$\gamma\le1$.
These are again the prices of a monotone pricing scheme, which is $\gamma c$-bounded, because~$H_{\gamma\theta} = \gamma H_\theta$.

\paragraph{Algorithm.}
\emph{Capped Price Allocation} with price level~$\gamma>0$, denoted by~$\CPA_\gamma$, proceeds as follows.
At every event, say at time~$t$, it computes rates~$y(t)$ from the updated prices~$\theta(t)$ by solving the linear program
\begin{alignat}{3}
    \CPA_\gamma(t)\qquad\text{maximize}\quad
        & \langle\gamma\theta(t),y\rangle \notag\\
    \text{subject to}\quad
        & y\in\cP_{A(t)} \notag\\
        & \gamma\theta_j(t)\cdot y_j\leq w_j
        &&\qquad\forall j\in A(t), \label{eq:cap}
\end{alignat}
and it uses these rates until the next event.
Before the first arrival, all rates are zero.

The zero vector is feasible for~$\CPA_\gamma(t)$ and~$\cP$ is compact, so an optimal solution exists.
The program uses only the prices, the weights, and the columns of~$B$ of the active jobs, and a pricing scheme uses no processing requirement, so~$\CPA_\gamma$ is nonclairvoyant.
The schedule and the prices are well defined from event to event, because the prices at an event depend only on the events so far, and the rates that the algorithm computes from them determine, together with the release dates and the processing requirements, the next event.

This linear program maximizes the income at the prices~$\gamma\theta(t)$.
To see this, note first that the constraints~\eqref{eq:cap} are the caps of the income, so a feasible solution earns its priced rate.

\begin{observation}
    \label{obs:lp-maximizes-psi}
    Every feasible solution~$y$ of~$\CPA_\gamma(t)$ satisfies~$\In(\gamma\theta(t),y)= \langle \gamma\theta(t),y\rangle$.
\end{observation}

Conversely, imposing the caps does not reduce the maximum income.
Indeed, take arbitrary rates in~$\cP_{A(t)}$ and lower the rate of every job that would pay more than its cap until it pays exactly its cap.
This does not change the income and gives a feasible solution of~$\CPA_\gamma(t)$, because~$\cP$ is downward-closed.
Hence~$\CPA_\gamma(t)$ maximizes the income~$\In(\gamma\theta(t),y)$ over all rates~$y\in\cP_{A(t)}$.

\paragraph{Analysis.}
The main step is to show that an optimal solution of~$\CPA_\gamma(t)$ earns at least a fraction~$\frac{\gamma}{1+\gamma}$ of the active weight, which is~\cref{eq:efficient} with~$\lambda=\frac{\gamma}{1+\gamma}$.
The active jobs that pay their cap contribute their weight.
For the set~$S$ of the other active jobs, we shift the rates slightly towards rates that attain the value of~$S$, and conclude from optimality that the algorithm earns at least~$\gamma$ times this value, which is at least~$\gamma\cdot w(S)$ because the prices are covering.

\begin{lemma}
    \label{lem:cpa-efficiency}
    Let~$y(t)$ be an optimal solution of the linear program~$\CPA_\gamma(t)$.
    Then~$\In(\gamma\theta(t),y(t))\geq\frac{\gamma}{1+\gamma}\cdot w(A(t))$.
\end{lemma}
\begin{proof}
    Throughout the proof, we write~$\theta$, $A$, and~$y$ for~$\theta(t)$, $A(t)$, and~$y(t)$.
    By~\Cref{obs:lp-maximizes-psi}, we have~$\In(\gamma\theta,y)=\langle\gamma\theta,y\rangle$, so it suffices to bound the priced rate~$\langle\gamma\theta,y\rangle$.
    Let~$S\coloneqq\{j\in A\mid\gamma\theta_jy_j<w_j\}$ be the set of active jobs that do not pay their cap.
    Every job~$j\in A\setminus S$ pays~$\gamma\theta_jy_j=w_j$, so
    \begin{equation*}
        \langle\gamma\theta,y\rangle\geq w(A\setminus S).
    \end{equation*}

    For the jobs in~$S$, let~$z\in\cP_S$ be rates that attain~$H_\theta(S)$, and consider the rates~$y^\delta\coloneqq(1-\delta)y+\delta z$ for~$\delta\in(0,1]$.
    They lie in~$\cP_A$, because~$\cP_A$ is convex and contains~$y$ and~$z$.
    Every job~$j\in A\setminus S$ has~$z_j=0$ and thus~$y^\delta_j\le y_j$, so its cap~\eqref{eq:cap} still holds.
    The cap of every job~$j\in S$ holds with strict inequality for~$y$, and hence also for~$y^\delta$ if~$\delta$ is small enough.
    For such a~$\delta$, the rates~$y^\delta$ are feasible for~$\CPA_\gamma(t)$, and since~$y$ is optimal, we obtain
    \begin{equation*}
        \langle\gamma\theta,y\rangle
        \geq\langle\gamma\theta,y^\delta\rangle
        =(1-\delta)\cdot\langle\gamma\theta,y\rangle+\delta\cdot\langle\gamma\theta,z\rangle.
    \end{equation*}
    Hence~$\langle\gamma\theta,y\rangle\geq\langle\gamma\theta,z\rangle=\gamma\cdot H_\theta(S)$.
    Since the pricing scheme is covering, $\theta$ covers~$A$, and~\eqref{eq:cover} gives
    \begin{equation*}
        \langle\gamma\theta,y\rangle
        \geq\gamma\cdot H_\theta(S)
        \geq\gamma\cdot w(S).
    \end{equation*}
    Multiplying~$\langle\gamma\theta,y\rangle\geq w(A\setminus S)$ by~$\frac{\gamma}{1+\gamma}$,~$\langle\gamma\theta,y\rangle\geq\gamma\cdot w(S)$ by~$\frac{1}{1+\gamma}$, and adding both gives
    \begin{equation*}
        \langle\gamma\theta,y\rangle
        \geq\frac{\gamma}{1+\gamma}\cdot w(A\setminus S)+\frac{\gamma}{1+\gamma}\cdot w(S)
        =\frac{\gamma}{1+\gamma}\cdot w(A). \qedhere
    \end{equation*}
\end{proof}

To apply the framework, we also need that the schedule of~$\CPA_\gamma$ completes every job.

\begin{lemma}
    \label{lem:cpa-feasible}
    For every speed~$\eta\geq1$, the schedule of~$\CPA_\gamma$ is $\eta$-speed feasible.
\end{lemma}
\begin{proof}
    The rates lie in~$\cP_{A(t)}\subseteq\cP$, and they change only at the event times, of which there are finitely many.
    Suppose that some job never completes.
    Then after the last event time~$t_0$, the set~$A\coloneqq A(t_0)\neq\emptyset$ and the rates~$y(t_0)$ remain fixed forever.
    By~\Cref{lem:cpa-efficiency}, we have~$\In(\gamma\theta(t_0),y(t_0))\geq\frac{\gamma}{1+\gamma}w(A)>0$, so some job~$j\in A$ has~$y_j(t_0)>0$.
    This job completes by time~$t_0+p_j/(\eta\cdot y_j(t_0))$, which contradicts the choice of~$t_0$.
\end{proof}

Both lemmas and the framework give the main result of this section.

\begin{theorem}
    \label{thm:cpa}
    Let~$c\geq1$, and suppose that a class of PSP instances admits a monotone covering $c$-bounded pricing scheme.
    Let~$\gamma>0$ and~$\eta>c(1+\gamma)$.
    Then~$\CPA_\gamma$ with this pricing scheme is $\eta$-speed $\frac{(1+\gamma)\eta}{\gamma(\eta-c(1+\gamma))}$-competitive for minimizing the total weighted flow time on this class.
\end{theorem}
\begin{proof}
    Fix an instance in the class, let~$\bm y$ be the schedule of~$\CPA_\gamma$ with speed~$\eta$, and let~$\theta(t)$ be the prices of the pricing scheme at time~$t$.
    By~\Cref{lem:cpa-feasible}, $\bm y$ is $\eta$-speed feasible.
    We apply~\Cref{thm:framework} to~$\bm y$ and the prices~$\gamma\theta(t)$, which are the prices of a monotone pricing scheme.
    At every time~$t\geq0$, the rates~$y(t)$ are an optimal solution of the linear program~$\CPA_\gamma(t)$, because the prices and the active set change only at events.
    Thus~\Cref{lem:cpa-efficiency} gives~\cref{eq:efficient} with~$\lambda=\frac{\gamma}{1+\gamma}$.
    By definition of~$\Ex(t)$, the expenses at the prices~$\gamma\theta(t)$ are~$\frac{\gamma}{\eta}\cdot H_{\theta(t)}(A(t))$, which is at most~$\frac{\gamma c}{\eta}\cdot w(A(t))$, since the pricing scheme is $c$-bounded.
    This is~\cref{eq:expenses} with~$\gamma c$ in place of~$c$.
    Since~$\eta>c(1+\gamma)$, we have~$\lambda\eta>\gamma c$, and~\Cref{thm:framework} bounds the weighted flow time of~$\bm y$ by
    \begin{equation*}
        \frac{\eta}{\lambda\eta-\gamma c}\cdot\OPT=\frac{(1+\gamma)\eta}{\gamma(\eta-c(1+\gamma))}\cdot\OPT. \qedhere
    \end{equation*}
\end{proof}

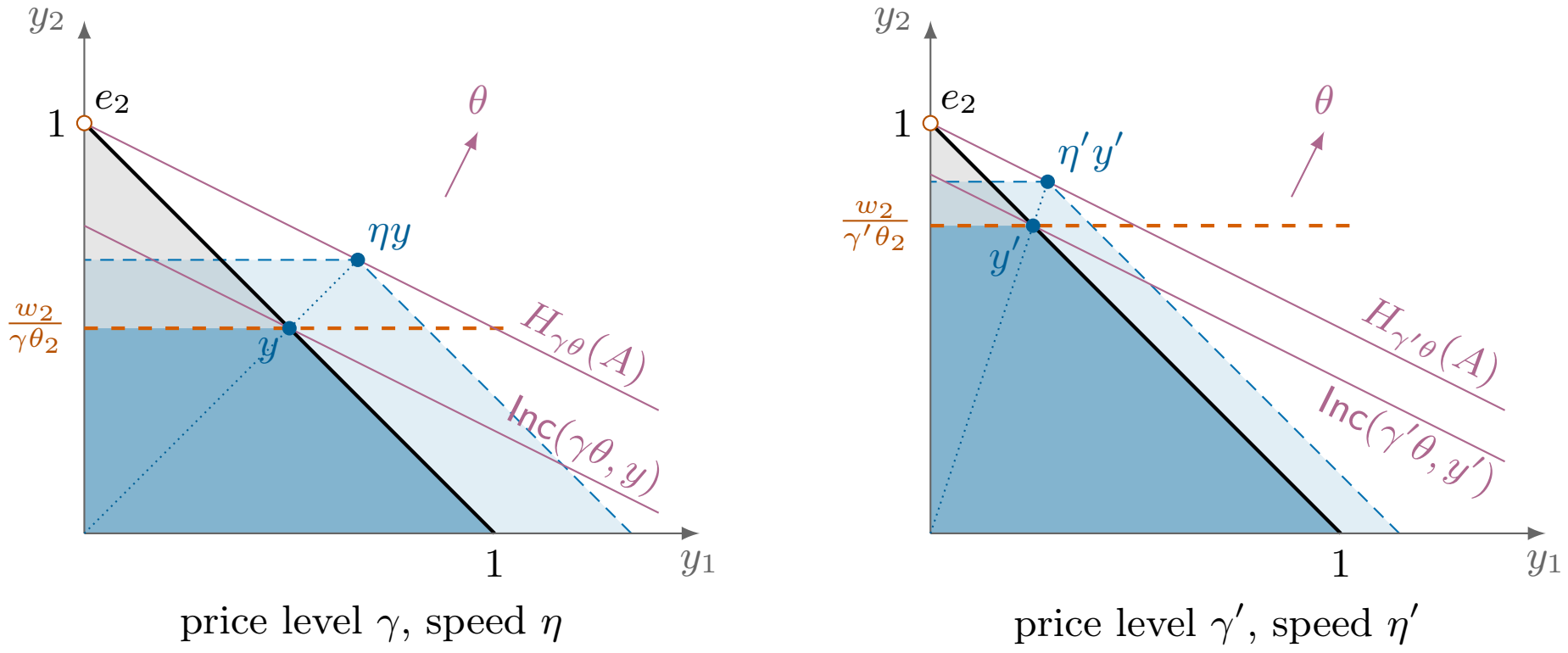
\begin{figure}[tb]
\centering
\begin{tikzpicture}[
    x=3.2cm, y=3.2cm, >=latex,
    ax/.style={-latex, thin, black!60},
    lab/.style={font=\footnotesize},
    level/.style={thin, col4!85!black},
]
    \newcommand{\cpapanel}[4]{%
        \pgfmathsetmacro{\capval}{#1}
        \pgfmathsetmacro{\speed}{#2}
        \pgfmathsetmacro{\inclev}{1+#1}
        \fill[black!10] (0,0) -- (1,0) -- (0,1) -- cycle;
        \fill[col6, fill opacity=0.12] (0,0) -- (\speed,0)
            -- ({\speed*(1-\capval)},{\speed*\capval}) -- (0,{\speed*\capval}) -- cycle;
        \draw[col6, densely dashed, line join=round] (\speed,0)
            -- ({\speed*(1-\capval)},{\speed*\capval}) -- (0,{\speed*\capval});
        \fill[col6, fill opacity=0.35] (0,0) -- (1,0) -- ({1-\capval},\capval) -- (0,\capval) -- cycle;
        \draw[thick, line join=round] (1,0) -- (0,1);
        \draw[ax] (0,0) -- (1.5,0) node[lab, anchor=north] {$y_1$};
        \draw[ax] (0,0) -- (0,1.25) node[lab, anchor=east] {$y_2$};
        \node[lab, anchor=north] at (1,0) {$1$};
        \node[lab, anchor=east] at (0,1) {$1$};
        \draw[col5, thick, dashed] (0,\capval) -- (1.05,\capval);
        \node[lab, text=col5!85!black, anchor=east] at (0,\capval) {$\frac{w_2}{\gamma#3\theta_2}$};
        \draw[level] (0,1) -- (1.4,0.3)
            node[lab, sloped, above, pos=0.85, inner sep=1pt] {$H_{\gamma#3\theta}(A)$};
        \draw[level] (0,{\inclev/2}) -- (1.4,{(\inclev-1.4)/2})
            node[lab, sloped, #4, pos=0.85, inner sep=1pt] {$\In(\gamma#3\theta,y#3)$};
        \draw[->, col4!85!black] (0.88,0.82) -- ++(0.08,0.16) node[lab, anchor=south] {$\theta$};
        \draw[densely dotted, col6!85!black] (0,0) -- ({\speed*(1-\capval)},{\speed*\capval});
        \draw[col5!85!black, fill=white] (0,1) circle (1.6pt);
        \node[lab, anchor=south west, inner sep=2pt] at (0,1) {$e_2$};
        \fill[col6!85!black] ({1-\capval},\capval) circle (1.6pt)
            node[lab, anchor=north east, inner sep=2pt] {$y#3$};
        \fill[col6!85!black] ({\speed*(1-\capval)},{\speed*\capval}) circle (1.6pt)
            node[lab, anchor=south west, inner sep=2pt] {$\eta#3 y#3$};
        \node[lab] at (0.7,-0.22) {price level~$\gamma#3$, speed~$\eta#3$};
    }

    \cpapanel{0.5}{4/3}{}{above}
    \begin{scope}[xshift=6.6cm]
        \cpapanel{0.75}{8/7}{'}{below}
    \end{scope}
\end{tikzpicture}
\caption{Capped Price Allocation on a single machine with two jobs of weight~$1$ and prefix prices~$\theta=(1,2)$, at price levels~$\gamma>\gamma'$.
The cap of job~$2$ (dashed) cuts off the vertex~$e_2$ of~$\cP_A$ (gray), and CPA maximizes the priced rate over the rest (dark blue).
The pink lines are the income through the optimum and the value of~$A$ through~$e_2$.
At speed~$\eta$, the region scales to the light blue one, and the income covers the expenses once the scaled optimum reaches the value line.
The lower price level~$\gamma'$ moves the cap up and the optimum closer to this line, so this happens at a lower speed~$\eta'<\eta$.}
\label{fig:cpa-example}
\end{figure}

The speed threshold~$c(1+\gamma)$ is the ratio of the expense constant~$\gamma c$ and the income constant~$\frac{\gamma}{1+\gamma}$, and it has two factors.
The factor~$c$ is the gap between the upper bound~$H_\theta(A)\le c\cdot w(A)$ and the lower bound~\eqref{eq:cover} on the prices, which is a property of the pricing scheme.
The factor~$1+\gamma$ bounds the loss through the caps, which vanishes as~$\gamma\to0$, because the caps then permit ever larger rates, as illustrated in~\Cref{fig:cpa-example}.
A low price level also lowers the guaranteed profit, however, which is a fraction~$\gamma\bigl(\frac{1}{1+\gamma}-\frac{c}{\eta}\bigr)$ of the active weight.
At a fixed speed~$\eta>c$, the bound on the competitive ratio therefore grows like~$1/\gamma$ as~$\gamma\to0$.
For the speed~$(1+\eps)c$, we choose~$\gamma=\eps/2$, and then both factors of the guaranteed profit are of order~$\eps$, which gives a competitive ratio of~$O(1/\eps^2)$.

\begin{corollary}
    \label{cor:cpa-eps}
    Let~$c\geq1$, and suppose that a class of PSP instances admits a monotone covering $c$-bounded pricing scheme.
    For every~$\eps\in(0,1]$, $\CPA_\gamma$ with this pricing scheme and~$\gamma=\eps/2$ is $(1+\eps)c$-speed $O(1/\eps^2)$-competitive for minimizing the total weighted flow time on this class.
\end{corollary}
\begin{proof}
    For~$\gamma=\eps/2$ and~$\eta=c(1+\eps)$, we have~$\eta-c(1+\gamma)=\frac{c\eps}{2}>0$.
    Thus, \Cref{thm:cpa} bounds the competitive ratio by
    \begin{equation*}
        \frac{(1+\gamma)\eta}{\gamma\cdot c\eps/2}=\frac{2+\eps}{2}\cdot c(1+\eps)\cdot\frac{4}{c\eps^2}=\frac{2(1+\eps)(2+\eps)}{\eps^2}\leq\frac{12}{\eps^2}. \qedhere
    \end{equation*}
\end{proof}

For~$c=1$, Capped Price Allocation is thus scalable.
For~$\eps>1$, this follows from~\Cref{thm:cpa} with~$\gamma=\frac12$ and~$\eta=1+\eps$.
Together with the monotone covering $1$-bounded pricing scheme for support-submodular polytopes that we construct in~\Cref{sec:support-submodular}, this yields~\Cref{thm:main}, which we prove there.

\paragraph{Convex rate regions.}
The results of this section also hold for every convex rate region as defined in~\Cref{sec:support-functions}.
The program~$\CPA_\gamma(t)$ then is a convex program with a linear objective function, and it has an optimal solution because its feasible region is compact and contains the zero vector.
Downward-closedness again allows us to lower rates to the caps, so the program still maximizes the income.
Convexity is used only for the shift in the proof of~\Cref{lem:cpa-efficiency}.
We use a convex rate region that is not a polytope for resource scheduling with substitutes in~\Cref{sec:rs-s}.

\section{Pricing Schemes}
\label{sec:pricing-schemes}

Every monotone covering $c$-bounded pricing scheme makes Capped Price Allocation $(1+\eps)c$-speed $O(1/\eps^2)$-competitive (\cref{cor:cpa-eps}).
In this section we construct such pricing schemes.
Covering asks for high prices and boundedness for low ones, and monotonicity forbids us to balance the two by raising the price of an active job.

On a single machine, requiring~$c=1$ forces us to price each arriving job at the total active weight, including its own (\Cref{sec:single-machine}).
We extend this rule in two ways.
First, we restrict the sum to jobs that share a resource with the arriving job (\Cref{sec:sparse-binary}).
In graph scheduling, we price an arriving edge at its own weight plus the total weight of the active edges incident to either endpoint, counting each edge only once.
These \emph{local prefix prices} give~$c=2$ for graph scheduling and, more generally, $c=\Delta$ for every rate polytope between a $\Delta$-sparse binary polytope and its integer hull.

Second, we exploit the fact that on a single machine each arrival increases the value of the active set by exactly the arriving job's weight.
To extend this idea, we choose a submodular function~$F_\theta$ that certifies coverage (\Cref{sec:marginal-pricing}).
Our \emph{marginal pricing rule} sets the price of each arriving job so that its marginal contribution to~$F_\theta$ on the active set equals its weight.

On support-submodular polytopes, we take~$F_\theta$ to be the support function itself, which gives~$c=1$ and proves~\Cref{thm:main} (\Cref{sec:support-submodular}).
For resource scheduling with substitutes, we apply a concave transformation to each job's priced rate before maximizing the sum.
The resulting prices differ from auxiliary prices, at which the value of the active set equals its weight, by a discount below the cap and a premium above it.
The premium is at most a factor~$c<e$ (\Cref{sec:rs-s}).
In the limit, the same construction gives an $e$-bounded pricing scheme on PF-submodular polytopes, which include PF-monotone polytopes (\Cref{subsec:PF-submodular}).
Furthermore, for general polytopes, we construct a feasible allocation that serves each job~$j$ at rate~$2w_j/\theta_j$ or leaves it out (\Cref{sec:general-polytopes}).
We define~$F_\theta$ by crediting each job twice its weight and deducting a convex charge for the load it faces on each resource it uses.
The charges cover the lost credit of the jobs we leave out, so~$F_\theta$ is a lower bound on the priced rate of this allocation.
Exponential charges give~$c=O(\log\Delta)$, where~$\Delta\geq2$ is the column sparsity of the nonnegative matrix defining the rate polytope itself.
Taking~$\Delta=D$, the number of resources, gives~$c=O(\log D)$.
Finally, for intersections of the polytopes of several groups of resources, we combine the pricing schemes of the groups, and~$c$ is the largest sum of the factors of the groups of a single job (\Cref{sec:price-intersections}).

\subsection{A Single Machine}
\label{sec:single-machine}

We write~$A$ and~$\theta$ for the active set and the prices at the time under consideration.
On a single machine, $\cP=\{y\in\RR^n_{\ge0}\mid\sum_{j\in J}y_j\le1\}$, and rates in~$\cP_S$ collect the most by giving the entire machine to a job of highest price in~$S$.
Equivalently, by~\Cref{fact:resource-prices}, the cheapest price of the machine that does not undercut any job in~$S$ is the highest price in~$S$.
Hence
\begin{equation*}
    H_\theta(S)=\max_{i\in S}\theta_i,
\end{equation*}
where the maximum over the empty set is zero.
We aim for~$c=1$.
Covering requires the highest price in~$A$ to be at least~$w(A)$, and $1$-boundedness requires it to be at most~$w(A)$, so the price of the machine must equal the active weight.

Throughout this section, we process the events one at a time and restore the required properties after each of them.
At a tie, we process departures before arrivals and break the remaining ties by job index.
We write~$i\preceq j$ if job~$i$ arrives no later than job~$j$ in this order, that is, if~$r_i<r_j$, or~$r_i=r_j$ and~$i\le j$, and we call~$\preceq$ the \emph{release order}.

\paragraph{Arrivals.}
Suppose that job~$j$ arrives.
The machine must then cost~$w(A)+w_j$.
No old price can reach this target, since every old price is at most~$w(A)$ and must not increase.
Hence we must set~$\theta_j=w(A)+w_j$, and we leave all other prices unchanged.
Until the first departure, the price of every job is thus the total weight of the jobs released no later than it.

\paragraph{Departures.}
When job~$j$ completes, the price of the machine must fall by~$w_j$.
Lowering only the highest price does not suffice, since another price may still exceed the new active weight.
Instead, we subtract~$w_j$ from the price of every active job that was released after~$j$.
The price of every job thus remains the total weight of the jobs released no later than it, now counting only the jobs that are still active.
The \emph{active prefix} of a job~$j\in A$ is the set~$A_{\preceq j} \coloneqq \{i\in A\mid i\preceq j\}$, and this gives the \emph{active prefix prices}
\begin{equation*}
    \theta_j \coloneqq \begin{cases}
        w(A_{\preceq j}) &\text{if } j\in A, \\
        0 &\text{if } j\notin A.
    \end{cases}
\end{equation*}

\paragraph{Tight sets.}
The departure rule has a second description, which extends to several resources.
We call a set~$S\subseteq A$ \emph{tight} if its value equals its weight, that is, if~$H_\theta(S)=w(S)$.
After removing the departing job, we visit the remaining jobs in release order and lower the price of each of them just until it belongs to a tight set.
A job that already belongs to a tight set keeps its price.

\begin{lemma}
    \label{lem:single-machine}
    On a single machine, the active prefix prices form a monotone covering $1$-bounded pricing scheme.
    The nonempty tight sets are exactly the active prefixes, and both descriptions of the departure rule give the same prices.
\end{lemma}
\begin{proof}
    The prices depend only on the weights and the order of the events, so they form a pricing scheme.
    After job~$j$ has arrived, every later arrival comes after~$j$ in the release order, so~$A_{\preceq j}$ can only shrink, and the price of~$j$ never increases.
    Hence the pricing scheme is monotone.

    Since all weights are positive, the active prefix prices strictly increase along the release order.
    Let~$S\subseteq A$ be nonempty, and let~$j$ be its last job in the release order.
    Then~$H_\theta(S)=\theta_j$, and since~$S\subseteq A_{\preceq j}$, we have~$\theta_j\ge w(S)$, with equality if and only if~$S=A_{\preceq j}$.
    This shows that the prices cover~$A$ and that the nonempty tight sets are exactly the active prefixes.
    In particular, $A=A_{\preceq j}$ for the last job~$j$ of~$A$, so~$H_\theta(A)=w(A)$, and the pricing scheme is $1$-bounded.

    It remains to compare the two departure rules.
    Let job~$j$ depart, and let~$A$ be the set of the remaining jobs.
    The first rule gives every~$i\in A$ the price~$w(A_{\preceq i})$, which is its old price if~$i\prec j$ and its old price minus~$w_j$ if~$i\succ j$.
    We show by induction along the release order that the second rule does the same.
    Consider the visit of~$i\in A$, at which every~$l\prec i$ already has the price~$w(A_{\preceq l})$ and all other jobs have their old prices.
    If~$i\prec j$, then~$A_{\preceq i}$ and the prices of its jobs are unchanged, so~$A_{\preceq i}$ is still tight and~$i$ keeps its price.
    Therefore, assume that~$i\succ j$.
    The second rule lowers the price~$\theta_i$ of~$i$, starting from its old price~$w(A_{\preceq i})+w_j$, until some set that contains~$i$ is tight.
    We show that as long as~$\theta_i\ge w(A_{\preceq i})$, every set~$S\ni i$ satisfies~$H_\theta(S)\ge w(S)$, with equality only for~$S=A_{\preceq i}$ and~$\theta_i=w(A_{\preceq i})$.
    Let~$k$ be the last job of~$S$, so that~$w(S)\le w(A_{\preceq k})$, with equality if and only if~$S=A_{\preceq k}$.
    If~$k=i$, every other job~$l\in S$ has the price~$w(A_{\preceq l})<w(A_{\preceq i})\le\theta_i$, so~$H_\theta(S)=\theta_i\ge w(A_{\preceq i})\ge w(S)$, with equality only for~$\theta_i=w(A_{\preceq i})$ and~$S=A_{\preceq i}$.
    If~$k\succ i$, then~$k\succ j$ is not yet visited, so~$H_\theta(S)\ge\theta_k=w(A_{\preceq k})+w_j>w(S)$.
    Hence the second rule lowers the price of~$i$ to exactly~$w(A_{\preceq i})$.
\end{proof}

\subsection{Graph Scheduling and Sparse Binary Polytopes}
\label{sec:sparse-binary} 

In \emph{graph scheduling} every job is an edge of a loopless multigraph and needs both of its endpoints to be processed.
The rate polytope is the convex hull of the matchings of the graph.
Hence, the support function~$H_\theta(S)$ is the maximum weight of a matching in~$S$ where edge~$e$ has weight~$\theta_e$.

For minimizing weighted flow time, Dinitz and Moseley~\cite[Theorem IV.14]{DinitzM20} showed that the clairvoyant algorithm Highest Density First (HDF) is~$(2+\eps)$-speed $O(1/\eps^2)$-competitive.
In the nonclairvoyant setting, Jäger, Lindermayr, and Zondervan~\cite[Corollary~6.12]{JagerLZ26} showed that Proportional Fairness is~$(4+\eps)$-speed~$O(1/\eps)$-competitive.
We show that Capped Price Allocation matches the speed and asymptotic competitive ratio of HDF without knowing the processing requirements.

The edges incident to a vertex compete for it like jobs on a single machine, so we adapt the single-machine prices directly.
Recall that on a single machine, an active job~$j$ has the price~$w(A_{\preceq j})$, where~$\preceq$ is the release order from~\Cref{sec:single-machine}.
In graph scheduling, we count only the edges that share an endpoint with~$e$, that is, we price every active edge~$e$ at
\begin{equation*}
    \theta_e \coloneqq w(\{f\in A_{\preceq e}\mid e\cap f\neq\emptyset\}),
\end{equation*}
which includes~$e$ itself and counts an edge parallel to~$e$ only once.
These prices are maintained as follows.
When an edge~$e=uv$ arrives, its price is~$w_e$ plus the total weight of the active edges incident to~$u$ or~$v$, and all other prices stay unchanged.
When~$e$ departs, its price becomes zero, and we subtract~$w_e$ from the price of every active edge~$f$ with~$e\prec f$ that is incident to~$u$ or~$v$.

In graph scheduling, the degree constraints are~$By \le \ones$, where~$B$ is the vertex-edge incidence matrix of the multigraph.
Thus~$B$ is binary and has column sparsity~$\Delta=2$, that is, at most two $1$s per column.
The binary solutions of the degree constraints are precisely the incidence vectors of matchings, so the rate polytope is the integer hull of the fractional matching polytope.
We can generalize this pricing scheme to binary constraint matrices of arbitrary column sparsity~$\Delta$.

\begin{definition}
    A polytope~$\cQ = \{y\in \RR_{\geq0}^n \mid By \leq \ones\}$ is~\emph{$\Delta$-sparse binary} if~$B\in \{0,1\}^{D\times n}$ and each column of~$B$ contains at least one and at most~$\Delta$ ones.
\end{definition}

Let~$\cQ$ be $\Delta$-sparse binary and let~$\cQ_{\mathrm{int}} \coloneqq \operatorname{conv}(\cQ \cap \{0,1\}^n)$ be its integer hull.
We allow any rate polytope~$\cP$ that is sandwiched between a~$\Delta$-sparse binary polytope and its integer hull, that is,~$\cQ_{\mathrm{int}}\subseteq \cP \subseteq\cQ$.
Furthermore, we write~$R_j\coloneqq\{d\in[D]\mid B_{dj}=1\}$ for the resources of job~$j$ and~$N(j)\coloneqq\{i\in J\mid R_i\cap R_j\ne\emptyset\}$ for the jobs that share a resource with~$j$, including~$j$ itself.

\paragraph{Arrival.} 
Suppose that job~$j$ arrives and let~$A$ be the active set just before its arrival.
We set the price of~$j$ equal to~$w_j + w(A\cap N(j))$ and leave all other prices unchanged.

\paragraph{Departure.}
When job~$i$ completes, we set~$\theta_i=0$ and subtract~$w_i$ from the price of every active job~$j\in N(i)$ with~$i\prec j$.
All other prices remain unchanged.

These updates restrict the active prefix of every job~$j$ to~$N(j)$, which gives the \emph{local prefix prices}
\begin{equation*}
    \theta_j \coloneqq \begin{cases}
        w(A_{\preceq j} \cap N(j)) &\text{if } j\in A, \\
        0 &\text{if } j\notin A.
    \end{cases}
\end{equation*}
These prices adapt the local suffix weights of~\cite[Section~6.2]{JagerLZ26}, which count the jobs after~$j$ in the Smith order of an optimal schedule.
We instead count the jobs before~$j$ in the release order, which keeps the prices monotone, and we count each of them only once, regardless of how many resources it shares with~$j$.
\begin{lemma}
    \label{lem:local-prefix-weights}
    Let~$\cQ$ be $\Delta$-sparse binary and let~$\cQ_{\mathrm{int}}\subseteq\cP\subseteq\cQ$.
    The local prefix prices form a monotone covering $\Delta$-bounded pricing scheme on~$\cP$.
\end{lemma}
\begin{proof}
    For distinct jobs~$i,j$, we have~$i\in N(j)$ if and only if~$\ones_{\{i,j\}}\notin\cP$, where~$\ones_S\in\{0,1\}^n$ denotes the incidence vector of a set~$S\subseteq J$.
    Indeed, a shared resource excludes this vector from~$\cQ\supseteq\cP$, and otherwise it lies in~$\cQ_{\mathrm{int}}\subseteq\cP$.
    Hence the data revealed at the arrivals of~$i$ and~$j$ suffice to decide whether they share a resource, so the local prefix prices form a pricing scheme.
    Arrivals leave all old prices unchanged, and departures only decrease prices, so the pricing scheme is monotone.

    For coverage, fix~$S\subseteq A$.
    We select jobs of~$S$ one at a time until no job remains.
    In each step, we select the remaining job~$j$ that is maximal with respect to~$\preceq$, and we remove~$j$ together with every remaining job that shares a resource with~$j$ (see~\Cref{fig:local-prefix}(a)).
    All remaining jobs come no later than~$j$, so the set~$S_j$ removed in this step is contained in~$A_{\preceq j}\cap N(j)$, and hence~$w(S_j)\le\theta_j$.
    Let~$F$ be the set of selected jobs.
    Every selected job survived the earlier steps, so it shares no resource with the jobs selected before it, and the resource sets of the jobs in~$F$ are pairwise disjoint.
    Thus~$\ones_F\in\cQ_{\mathrm{int}}\subseteq\cP$, and since the sets~$S_j$ partition~$S$, we obtain
    \begin{equation*}
        H_\theta(S)
        \geq \sum_{j\in F}\theta_j
        \geq \sum_{j\in F}w(S_j)
        = w(S).
    \end{equation*}

    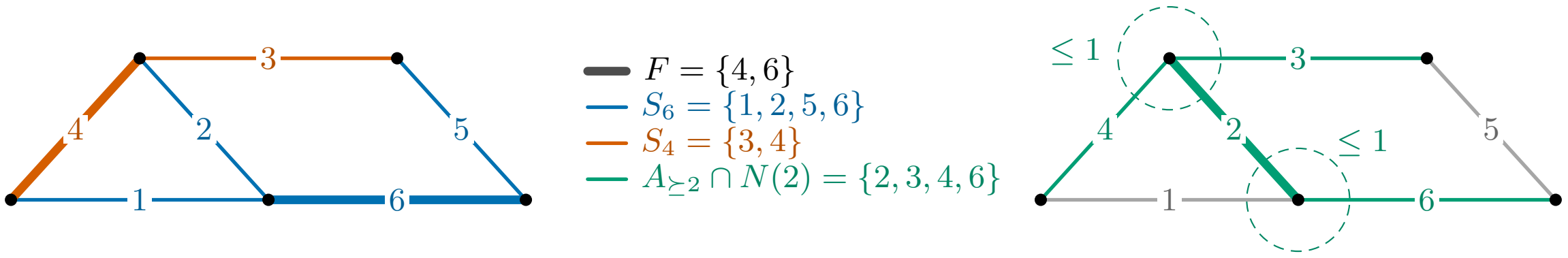
\begin{figure}[tb]
    \centering
    \begin{tikzpicture}[
        x=1.25cm, y=1.25cm,
        lab/.style={font=\footnotesize},
        vert/.style={circle, fill=black, inner sep=1.2pt},
        edge/.style={line width=1pt, line cap=round},
        sel/.style={line width=2.4pt, line cap=round},
        num/.style={font=\footnotesize, fill=white, inner sep=1pt},
        res/.style={densely dashed, thin, col3!85!black},
    ]
        \newcommand{\lpvertices}{%
            \coordinate (a) at (0,0);
            \coordinate (b) at (2,0);
            \coordinate (c) at (1,1.1);
            \coordinate (d) at (3,1.1);
            \coordinate (e) at (4,0);
        }

        \lpvertices
        \draw[sel, col6] (b) -- node[num, text=col6!85!black] {$6$} (e);
        \draw[edge, col6] (a) -- node[num, text=col6!85!black] {$1$} (b);
        \draw[edge, col6] (b) -- node[num, text=col6!85!black] {$2$} (c);
        \draw[edge, col6] (d) -- node[num, text=col6!85!black] {$5$} (e);
        \draw[sel, col5] (a) -- node[num, text=col5!85!black] {$4$} (c);
        \draw[edge, col5] (c) -- node[num, text=col5!85!black] {$3$} (d);
        \foreach \v in {a,b,c,d,e} \node[vert] at (\v) {};
        \node[lab] at (2,-0.8) {(a) coverage};

        \begin{scope}[xshift=5.6cm]
            \draw[sel, black!70] (0,1.0) -- ++(0.3,0) node[lab, text=black, anchor=west] {$F=\{4,6\}$};
            \draw[edge, col6] (0,0.72) -- ++(0.3,0) node[lab, text=col6!85!black, anchor=west] {$S_6=\{1,2,5,6\}$};
            \draw[edge, col5] (0,0.44) -- ++(0.3,0) node[lab, text=col5!85!black, anchor=west] {$S_4=\{3,4\}$};
            \draw[edge, col3] (0,0.16) -- ++(0.3,0) node[lab, text=col3!85!black, anchor=west] {$A_{\succeq2}\cap N(2)=\{2,3,4,6\}$};
        \end{scope}

        \begin{scope}[xshift=10.0cm]
            \lpvertices
            \draw[res] (b) circle [radius=5mm];
            \draw[res] (c) circle [radius=5mm];
            \node[lab, text=col3!85!black, anchor=north] at (2.5,0.65) {$\leq1$};
            \node[lab, text=col3!85!black, anchor=east] at (0.58,1.15) {$\leq1$};
            \draw[edge, black!35] (a) -- node[num, text=black!60] {$1$} (b);
            \draw[edge, black!35] (d) -- node[num, text=black!60] {$5$} (e);
            \draw[sel, col3] (b) -- node[num, text=col3!85!black] {$2$} (c);
            \draw[edge, col3] (c) -- node[num, text=col3!85!black] {$3$} (d);
            \draw[edge, col3] (a) -- node[num, text=col3!85!black] {$4$} (c);
            \draw[edge, col3] (b) -- node[num, text=col3!85!black] {$6$} (e);
            \foreach \v in {a,b,c,d,e} \node[vert] at (\v) {};
            \node[lab] at (2,-0.8) {(b) boundedness};
        \end{scope}
    \end{tikzpicture}
    \caption{Local prefix prices for six active edges of unit weight, numbered in release order.
    (a)~The proof of coverage selects the last edge~$6$ and removes it together with the edges~$1$, $2$, and~$5$, which share an endpoint with it (blue), and then selects edge~$4$ and removes it together with edge~$3$ (orange).
    The selected edges form the matching~$F$ (thick), and each removed set lies in the local prefix of its selected edge, so~$\theta_6=4=w(S_6)$ and~$\theta_4=4\geq2=w(S_4)$.
    (b)~The price of an edge counts~$w_2$ if the edge is released no earlier than edge~$2$ and shares an endpoint with it (green).
    These edges use the two endpoints of edge~$2$ (dashed), at which the total rate is at most~$1$, so their total rate is at most~$2=\Delta$.}
    \label{fig:local-prefix}
    \end{figure}

    For boundedness, fix~$y\in\cP_A$, and for~$i\in A$, let~$A_{\succeq i}\coloneqq\{j\in A\mid i\preceq j\}$ be the active suffix.
    The price of a job~$j\in A$ counts~$w_i$ if and only if~$i\preceq j$ and~$i$ shares a resource with~$j$, that is, if~$j\in A_{\succeq i}\cap N(i)$, so
    \begin{equation*}
        \langle\theta,y\rangle
        = \sum_{i\in A}w_i\sum_{j\in A_{\succeq i}\cap N(i)}y_j.
    \end{equation*}
    Every job in~$N(i)$ uses some resource of~$i$, so each rate in the inner sum also occurs in the total rate on one of these resources (see~\Cref{fig:local-prefix}(b)).
    Since~$y\in\cP\subseteq\cQ$, the total rate on every resource is at most~$1$, so the coefficient of~$w_i$ satisfies
    \begin{equation*}
        \sum_{j\in A_{\succeq i}\cap N(i)}y_j
        \leq \sum_{d\in R_i}\sum_{j\in J\colon d\in R_j} y_j
        \leq |R_i|
        \leq \Delta.
    \end{equation*}
    Hence~$\langle\theta,y\rangle\le\Delta\cdot w(A)$ for every~$y\in\cP_A$, that is, $H_\theta(A)\le\Delta\cdot w(A)$.
\end{proof}

\begin{corollary}
    \label{cor:flow-time-c-sparse-binary}
    Let~$\cQ$ be $\Delta$-sparse binary, and let~$\cQ_{\mathrm{int}}\subseteq\cP\subseteq\cQ$.
    For every~$\eps\in(0,1]$, $\CPA_{\eps/2}$ with the local prefix prices is $(1+\eps)\Delta$-speed $O(1/\eps^2)$-competitive for minimizing the total weighted flow time on~$\cP$.
    In particular, for graph scheduling, $\CPA_{\eps/4}$ is $(2+\eps)$-speed $O(1/\eps^2)$-competitive.
\end{corollary}
\begin{proof}
    The first claim follows from~\Cref{lem:local-prefix-weights} and~\Cref{cor:cpa-eps} with~$c=\Delta$.
    Graph scheduling is the case~$\Delta=2$ and~$\cP=\cQ_{\mathrm{int}}$, and replacing~$\eps$ by~$\eps/2$ gives the speed~$(1+\eps/2)\cdot2=2+\eps$.
\end{proof}

\paragraph{Online hypergraph matching.}
The local prefix prices are closely related to the greedy algorithm for online matching in hypergraphs.
We view every job~$j$ as the hyperedge~$R_j$ on the set~$[D]$ of resources, so two jobs share a resource if and only if their hyperedges intersect.
When the hyperedges arrive one at a time, the greedy algorithm irrevocably adds an arriving hyperedge to its matching if it is disjoint from all hyperedges added so far.
The proof of coverage in~\Cref{lem:local-prefix-weights} runs this algorithm in reverse release order, starting from the last job, so that every job belongs to the local prefix of a selected job (\Cref{fig:local-prefix}(a)).
Run in release order, the algorithm determines the boundedness factor of the local prefix prices exactly.

Fix a nonempty active set~$A$, let~$G(S)$ be the greedy matching of~$S\subseteq A$ in release order, and write~$\theta^w$ for the local prefix prices of~$A$ at weights~$w$.
Recall from the proof of~\Cref{lem:local-prefix-weights} that~$A_{\succeq i}\cap N(i)$ is the set of jobs whose prices count~$w_i$.
Then
\begin{equation*}
    \sup_{w>0}\frac{H_{\theta^w}(A)}{w(A)}
    = \max_{i\in A} H_{\ones}(A_{\succeq i}\cap N(i))
    = \max_{\emptyset\ne S\subseteq A}\frac{H_{\ones}(S)}{|G(S)|}.
\end{equation*}
For the first equality, recall that~$\langle\theta^w,y\rangle=\sum_{i\in A}w_i\sum_{j\in A_{\succeq i}\cap N(i)}y_j$.
Its ratio to~$w(A)$ is thus an average of the inner sums with the weights~$w_i$, and by downward-closedness, the largest value of the inner sum for~$i$ over~$y\in\cP_A$ is~$H_\ones(A_{\succeq i}\cap N(i))$.
Hence the maximum of these values is an upper bound, and if job~$i$ attains this maximum, then the ratio approaches it as all weights except~$w_i$ tend to zero.
For the second equality, let~$S\subseteq A$ be nonempty.
The greedy algorithm rejects a job of~$S$ only if it shares a resource with an earlier job of~$G(S)$, and every job~$i\in G(S)$ lies in~$A_{\succeq i}\cap N(i)$ itself, so the sets~$A_{\succeq i}\cap N(i)$ with~$i\in G(S)$ cover~$S$.
Since~$H_\ones$ is subadditive, this gives
\begin{equation*}
    H_\ones(S)
    \le\sum_{i\in G(S)}H_\ones(A_{\succeq i}\cap N(i))
    \le|G(S)|\cdot\max_{i\in A}H_\ones(A_{\succeq i}\cap N(i)).
\end{equation*}
Conversely, for~$S=A_{\succeq i}\cap N(i)$, job~$i$ arrives first and shares a resource with every other job of~$S$, so the greedy algorithm selects~$i$ and rejects all other jobs, and~$H_\ones(S)/|G(S)|=H_\ones(A_{\succeq i}\cap N(i))$.

The identity transfers bounds in both directions.
On the one hand, the proof of boundedness shows that~$H_\ones(A_{\succeq i}\cap N(i))\le\Delta$, so the greedy matching of every set~$S$ has at least a~$\frac1\Delta$ fraction of the size~$H_\ones(S)$.
For~$\cP=\cQ_{\mathrm{int}}$, this size is that of a maximum matching in~$S$, and we recover the classical result that the greedy algorithm is $\frac1\Delta$-competitive for unweighted online hypergraph matching under edge arrivals~\cite[Theorem~1]{TrobstU24}.
For~$\cP=\cQ$, it is the size of a maximum fractional matching, so the guarantee holds even against fractional matchings.
On the other hand, the greedy algorithm is no better than $\frac1\Delta$-competitive.
If a job using~$\Delta$ resources arrives first, followed by~$\Delta$ jobs that each use a different one of these resources, then the greedy algorithm keeps only the first job, whereas the other~$\Delta$ jobs form a matching.
In~\Cref{fig:local-prefix}(b), for example, the greedy algorithm selects only edge~$2$ from~$A_{\succeq2}\cap N(2)$, which contains the matching~$\{4,6\}$.
Hence the factor~$\Delta$ in~\Cref{lem:local-prefix-weights} is best possible for the local prefix prices, and for large~$\Delta$, improving on it requires different prices, such as those of~\Cref{sec:general-polytopes}.

\subsection{The Marginal Pricing Lemma}
\label{sec:marginal-pricing}

On a single machine, the rule of~\Cref{sec:single-machine} gives an arriving job~$j$ the price~$w(A)+w_j$, where~$A$ is the active set just before its arrival.
At this price, the \emph{marginal contribution} of~$j$ to the support value of~$A$ is exactly~$w_j$.
We use this equality to determine the price of an arriving job in more general settings.

On a single machine, the support value of a set is its highest price, and the submodularity of this maximum explains why both price updates work.
Let~$\theta$ denote the prices just after~$j$ arrives.
By diminishing returns,
\begin{equation*}
    H_\theta(S\cup\{j\})-H_\theta(S)
    \ge H_\theta(A\cup\{j\})-H_\theta(A)
    = w_j
    \qquad\text{for every }S\subseteq A,
\end{equation*}
so if~$S$ is covered, then so is~$S\cup\{j\}$.
A single equation for the enlarged active set thus keeps all its subsets covered.
At a departure, we lower prices until each remaining job belongs to a tight set.
On a single machine, these sets are prefixes and hence nested, but all we need is that their union is tight, which follows from submodularity as long as all subsets remain covered.

Both arguments extend to every polytope whose support function~$H_\theta$ is submodular at all prices~$\theta$.
These are precisely the support-submodular polytopes, for which we obtain a monotone covering $1$-bounded pricing scheme in~\Cref{sec:support-submodular}.

To extend the rule to other polytopes, we separate the two roles that the support function has played so far.
It determines the prices, and it measures whether these prices are covering and bounded.
Coverage only asks whether~$H_\theta(S)$ reaches~$w(S)$, so we may determine the prices by another submodular function~$F_\theta$ with
\begin{equation*}
    F_\theta(S)\ge w(S)
    \quad\Longrightarrow\quad
    H_\theta(S)\ge w(S).
\end{equation*}
This implication is all we require, so~$F_\theta(S)$ may even exceed~$H_\theta(S)$ when both are below~$w(S)$.
We maintain
\begin{equation}
    F_\theta(S)\ge w(S)\quad\text{for all }S\subseteq A
    \qquad\text{and}\qquad
    F_\theta(A)=w(A),
    \label{eq:marginal-invariant}
\end{equation}
and with respect to~$F_\theta$, we call a set~$S$ \emph{covered} if~$F_\theta(S)\ge w(S)$ and \emph{tight} if~$F_\theta(S)=w(S)$, which agrees with the previous use of these terms if~$F_\theta=H_\theta$.
The inequalities ensure coverage, and tightness of~$A$ lets us price the next arrival by considering just one set.
Indeed, among all subsets of~$A$, the active set itself has the smallest excess~$F_\theta(S)-w(S)$, namely zero, and by diminishing returns, it also gains the least from the arriving job.
It therefore suffices to give the job a price at which its marginal contribution to~$A$ equals its weight.
After a departure, the remaining active set may no longer be tight, so a smaller set may become tight first as we lower a price.

The \emph{marginal pricing rule} starts with~$A=\emptyset$ and~$\theta=0$ and changes prices only at events.
Whenever it sets the price of a job, it seeks a price at which some set containing the job is tight and all sets remain covered.
We write~$e_j$ for the $j$th unit vector.

\paragraph{Arrival.}
Let~$A$ and~$\theta$ be the active set and the prices just before~$j$ arrives, so that~$\theta_j=0$.
We keep all old prices fixed, find the least~$z>0$ such that
\begin{equation}
    F_{\theta+ze_j}(A\cup\{j\}) - F_\theta(A) = w_j,
    \label{eq:arrival-price}
\end{equation}
and set~$\theta\gets \theta + ze_j$ and~$A\gets A\cup\{j\}$.

\paragraph{Departure.}
When~$j$ completes, we set~$\theta_j \gets 0$ and~$A \gets A\setminus\{j\}$.
We then visit the remaining jobs once, in release order, and lower the price of each job~$i$ just until it belongs to a tight set.
That is, we find the least~$\delta\in[0,\theta_i)$ such that some set~$S$ with~$i\in S\subseteq A$ satisfies~$F_{\theta-\delta e_i}(S) = w(S)$, and set~$\theta\gets \theta-\delta e_i$.
If~$i$ already belongs to a tight set, then~$\delta=0$.

\medskip

At its arrival, the marginal contribution of a job equals its weight.
Thereafter, its price never increases, although its marginal contribution may rise or fall.
The following lemma shows that the rule maintains~\eqref{eq:marginal-invariant}, and consequently that the marginal contribution of a job never exceeds its weight.
For intuition, one may think of~$F_\theta$ as the support function~$H_\theta$, which is our choice on support-submodular polytopes.

\begin{lemma}[Marginal pricing lemma]
    \label{lem:marginal-pricing}
    Let~$F_\theta(S)$ be defined for every~$S\subseteq J$ and all prices~$\theta\in\RR^n_{\ge0}$ that are positive on~$S$, and suppose that it has the following properties.
    \begin{enumerate}[label=\textup{(M\arabic*)},ref=M\arabic*,leftmargin=*]
        \item\label[property]{m:locality}
        $F_\theta(\emptyset)=0$, and~$F_\theta(S)$ depends only on the prices and the arrival data of the jobs in~$S$.

        \item\label[property]{m:coverage}
        If~$F_\theta(S)\geq w(S)$, then~$H_\theta(S)\geq w(S)$.

        \item\label[property]{m:submodular}
        For fixed prices, $F_\theta$ is submodular.

        \item\label[property]{m:price}
        For every~$j\notin S$ with~$\theta_j=0$, the marginal contribution~$F_{\theta+ze_j}(S\cup\{j\}) - F_\theta(S)$ is continuous and nondecreasing in~$z>0$, and it is at least~$w_j$ for some~$z>0$.
    \end{enumerate}
    Then the marginal pricing rule is well defined and gives a monotone covering pricing scheme such that, after every event, $F_\theta(S)\ge w(S)$ for all~$S\subseteq A$ and~$F_\theta(A)=w(A)$.
    Moreover, after every event,
    \begin{equation}
        F_\theta(A) - F_\theta(A\setminus\{j\}) \leq w_j
        \qquad\text{for every }j\in A.
        \label{eq:removal}
    \end{equation}
\end{lemma}
\begin{proof}
    We first make two observations.
    First, as we lower the price of a job, the minimum excess~$F_\theta-w$ of the sets containing it changes continuously, never increases, and eventually becomes negative.
    More precisely, fix a set~$T$ of jobs and a job~$i\in T$, and vary the price~$\theta_i>0$ while keeping the other prices fixed and positive on~$T$.
    Then the minimum of~$F_\theta(S)-w(S)$ over all~$S$ with~$i\in S\subseteq T$ is continuous and nondecreasing in~$\theta_i$, and it is negative whenever~$\theta_i<w_i/y_i^{\max}$.
    Indeed, for every such~$S$, the value~$F_\theta(S\setminus\{i\})$ does not depend on~$\theta_i$ by~\cref{m:locality}, so~$F_\theta(S)$ is continuous and nondecreasing in~$\theta_i$ by~\cref{m:price}, and hence so is the minimum of these finitely many functions.
    Moreover, if~$\theta_i<w_i/y_i^{\max}$, then~$H_\theta(\{i\}) = \theta_iy_i^{\max}<w_i$, so~$F_\theta(\{i\})<w_i$ by~\cref{m:coverage}.

    Second, the union with a tight set has at most the excess~$F_\theta-w$ of the other set, as long as their intersection satisfies~$F_\theta\ge w$.
    More precisely, let~$S$ be tight and~$F_\theta(S\cap T)\ge w(S\cap T)$.
    Since~$F_\theta$ is submodular by~\cref{m:submodular} and~$w$ is additive, we have
    \begin{equation*}
        F_\theta(S\cup T)-w(S\cup T)
        \le F_\theta(S)-w(S)+F_\theta(T)-w(T)-\bigl(F_\theta(S\cap T)-w(S\cap T)\bigr)
        \le F_\theta(T)-w(T),
    \end{equation*}
    where the last step uses that~$S$ is tight and that the bracket is nonnegative.
    In particular, if all subsets of a set satisfy~$F_\theta\ge w$, then the union of two of its tight subsets~$S$ and~$T$ is again tight, since the right-hand side is then zero and the left-hand side is nonnegative.

    We now show by induction over the events that, after every event, all subsets of the active set~$A$ satisfy~$F_\theta(S)\ge w(S)$ and~$A$ itself is tight.
    Before the first arrival, it holds by~\cref{m:locality}.

    Suppose that~$j$ arrives, and let~$A$ and~$\theta$ be the active set and the prices just before its arrival.
    For a trial price~$z>0$ of~$j$, the set~$A$ stays tight and all its subsets still satisfy~$F_\theta(S)\ge w(S)$ by~\cref{m:locality}.
    For every set~$T\subseteq A\cup\{j\}$ that contains~$j$, the second observation, applied to~$A$ and~$T$, therefore shows that~$T$ has at least the excess of~$A\cup\{j\}$.
    Hence the minimum of~$F_{\theta+ze_j}(T)-w(T)$ over all such sets~$T$ is attained by~$A\cup\{j\}$, and since~$F_\theta(A)= w(A)$, it equals the marginal contribution of~$j$ minus~$w_j$.
    By the first observation, this minimum is continuous and nondecreasing in~$z$ and negative for all sufficiently small~$z>0$, and by~\cref{m:price}, it is nonnegative for some~$z>0$.
    Hence the least price at which it vanishes exists and is positive, and this is the arrival price chosen by the rule.
    At this price, all subsets of~$A\cup\{j\}$ satisfy~$F_\theta(S) \geq w(S)$, and~$A\cup\{j\}$ is tight.

    Now suppose that~$j$ departs.
    Setting its price to zero and removing it from the active set does not affect the other sets by~\cref{m:locality}, so all subsets of the remaining active set~$A$ still satisfy~$F_\theta(S)\ge w(S)$.
    When the rule visits a job~$i$, the minimum of~$F_\theta(S) - w(S)$ over all sets~$S$ with~$i\in S\subseteq A$ is therefore nonnegative.
    By the first observation, it decreases continuously as we lower the price of~$i$ and becomes negative at a sufficiently small positive price.
    Hence the rule stops at a positive price at which this minimum is zero, so that all subsets of~$A$ still satisfy~$F_\theta(S)\ge w(S)$ and~$i$ belongs to a tight set.
    A tight set stays tight for the rest of the pass, since its members that are visited later already belong to a tight set and keep their prices, and the prices of the other jobs do not affect it by~\cref{m:locality}.
    After the pass, every remaining job thus belongs to a tight set, and by the second observation, the union of all these sets, which is~$A$, is tight.

    Both updates use only revealed information by~\cref{m:locality}, and neither raises the price of an active job, so the rule gives a monotone pricing scheme.
    It is covering by~\cref{m:coverage}, since all subsets of the active set satisfy~$F_\theta(S)\ge w(S)$.
    Finally, since~$A$ is tight and~$F_\theta(A\setminus\{j\})\ge w(A\setminus\{j\})$, we have for every~$j\in A$ that
    \begin{equation*}
        F_\theta(A) - F_\theta(A\setminus\{j\})
        \leq w(A) - w(A\setminus\{j\})
        = w_j. \qedhere
    \end{equation*}
\end{proof}

The marginal pricing lemma reduces the online problem of maintaining monotone covering prices to verifying four static properties of~$F_\theta$.
It remains to bound the expenses of the scheduler at unit speed, that is, the value~$H_\theta(A)$ of the active set.
For support-submodular polytopes, we take~$F_\theta = H_\theta$, so tightness directly gives~$H_\theta(A) = w(A)$.

In the other applications, we use tightness to construct auxiliary job prices~$\sigma$ at which the active set has value~$H_\sigma(A)\le w(A)$.
For resource scheduling with substitutes and for PF-submodular polytopes, we obtain~$\sigma$ from rates that attain~$F_\theta(A)$.
For general polytopes, we price the resources at a total cost of~$w(A)$ and let~$\sigma_j$ be the cost of the resources for one unit of processing of~$j$.

The factor~$c$ in the bound on the expenses comes from comparing the price~$\theta_j$ of each job with~$\sigma_j$.
In each application, we show that if~$\theta_j>c\cdot\sigma_j$, then removing~$j$ at fixed prices would decrease~$F_\theta(A)$ by more than~$w_j$.
Since the lemma shows that removing a job decreases~$F_\theta(A)$ by at most its weight, we obtain~$\theta_j\le c\cdot\sigma_j$ for every~$j\in A$, and hence
\begin{equation*}
    H_\theta(A) \le c\cdot H_\sigma(A) \le c\cdot w(A).
\end{equation*}

\subsection{Support-Submodular Polytopes}
\label{sec:support-submodular}

Recall that a polytope~$\cP$ is \emph{support submodular}~\cite{JagerLZ26} if the support function~$S\mapsto H_\theta(S)$ is submodular for all prices~$\theta\in\RR^n_{\ge0}$.
Examples include polymatroids, unrelated machines, generalized flow scheduling, and scheduling with concave speedup curves, and we refer to~\cite{JagerLZ26} for an in-depth discussion of which polytopes are support submodular.
On such polytopes, we apply the marginal pricing lemma with~$F_\theta=H_\theta$, that is, we determine the prices by the support function itself.
Then tightness of the active set means that the expenses at unit speed equal the active weight, so the resulting pricing scheme is $1$-bounded.

\begin{lemma}
    \label{lem:price-monotone}
    On a support-submodular polytope, the marginal pricing rule with~$F_\theta=H_\theta$ gives a monotone covering $1$-bounded pricing scheme.
\end{lemma}
\begin{proof}
    We verify the four properties of~\Cref{lem:marginal-pricing} for~$F_\theta=H_\theta$.
    \Cref{m:locality} holds since~$H_\theta(\emptyset)=0$ and~$H_\theta(S)$ depends only on the prices and the columns of~$B$ of the jobs in~$S$.
    \Cref{m:coverage} holds trivially, and~\cref{m:submodular} is support submodularity.
    For~\cref{m:price}, let~$j\notin S$ with~$\theta_j=0$.
    By~\Cref{fact:support-function}\ref{fact:sf-continuous}, the marginal contribution~$H_{\theta+ze_j}(S\cup\{j\})-H_\theta(S)$ is continuous and nondecreasing in~$z$, and it tends to infinity, since serving~$j$ alone gives the priced rate~$z\cdot y_j^{\max}$.
    Hence the marginal pricing rule gives a monotone covering pricing scheme, and since the active set is tight after every event, $H_\theta(A)=w(A)$, so the scheme is $1$-bounded.
\end{proof}

\begin{proof}[Proof of~\Cref{thm:main}]
    By~\Cref{lem:price-monotone}, support-submodular polytopes admit a monotone covering $1$-bounded pricing scheme.
    Hence, by~\Cref{cor:cpa-eps} with~$c=1$, Capped Price Allocation with~$\gamma=\eps/2$ is $(1+\eps)$-speed $O(1/\eps^2)$-competitive for every~$\eps\in(0,1]$.
\end{proof}

The arrival rule has an economic interpretation.
To determine the expenses, we fix the prices of the jobs and ask how cheaply the scheduler can buy the resources without undercutting any of its offers.
The arrival rule reverses this question: at unit speed, the arrival of~$j$ raises the budget of the scheduler from~$w(A)$ to~$w(A)+w_j$, and the rule quotes to~$j$ the highest price that this budget can cover while all earlier quotes stay covered.
On a single machine, the entire budget goes to the machine, and the price of~$j$ is the new budget.
With several resources, the scheduler may redistribute the budget, so the arrival price is the optimal value of
\begin{equation*}
    \max_{\beta\in\RR^D_{\geq0}}\Bigl\{\sum_{d\in[D]} B_{dj}\beta_d\Bigm|
    \sum_{d\in[D]}\beta_d \leq w(A)+w_j,\
    \sum_{d\in[D]} B_{di}\beta_d \geq \theta_i\text{ for all }i\in A\Bigr\},
\end{equation*}
whose objective is the cost of the resources for one unit of processing of~$j$.

To see this, let~$\theta$ be the prices just after~$j$ arrives.
By~\Cref{fact:resource-prices}, the price~$\theta_j$ fits the budget if and only if~$H_\theta(A\cup\{j\})\leq w(A)+w_j$.
The arrival price is the least price at which this holds with equality, since~$H_\theta(A)=w(A)$.
At any higher price, the rates that attain~$H_\theta(A\cup\{j\})$ give a strictly larger priced rate, since they serve~$j$ at a positive rate, because rates that serve only~$A$ collect at most~$w(A)$.
Hence the arrival price is the unique price that makes~$A\cup\{j\}$ tight, and the largest price that fits the budget.

This argument applies to every polytope, and support submodularity is exactly what ensures that the arrival price also keeps every subset covered.
Without it, $j$ may add less than~$w_j$ to the value of some tight set~$S\subseteq A$, so that~$S\cup\{j\}$ is not covered, and raising the price of~$j$ would violate $1$-boundedness.
In fact, only support-submodular polytopes admit a monotone covering $1$-bounded pricing scheme on all their instances, even if arrivals may lower earlier prices (\Cref{app:support-submodular-necessary}).
On other polytopes, we therefore have~$c>1$, and in the following subsections, we apply the marginal pricing rule with other submodular functions~$F_\theta$.
Coverage then still follows from~\cref{m:coverage}, but bounding~$H_\theta(A)$ by~$c\cdot w(A)$ requires a separate argument.

\subsection{Resource Scheduling with Substitutes}
\label{sec:rs-s}

In \emph{resource scheduling with substitutes} (RS-S)~\cite{GhodsiZHKSS10,ImKM18}, the jobs share~$D$ divisible resources of unit capacity.
An allocation~$x\geq0$ gives every job~$j$ a share~$x_{jd}$ of every resource~$d$, subject to~$\sum_{j\in J}x_{jd}\leq1$ for every~$d\in[D]$.
Given its shares~$x_j=(x_{jd})_{d\in[D]}$, job~$j$ can run at any rate up to its \emph{utility}
\begin{equation*}
    u_j(x_j) = \Bigl(\sum_{d\in[D]} f_{jd}(x_{jd})^{\rho_j} \Bigr)^{1/\rho'_j},
\end{equation*}
where~$0<\rho_j\leq1$, $\rho'_j\geq\rho_j$, and each~$f_{jd} \colon [0,1]\to\RR_{\geq0}$ is continuous, nondecreasing, and concave, with~$f_{jd}(0) = 0$.
Job~$j$ reveals its weight and utility upon arrival, and every job admits a positive rate.
The utility arises in two steps.
First, the resources make additive contributions~$f_{jd}(x_{jd})^{\rho_j}$, so a smaller contribution of one resource can be offset by a larger contribution of another, which makes the resources substitutes.
Second, the outer power converts the total contribution into a rate.
It is convex if~$\rho'_j<1$, but the condition~$\rho'_j \geq \rho_j$ ensures that~$u_j$ remains concave.

The rate region~$\cP$ consists of all rates~$y\geq 0$ such that~$y_j\leq u_j(x_j)$ for every~$j\in J$ and some allocation~$x$.
It is compact, convex, and downward-closed, but need not be a polytope.
The utilities of the jobs in a set~$S$ determine~$\cP_S$, so~\Cref{thm:framework} and the results of~\Cref{sec:cpa} hold for~$\cP$, with a convex program in place of the linear program~$\CPA_\gamma(t)$, as explained in~\Cref{sec:support-functions,sec:cpa}.
The same holds for~\Cref{lem:marginal-pricing}, whose proof uses the rate region only through~\cref{m:coverage} and through~$H_\theta(\{i\}) = \theta_iy_i^{\max}$.

In general, however, RS-S is not support submodular~\cite[Appendix~C.4]{JagerLZ26}.
The reason is the outer power, which can turn the resources of a single job into complements.
If~$\rho'_i<1$, the outer power in~$u_i$ is convex, so the more job~$i$ receives of one resource, the more an additional unit of another resource is worth to it.
Now suppose that an arriving job~$j$ competes with a job~$i\in S$ for resource~$d$.
If we enlarge~$S$ by jobs that compete with~$i$ for the other resources, then~$i$ receives less of them, so resource~$d$ becomes less valuable to~$i$, and~$j$ can take~$d$ from~$i$ at a lower loss.
Hence, the marginal contribution of~$j$ to the support value can increase when~$S$ grows.

To make the resources substitutes again, we raise the rates to a power~$\rho \in (0,1]$.
Since~$y_j \leq u_j(x_j)$ if and only if~$y_j^\rho \leq u_j(x_j)^\rho$, the vectors~$(y_j^\rho)_{j \in J}$ with~$y \in \cP$ form the rate region of the RS-S instance with the utilities~$u_j^\rho$, that is, with~$\rho'_j / \rho$ in place of~$\rho'_j$.
If~$\rho \leq \rho'_j$ for every job~$j$, all outer powers of this \emph{transformed instance} are concave, so the more a job receives of one resource, the less an additional unit of another resource is worth to it.
We assume that such a~$\rho$ is known in advance.
The best choice is~$\rho = \min\{1, \min_{j \in J} \rho'_j\}$, but every positive lower bound on this value works as well.
We show that the transformed instance is support submodular by reducing it to generalized flow scheduling.

In \emph{generalized flow scheduling}~\cite{ChenIP25,JagerLZ26}, the jobs are nodes of a directed multigraph~$G = (V,E)$, in which every arc~$e$ has a capacity~$c_e > 0$ and a gain~$\gamma_e > 0$, so that~$\gamma_e z_e$ units of flow leave~$e$ if~$z_e$ units enter it.
The net outflow of a flow~$z$ at a node~$v$ is~$\partial z(v) \coloneqq \sum_{e \in \delta^+(v)} z_e - \sum_{e \in \delta^-(v)} \gamma_e z_e$.
Every node~$v$ has an excess capacity~$b_v$, with~$b_j \geq 0$ for every job~$j$, and a flow~$z$ is feasible if~$0 \leq z \leq c$ and~$\partial z(v) \leq b_v$ for every node~$v$, with equality for the nodes of a given set~$V_= \subseteq V \setminus J$.
The rate polytope consists of all~$y \geq 0$ such that~$y_j \leq \partial z(j)$ for every job~$j$ and some feasible flow~$z$, and it is support submodular~\cite[Proposition~4.4]{JagerLZ26}.

\begin{figure}[tb]
    \centering
    \begin{tikzpicture}[
        >=latex,
        lab/.style={font=\footnotesize},
        vert/.style={circle, fill=black, inner sep=1.2pt},
        arc/.style={->, semithick, shorten >=1.5pt, shorten <=1.5pt},
        num/.style={font=\footnotesize, fill=white, inner sep=1pt}
    ]
        \begin{scope}[x=1cm, y=1cm]
            \coordinate (j1) at (0,0.8);
            \coordinate (j2) at (0,-0.8);
            \coordinate (m1) at (1.8,0.8);
            \coordinate (m2) at (1.8,-0.8);
            \coordinate (v1) at (3.6,0.8);
            \coordinate (v2) at (3.6,-0.8);
            \coordinate (t) at (5.0,0);

            \foreach \j/\m in {j1/m1,j2/m2} {
                \draw[arc, col6] (\j) to[bend left=15] (\m);
                \draw[arc, col6] (\j) to[bend right=15] (\m);
            }
            \foreach \m in {m1,m2} {
                \foreach \v in {v1,v2} {
                    \draw[arc, col5] (\m) to[bend left=9] (\v);
                    \draw[arc, col5] (\m) to[bend right=9] (\v);
                }
            }
            \draw[arc] (v1) -- node[num] {$1$} (t);
            \draw[arc] (v2) -- node[num] {$1$} (t);
            \foreach \v in {j1,j2,m1,m2,v1,v2,t} \node[vert] at (\v) {};

            \node[lab, left] at (j1) {$j$};
            \node[lab, left] at (j2) {$j'$};
            \node[lab, above] at (m1) {$m_j$};
            \node[lab, below] at (m2) {$m_{j'}$};
            \node[lab, above] at (v1) {$v_1$};
            \node[lab, below] at (v2) {$v_2$};
            \node[lab, right] at (t) {$t$};
            \node[lab, text=col6!85!black] at (0.9,1.45) {pieces of~$g_j$};
            \node[lab, text=col5!85!black] at (2.7,1.45) {pieces of~$h_{jd}$};
            \node[lab] at (2.5,-1.65) {(a) network};
        \end{scope}

        \begin{scope}[xshift=6.6cm, yshift=-1.2cm, x=3.6cm, y=0.85cm]
            \draw[->] (0,0) -- (1.12,0) node[lab, right] {$\rho$};
            \draw[->] (0,0) -- (0,3.1) node[lab, above] {$c_\rho$};
            \node[lab, below left] at (0,0) {$0$};
            \draw (1,0) -- ++(0,-2pt) node[lab, below] {$1$};
            \foreach \y/\ticktext in {1/1,2.71828/e}
                \draw (0,\y) -- ++(-2pt,0) node[lab, left] {$\ticktext$};
            \draw[col6, thick] plot[smooth] coordinates {
                (0,2.71828) (0.05,2.6500) (0.1,2.5812) (0.15,2.5117) (0.2,2.4414) (0.25,2.3704)
                (0.3,2.2985) (0.35,2.2256) (0.4,2.1517) (0.45,2.0765) (0.5,2.0000)
                (0.55,1.9219) (0.6,1.8420) (0.65,1.7600) (0.7,1.6753) (0.75,1.5874)
                (0.8,1.4953) (0.85,1.3976) (0.9,1.2915) (0.925,1.2337) (0.95,1.1708)
                (0.97,1.1145) (0.98,1.0831) (0.99,1.0476) (0.995,1.0270) (1,1.0000)
            };
            \fill[col6] (0,2.71828) circle (1.6pt);
            \fill[col6] (1,1) circle (1.6pt);
            \node[lab, text=col6!85!black, anchor=south west, inner sep=2pt] at (0.42,2.05)
                {$c_\rho = (1-\rho)^{-(1-\rho)/\rho}$};
            \node[lab] at (0.55,-0.53) {(b) factor~$c_\rho$};
        \end{scope}
    \end{tikzpicture}
    \caption{(a)~The generalized flow network in the proof of~\Cref{lem:rs-s-powered} for two jobs and two resources, where every function has two linear pieces.
    The arcs to the sink~$t$ have capacity~$1$.
    (b)~The factor~$c_\rho$ for~$0 \leq \rho \leq 1$.}
    \label{fig:rs-s}
\end{figure}
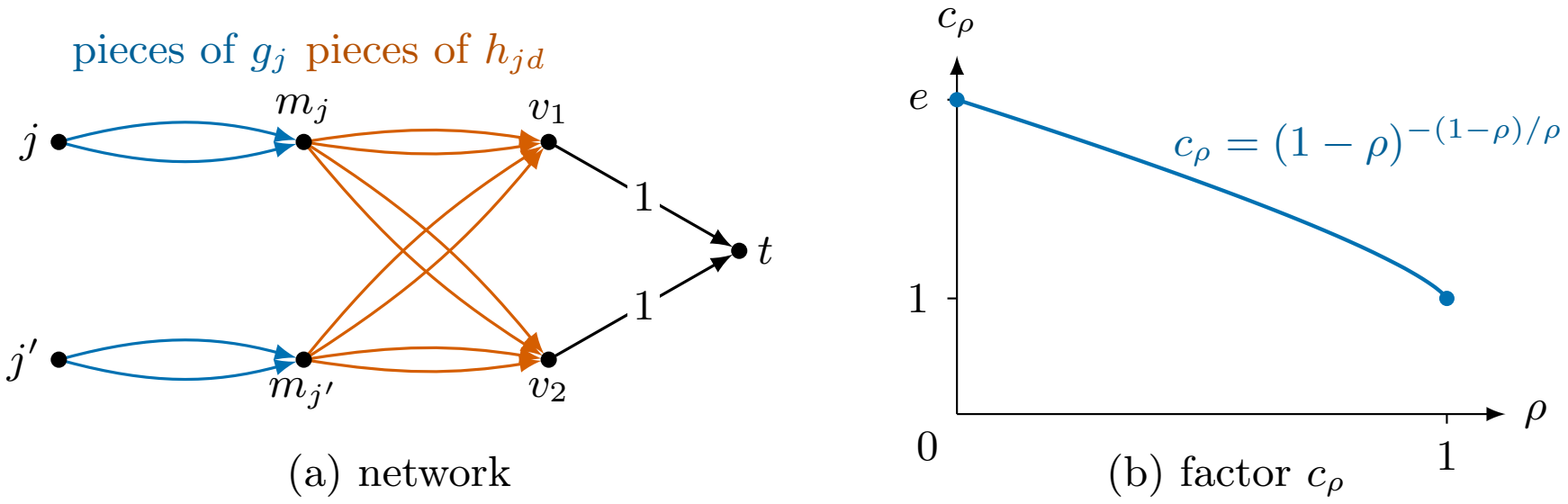

\begin{lemma}
    \label{lem:rs-s-powered}
    If~$\rho \leq \rho'_j$ for every job~$j$, then the transformed instance is support submodular.
\end{lemma}
\begin{proof}
    We write~$u_j(x_j)^\rho = g_j\bigl(\sum_{d \in [D]} h_{jd}(x_{jd})\bigr)$, where~$h_{jd} \coloneqq f_{jd}^{\rho_j}$ and~$g_j(v) \coloneqq v^{\rho / \rho'_j}$.
    These functions are continuous, nondecreasing, and concave, and they vanish at zero.

    Suppose first that these functions are also piecewise linear.
    The value of such a function at~$v$ is the largest total that its linear pieces give for a total length of~$v$, and filling the pieces in the order of decreasing slope achieves it.
    Hence, we can realize a piece of slope~$s > 0$ and length~$\ell$ by an arc with capacity~$s \ell$ and gain~$1/s$, along which every unit of rate consumes~$1/s$ units of its input, and we omit pieces of slope zero.
    We construct a network with the jobs, a node~$m_j$ for every job~$j$, a node~$v_d$ for every resource~$d$, and a sink~$t$ (see~\Cref{fig:rs-s}(a)).
    The pieces of~$g_j$ give such arcs from~$j$ to~$m_j$, and the pieces of~$h_{jd}$ give such arcs from~$m_j$ to~$v_d$.
    Every~$v_d$ has an arc to~$t$ with capacity~$1$ and unit gain.
    The nodes~$m_j$ and~$v_d$ have the fixed excess~$0$, and we set~$b_t \coloneqq 0$ and~$b_j \coloneqq g_j\bigl(\sum_{d \in [D]} h_{jd}(1)\bigr)$.

    Let~$z$ be a feasible flow, and let~$x_{jd}$ be the flow that arrives at~$v_d$ from~$m_j$.
    By conservation at~$v_d$, we have~$\sum_{j \in J} x_{jd} \leq 1$, so~$x$ is an allocation.
    The flow that leaves~$m_j$ towards~$v_d$ is at most~$h_{jd}(x_{jd})$, so by conservation at~$m_j$, at most~$\sum_{d \in [D]} h_{jd}(x_{jd})$ units arrive at~$m_j$.
    Since~$g_j$ is nondecreasing, the flow that leaves~$j$ is thus at most~$g_j\bigl(\sum_{d \in [D]} h_{jd}(x_{jd})\bigr)$, that is, $\partial z(j) \leq u_j(x_j)^\rho$.
    Conversely, filling the pieces in the order of decreasing slope turns every allocation~$x$ into a feasible flow~$z$ with~$\partial z(j) = u_j(x_j)^\rho$ for every job~$j$.
    Hence, the rate region of the transformed instance is the rate polytope of this generalized flow scheduling instance, which is support submodular~\cite[Proposition~4.4]{JagerLZ26}.

    For general functions, we replace~$g_j$ and~$h_{jd}$ by their piecewise-linear interpolants on a grid of mesh~$\delta > 0$.
    As~$\delta \to 0$, the resulting utilities converge to~$u_j^\rho$ uniformly, since~$g_j$ is uniformly continuous.
    Hence, the support values converge, and submodularity carries over to the limit.
\end{proof}

We now transform the priced rates in the same way.
If job~$j$ runs at rate~$y_j$, we measure its priced rate in units of its cap, $q_j \coloneqq \theta_j y_j / w_j$, raise it to the power~$\rho$, and normalize the result to
\begin{equation*}
    \varphi_\rho(q) \coloneqq 1 + \frac{q^\rho - 1}{\rho}.
\end{equation*}
The normalization ensures that~$\varphi_\rho(1) = \varphi'_\rho(1) = 1$, so at the cap, where job~$j$ pays exactly enough to cover its own waiting, the transformation preserves both the priced rate and its slope.
We call~$w_j \varphi_\rho(q_j)$ the \emph{transformed priced rate} of~$j$ and define
\begin{equation*}
    F_\theta(S) \coloneqq \max_{y \in \cP_S} \sum_{j \in S} w_j \varphi_\rho\Bigl(\frac{\theta_j y_j}{w_j}\Bigr).
\end{equation*}
For~$\rho = 1$, the transformation is the identity, and~$F_\theta = H_\theta$.
For~$\rho < 1$, it is strictly concave and thus lies below its tangent~$q \mapsto q$ at the cap, so~$F_\theta \leq H_\theta$.
Expanding~$\varphi_\rho$ gives
\begin{equation*}
    F_\theta(S) = \Bigl(1 - \frac{1}{\rho}\Bigr) w(S) + \frac{1}{\rho} \max_{y \in \cP_S} \sum_{j \in S} w_j^{1-\rho} \theta_j^\rho y_j^\rho,
\end{equation*}
where the maximum is the support value of the transformed instance on~$S$ at the prices~$w_j^{1-\rho} \theta_j^\rho$.
Since~$w(S)$ is modular, $F_\theta$ is submodular by~\Cref{lem:rs-s-powered}.
Without the normalization, $F_\theta(S) - w(S)$ would be scaled by~$\rho$, so the normalization changes neither which sets are covered nor which are tight.
As~$\rho \to 0$, the transformation tends to~$\varphi_0(q) \coloneqq 1 + \log q$, which also satisfies~$\varphi_0(1) = \varphi'_0(1) = 1$.
We set~$\log 0 \coloneqq -\infty$ and define~$F_\theta(S)$ for~$\rho = 0$ in the same way, for prices that are positive on~$S$.
We return to this case in~\Cref{subsec:PF-submodular}.

The next lemma turns coverage and tightness with respect to~$F_\theta$ into the properties of a pricing scheme.
We state it for every convex rate region and every~$\rho \in [0,1)$, since we also use it for~$\rho = 0$.
Its factor is
\begin{equation*}
    c_\rho \coloneqq (1-\rho)^{-(1-\rho)/\rho}
\end{equation*}
for~$\rho \in (0,1)$, and we set~$c_0 \coloneqq e$ and~$c_1 \coloneqq 1$, which are its limits.
As~$\rho$ increases from~$0$ to~$1$, the factor~$c_\rho$ decreases from~$e$ to~$1$ (see~\Cref{fig:rs-s}(b)).

Coverage follows from~$\varphi_\rho(q) \leq q$.
For boundedness, we compare~$\theta$ with auxiliary prices~$\sigma$ at which the rates attaining~$F_\theta(A)$ also maximize the priced rate.
Below its cap, the transformed priced rate of a job grows faster than its priced rate, and above its cap, more slowly.
Relative to~$\sigma$, a job therefore receives a discount below its cap and pays a premium above it.
Discounts only lower the expenses, and premiums are bounded, since removing a job lowers~$F_\theta(A)$ by at most its weight.

\begin{lemma}
    \label{lem:transformed-prices}
    Let~$\rho \in [0,1)$, and let~$\theta$ be prices that are positive on a set~$A \subseteq J$.
    If~$F_\theta(S) \geq w(S)$ for every~$S \subseteq A$ and~$F_\theta(A) = w(A)$, then~$H_\theta(S) \geq w(S)$ for every~$S \subseteq A$ and~$H_\theta(A) \leq c_\rho \cdot w(A)$.
\end{lemma}
\begin{proof}
    Since~$\varphi_\rho(q) \leq q$, we have~$H_\theta(S) \geq F_\theta(S) \geq w(S)$ for every~$S \subseteq A$.

    By strict concavity of~$\varphi_\rho$, unique rates~$y^*$ attain~$F_\theta(A)$.
    Let~$q_j \coloneqq \theta_j y_j^* / w_j$ for~$j \in A$.
    For~$\rho > 0$, tightness of~$A$ means that~$\sum_{j \in A} w_j q_j^\rho = w(A)$.
    We first show that~$y_j^* > 0$ for every~$j \in A$.
    For~$\rho = 0$, this holds since~$F_\theta(A)$ is finite.
    For~$\rho > 0$, suppose that~$y_j^* = 0$, and let~$z \in \cP_{\{j\}}$ attain~$H_\theta(\{j\})$, so that~$\theta_j z_j \geq w_j$.
    For~$0 < \delta < 1$, consider the rates~$(1-\delta) y^* + \delta z \in \cP_A$.
    They raise the transformed priced rate of~$j$ by at least~$w_j (\varphi_\rho(\delta) - \varphi_\rho(0)) = w_j \delta^\rho / \rho$.
    They lower that of every other job~$i \in A$ by~$w_i q_i^\rho (1 - (1-\delta)^\rho) / \rho \leq \delta w_i q_i^\rho / \rho$, so by tightness of~$A$, they lower the total by at most~$\delta w(A) / \rho$.
    As~$\rho < 1$, the gain exceeds the loss for sufficiently small~$\delta$, which contradicts the optimality of~$y^*$.

    We define the auxiliary prices~$\sigma_j \coloneqq \theta_j \varphi'_\rho(q_j) = \theta_j q_j^{\rho-1}$ for~$j \in A$ and~$\sigma_j \coloneqq 0$ for~$j \notin A$.
    Thus, $\sigma_j$ is the derivative of the transformed priced rate of~$j$ with respect to its rate at~$y_j^*$.
    By first-order optimality of~$y^*$, we have~$\langle \sigma, y - y^* \rangle \leq 0$ for every~$y \in \cP_A$, so~$y^*$ also attains~$H_\sigma(A)$, and
    \begin{equation*}
        H_\sigma(A) = \langle \sigma, y^* \rangle = \sum_{j \in A} w_j q_j \varphi'_\rho(q_j) = \sum_{j \in A} w_j q_j^\rho = w(A),
    \end{equation*}
    where the last step uses tightness of~$A$ for~$\rho > 0$ and is immediate for~$\rho = 0$.
    The price of~$j$ differs from its auxiliary price by the factor~$\theta_j / \sigma_j = q_j^{1-\rho}$, which is a discount if~$q_j < 1$ and a premium if~$q_j > 1$.

    To bound the premium of a job~$j \in A$, let~$y'$ attain~$F_\theta(A \setminus \{j\})$.
    By concavity, the transformed priced rate of every job~$i \in A \setminus \{j\}$ lies below its tangent at~$y_i^*$, that is,
    \begin{equation*}
        w_i \varphi_\rho\Bigl(\frac{\theta_i y'_i}{w_i}\Bigr) \leq w_i \varphi_\rho(q_i) + \sigma_i (y'_i - y_i^*).
    \end{equation*}
    Since~$y' \in \cP_A$ and~$y'_j = 0$, we have~$\sum_{i \in A \setminus \{j\}} \sigma_i (y'_i - y_i^*) \leq \sigma_j y_j^* = w_j q_j \varphi'_\rho(q_j)$.
    Summing the tangent inequalities over~$A \setminus \{j\}$ thus gives
    \begin{equation*}
        F_\theta(A \setminus \{j\}) \leq F_\theta(A) - w_j \bigl(\varphi_\rho(q_j) - q_j \varphi'_\rho(q_j)\bigr).
    \end{equation*}
    The bracket is the height at which the tangent to~$\varphi_\rho$ at~$q_j$ meets the vertical axis.
    On the other hand, $F_\theta(A \setminus \{j\}) \geq w(A \setminus \{j\}) = F_\theta(A) - w_j$ by assumption, so this height is at most~$1$.
    For~$\rho > 0$, this means that~$(1-\rho) q_j^\rho \leq 1$, and for~$\rho = 0$, it means that~$\log q_j \leq 1$.
    In both cases, the premium satisfies~$\theta_j / \sigma_j = q_j^{1-\rho} \leq c_\rho$.
    As this holds for every~$j \in A$, we have~$H_\theta(A) \leq c_\rho H_\sigma(A) = c_\rho \cdot w(A)$.
\end{proof}

We now return to RS-S, where we maintain the prices by the marginal pricing rule with~$F_\theta$.

\begin{lemma}
    \label{lem:rs-s-prices}
    The marginal pricing rule with~$F_\theta$ gives a monotone covering $c_\rho$-bounded pricing scheme for RS-S.
\end{lemma}
\begin{proof}
    We verify the properties of the marginal pricing lemma~(\Cref{lem:marginal-pricing}).
    \Cref{m:locality} holds, since~$F_\theta(\emptyset) = 0$ and, for fixed~$\rho$, the value~$F_\theta(S)$ depends only on the prices, weights, and utilities of the jobs in~$S$.
    \Cref{m:coverage} holds since~$F_\theta \leq H_\theta$, and~\cref{m:submodular} holds since~$F_\theta$ is submodular.
    For~\cref{m:price}, the marginal contribution of an arriving job~$j$ is continuous in its price by compactness of~$\cP$ and continuity of~$\varphi_\rho$, and it is nondecreasing since~$\varphi_\rho$ is increasing.
    It tends to infinity, since~$\varphi_\rho$ is unbounded and~$j$ alone can run at a positive rate.

    Hence, the prices are monotone, and at all times, $F_\theta(S) \geq w(S)$ for every~$S \subseteq A$ and~$F_\theta(A) = w(A)$.
    By~\cref{m:coverage}, they are covering, so in particular, they are positive on~$A$.
    For~$\rho = 1$, we have~$H_\theta(A) = F_\theta(A) = w(A)$, and for~$\rho < 1$, \Cref{lem:transformed-prices} gives~$H_\theta(A) \leq c_\rho \cdot w(A)$.
\end{proof}

\begin{corollary}
    \label{cor:rs-s-flow-time}
    On RS-S, $\CPA_{\eps/2}$ with the pricing scheme of~\Cref{lem:rs-s-prices} is $(1+\eps) c_\rho$-speed $O(1/\eps^2)$-competitive for minimizing the total weighted flow time, for every~$\eps \in (0,1]$.
\end{corollary}
\begin{proof}
    This follows from~\Cref{lem:rs-s-prices,cor:cpa-eps}.
\end{proof}

This guarantee requires the parameter~$\rho$ in advance.
Without it, we can still use that every RS-S instance is PF-monotone~\cite{ImKM18}, so the pricing scheme of the next subsection is $e$-bounded on RS-S.
Knowing~$\rho$ thus improves the factor from~$e$ to~$c_\rho$.

\subsection{PF-Submodular Polytopes}
\label{subsec:PF-submodular}

We now turn to the limit~$\rho = 0$, where~$\varphi_0(q) = 1 + \log q$ and~$c_0 = e$.
The logarithm separates the prices from the rates, which leads to the convex program of Proportional Fairness.
We define PF-submodular polytopes, show that they contain the PF-monotone polytopes of Im, Kulkarni, and Munagala~\cite{ImKM18}, and give an $e$-bounded pricing scheme for them in closed form.
We state the definitions and results for polytopes, but they extend to every convex rate region as defined in~\Cref{sec:support-functions}, such as those of RS-S, with the same proofs.

For weights~$w>0$ and a set of jobs~$S \subseteq J$, the optimal value of the convex program of Proportional Fairness (PF) on~$S$ is
\begin{equation*}
    \pf_w(S) \coloneqq \max_{y \in \cP_S} \sum_{i \in S} w_i \log y_i,
\end{equation*}
where~$\log 0 \coloneqq -\infty$ and~$\pf_w(\emptyset) \coloneqq 0$.
Averaging rates that serve one job at a time gives rates that are positive on~$S$, so~$\pf_w(S)$ is finite.
By strict concavity, it is attained by unique rates~$y^\pf(S)$, the \emph{PF rates}, which are positive on~$S$.
Their first-order optimality condition is
\begin{equation}
    \sum_{i \in S} \frac{w_i}{y_i^\pf(S)} y_i
    \leq w(S)
    \qquad \text{for every } y \in \cP_S,
    \label{eq:pf-static-prices}
\end{equation}
since the directional derivative~$\sum_{i \in S} w_i (y_i - y_i^\pf(S)) / y_i^\pf(S)$ of the PF objective at~$y^\pf(S)$ towards~$y$ is nonpositive.
For~$\rho = 0$ and prices that are positive on~$S$, the function~$F_\theta$ of~\Cref{sec:rs-s} becomes
\begin{equation*}
    F_\theta(S)
    = \max_{y \in \cP_S} \sum_{i \in S} w_i \Bigl(1 + \log \frac{\theta_i y_i}{w_i}\Bigr)
    = w(S) + \sum_{i \in S} w_i \log \frac{\theta_i}{w_i} + \pf_w(S).
\end{equation*}
The first two terms are modular and do not depend on the rates.
Hence, the PF rates attain~$F_\theta(S)$ at all prices, and~$F_\theta$ is submodular if and only if~$\pf_w$ is.

A polytope~$\cP$ is \emph{PF-monotone}~\cite{ImKM18} if, for all positive weights, the PF rate of a job never increases when other jobs are added, that is,
\begin{equation*}
    y_j^\pf(S) \geq y_j^\pf(T) \qquad \text{for every } j \in S \subseteq T \subseteq J.
\end{equation*}
We call~$\cP$ \emph{PF-submodular} if~$\pf_w$ is submodular for all positive weights~$w$, that is, if the marginal contribution of a job to the PF objective never increases when other jobs are added:
\begin{equation*}
    \pf_w(S) - \pf_w(S \setminus \{j\})
    \geq \pf_w(T) - \pf_w(T \setminus \{j\})
    \qquad \text{for every } j \in S \subseteq T \subseteq J.
\end{equation*}

\begin{lemma}
    \label{lem:pf-monotone-submodular}
    Every PF-monotone polytope is PF-submodular.
\end{lemma}
\begin{proof}
    Let~$j \in S \subseteq T$.
    The idea is to add~$j$ gradually by raising its weight from~$0$ to~$w_j$.
    While its weight grows, the optimal PF objective on a set~$U \ni j$ changes from~$\pf_w(U \setminus \{j\})$ to~$\pf_w(U)$, and its derivative is the logarithm of the current PF rate of~$j$.
    By PF-monotonicity, this rate is at least as large for~$U = S$ as for~$U = T$, so the net change is at least as large as well.

    To make this precise, let~$w^t$ be the weights~$w$ with~$w_j$ replaced by~$t > 0$, and for~$U \in \{S, T\}$, let~$g_U(t) \coloneqq \pf_{w^t}(U)$, so that~$g_U(w_j) = \pf_w(U)$.
    We first show that~$g_U(t)$ tends to~$\pf_w(U \setminus \{j\})$ as~$t \to 0$.
    For every~$y \in \cP_U$, setting the rate of~$j$ to zero gives rates in~$\cP_{U \setminus \{j\}}$, and~$y_j \leq y_j^{\max}$, so
    \begin{equation*}
        g_U(t) \leq \pf_w(U \setminus \{j\}) + t \log y_j^{\max}.
    \end{equation*}
    Conversely, for~$0 < t < 1$, the rates~$(1-t) y^\pf(U \setminus \{j\}) + t y_j^{\max} e_j$ lie in~$\cP_U$ by convexity, so
    \begin{equation*}
        g_U(t) \geq \pf_w(U \setminus \{j\}) + w(U \setminus \{j\}) \log(1-t) + t \log(t y_j^{\max}).
    \end{equation*}
    Both bounds tend to~$\pf_w(U \setminus \{j\})$ as~$t \to 0$.

    Next, we determine the derivative of~$g_U$.
    For fixed rates~$y$, the PF objective~$\sum_{i \in U \setminus \{j\}} w_i \log y_i + t \log y_j$ at the weights~$w^t$ is affine in~$t$ with slope~$\log y_j$.
    Thus, $g_U$ is the maximum of these affine functions and therefore convex.
    Moreover, the affine function of the PF rates on~$U$ at the weights~$w^t$ touches~$g_U$ at~$t$ and lies below~$g_U$ everywhere.
    Hence, wherever~$g_U$ is differentiable, its derivative~$g'_U(t)$ equals the slope of this function, that is, the logarithm of the PF rate of~$j$ on~$U$ at the weights~$w^t$.
    Since a finite convex function on~$(0,\infty)$ is locally absolutely continuous, we have~$g_U(w_j) - g_U(\delta) = \int_\delta^{w_j} g'_U(t) \dd t$ for every~$\delta > 0$.
    Letting~$\delta \to 0$, we obtain
    \begin{equation*}
        \pf_w(U) - \pf_w(U \setminus \{j\}) = \int_0^{w_j} g'_U(t) \dd t.
    \end{equation*}

    Finally, the weights~$w^t$ are positive, so by PF-monotonicity, the PF rate of~$j$ on~$S$ at the weights~$w^t$ is at least its PF rate on~$T$.
    Hence, $g'_S(t) \geq g'_T(t)$ for almost every~$t > 0$, and comparing the integrals for~$S$ and~$T$ gives the desired inequality.
\end{proof}

PF-monotone polytopes include polymatroids~\cite{ImKM18} and the rate polytopes of generalized flow scheduling~\cite{JagerLZ26}, and the rate regions of RS-S are PF-monotone as well~\cite{ImKM18}.

By the second expression for~$F_\theta$, the marginal contribution of a job~$j \in S$ is
\begin{equation*}
    F_\theta(S) - F_\theta(S \setminus \{j\})
    = w_j + w_j \log \frac{\theta_j}{w_j} + \pf_w(S) - \pf_w(S \setminus \{j\}).
\end{equation*}
It equals~$w_j$ if and only if the last three terms cancel, that is, if
\begin{equation*}
    \theta_j = w_j \exp\Bigl(\frac{\pf_w(S \setminus \{j\}) - \pf_w(S)}{w_j}\Bigr),
\end{equation*}
and it is larger at any higher price.
To interpret this price, note that at the price~$w_j / y_j^\pf(S)$, job~$j$ pays exactly its cap at its PF rate.
The price above is this price times a factor that makes up for the loss of the other jobs in the PF objective when PF also serves~$j$.
The reciprocal of this factor also appears in the Partial Allocation mechanism of Cole, Gkatzelis, and Goel~\cite{ColeGG13}.
The factor is at most~$e$.
Indeed, applying the first-order condition to~$y^\pf(S \setminus \{j\})$ and using~$\log u \leq u - 1$, we obtain, as in~\cite[Section~4.1]{ImKM18},
\begin{equation*}
    \pf_w(S \setminus \{j\}) - \pf_w(S)
    = \sum_{i \in S \setminus \{j\}} w_i \log \frac{y^\pf_i(S \setminus \{j\})}{y_i^\pf(S)} - w_j \log y_j^\pf(S)
    \leq w_j - w_j \log y_j^\pf(S).
\end{equation*}
Hence, the price above is at most~$e \cdot w_j / y_j^\pf(S)$, so a job never pays more than~$e$ times the price at which it exactly covers its own waiting.

The price depends on~$S$ only through the marginal contribution of~$j$ to~$\pf_w$, which can only increase when other jobs complete, by PF-submodularity.
We therefore use the active prefix~$S = A_{\preceq j}$ of~$j$ and, with~$A_{\prec j} \coloneqq A_{\preceq j} \setminus \{j\}$, obtain the \emph{PF prefix prices}
\begin{equation*}
    \theta_j 
    \coloneqq \begin{cases}
        w_j \exp\Bigl(\frac{\pf_w(A_{\prec j}) - \pf_w(A_{\preceq j})}{w_j}\Bigr)&\text{if } j\in A, \\
        0 &\text{if } j\notin A.
    \end{cases}
\end{equation*}

\begin{lemma}
    \label{lem:monotone-psp-prices}
    On PF-submodular polytopes, the PF prefix prices form a monotone covering $e$-bounded pricing scheme.
    Moreover, at the price level~$\frac12$, the PF rates earn at least half of the active weight, that is, $\In(\theta/2, y^\pf(A)) \geq \frac12 \cdot w(A)$.
\end{lemma}
\begin{proof}
    We show that the prices are monotone and that, at all times, $F_\theta(S) \geq w(S)$ for every~$S \subseteq A$ and~$F_\theta(A) = w(A)$.
    Then~\Cref{lem:transformed-prices} with~$\rho = 0$ and~$c_0 = e$ shows that they are covering and $e$-bounded.

    While a job~$j$ is active, its active prefix can only shrink.
    By PF-submodularity, the marginal contribution~$\pf_w(A_{\preceq j}) - \pf_w(A_{\prec j})$ can then only increase, so the price of~$j$ never increases.

    For coverage, fix~$S \subseteq A$ and add its jobs in release order.
    When we add a job~$j$ to the set~$S'$ of the earlier jobs of~$S$, we have~$S' \cup \{j\} \subseteq A_{\preceq j}$.
    By the definition of~$\theta_j$, the value of~$F_\theta$ increases by
    \begin{equation*}
        w_j + \bigl(\pf_w(S' \cup \{j\}) - \pf_w(S')\bigr) - \bigl(\pf_w(A_{\preceq j}) - \pf_w(A_{\prec j})\bigr)
        \geq w_j,
    \end{equation*}
    where the inequality is PF-submodularity.
    Hence, $F_\theta(S) \geq w(S)$.
    For~$S = A$, we have~$S' \cup \{j\} = A_{\preceq j}$ in every step, so equality holds throughout, and~$F_\theta(A) = w(A)$.

    For the income, let~$q_j \coloneqq \theta_j y_j^\pf(A) / w_j$ for~$j \in A$.
    Since~$A_{\preceq j} \subseteq A$, PF-submodularity and the bound on the price above for~$S = A$ give
    \begin{equation*}
        \theta_j
        \leq w_j \exp\Bigl(\frac{\pf_w(A \setminus \{j\}) - \pf_w(A)}{w_j}\Bigr)
        \leq e \cdot \frac{w_j}{y_j^\pf(A)},
    \end{equation*}
    so~$q_j \leq e$.
    Since~$1 + \log q \leq q$ for all~$q > 0$ and~$1 + \log q \leq 2$ for~$q \leq e$, we have~$1 + \log q_j \leq \min\{q_j, 2\}$.
    As the PF rates attain~$F_\theta(A)$ and~$A$ is tight, we obtain
    \begin{equation*}
        2 \In(\theta/2, y^\pf(A))
        = \sum_{j \in A} w_j \min\{q_j, 2\}
        \geq \sum_{j \in A} w_j (1 + \log q_j)
        = F_\theta(A)
        = w(A).
        \qedhere
    \end{equation*}
\end{proof}

The PF prefix prices are exactly the prices that the marginal pricing rule maintains with~$F_\theta$.
At an arrival of~$j$, the rule chooses the price at which the marginal contribution of~$j$ to~$F_\theta(A \cup \{j\})$ equals~$w_j$, which is~$\theta_j$, since~$A \cup \{j\} = A_{\preceq j}$.
After a departure, the rule lowers the prices of the remaining jobs in release order.
When it reaches a job~$j$, the earlier jobs already have their new PF prefix prices, and the later jobs still have prices at least as high.
Hence, at the price~$\theta_j$, every subset of~$A$ is covered, as in the proof above, and~$A_{\preceq j}$ is tight.
At any higher price, every set that contains~$j$ has a value strictly above its weight, so the rule stops exactly at~$\theta_j$.

\begin{corollary}
    \label{cor:monotone-psp-cpa}
    On PF-submodular polytopes, $\CPA_{1/2}$ with the PF prefix prices is $(e+\eps)$-speed $O(1/\eps)$-competitive for minimizing the total weighted flow time, for every~$\eps \in (0,1]$.
\end{corollary}
\begin{proof}
    By~\Cref{lem:monotone-psp-prices}, the PF rates earn at least~$\frac12 \cdot w(A)$ at the prices~$\theta/2$ for every active set~$A$.
    Since~$\CPA_{1/2}$ maximizes the income at these prices over all rates in~$\cP_A$, it earns at least as much, and its schedule is feasible by~\Cref{lem:cpa-feasible}.
    The prices~$\theta/2$ are monotone and~$\frac{e}{2}$-bounded, so~\Cref{thm:framework} with~$\lambda = \frac12$, $\frac{e}{2}$ in place of~$c$, and~$\eta = e + \eps$ gives the ratio~$\frac{\eta}{\eta/2 - e/2} = \frac{2(e+\eps)}{\eps} = O(1/\eps)$.
\end{proof}

\subsection{General Polytopes}
\label{sec:general-polytopes}

Consider an arbitrary rate polytope~$\cP=\{y \in \RR^n_{\geq0}\mid By\leq \ones\}$ with~$D$ resources.
Let~$\Delta$ be a known upper bound on the column sparsity of~$B$, that is, on the number of resources used by any job.
Using the marginal pricing lemma, we construct a monotone covering~$O(\log \Delta)$-bounded pricing scheme.
With these prices, Capped Price Allocation is constant competitive at speed~$O(\log \Delta)$ for~$\Delta\ge 2$.
On sparse binary polytopes, this improves the speed bound of~\Cref{sec:sparse-binary} from linear to logarithmic in~$\Delta$, although the bound of~\Cref{sec:sparse-binary} also holds for every polytope between a sparse binary polytope and its integer hull.
Furthermore, this guarantee also applies to arbitrary nonnegative entries of~$B$.
Taking~$\Delta = D$ thus gives an~$O(\log D)$-speed bound for general polytopes.

In the previous two applications, we defined~$F_\theta(S)$ by maximizing over~$\cP_S$ and used the structure of~$\cP$ to prove that~$F_\theta$ is submodular.
On a general polytope, adding two jobs to~$S$ may increase~$H_\theta(S)$ even though neither job alone would increase it.
We therefore take a different approach.
For coverage, it suffices to exhibit any~$y\in\cP_S$ with~$\langle\theta,y\rangle \geq w(S)$, because then~$H_\theta(S) \geq w(S)$.
We therefore construct a simple allocation and define~$F_\theta(S)$ to be a submodular lower bound on its priced rate.

Fix a set~$S\subseteq J$ and prices~$\theta$ positive on~$S$.
A natural first attempt is to serve every job~$j\in S$ at rate~$w_j/\theta_j$, so that each job pays for its own waiting.
However, these rates may exceed the capacity of some resource.
Since coverage compares totals, we propose to serve a subset of the jobs at twice these rates.
Each such job contributes~$w_j$ for itself and another~$w_j$ for the jobs we leave out.
Indeed, for~$K\subseteq S$, setting~$y_j^K \coloneqq 2w_j/\theta_j$ for~$j\in K$ and~$y_j^K\coloneqq 0$ otherwise gives
\begin{equation*}
    \langle\theta,y^K\rangle = 2w(K).
\end{equation*}
Thus we want~$w(K) \geq w(S)/2$.
For given prices, our goal is to construct~$K=K_\theta(S)$ so that~$y^K\in\cP_S$.
To construct~$K$, we first consider each resource separately.
For each resource~$d$, write~$S_d \coloneqq \{i\in S\mid B_{di}>0\}$ for the jobs in~$S$ that use~$d$.
Fix a resource~$d$ and consider the jobs in~$S_d$.
Since each job we keep contributes twice its weight in priced rate, we would like to collect as much priced rate as possible from the one unit of~$d$ available to us.
To obtain one unit of priced rate from~$j$, we need to process it at rate~$1/\theta_j$, which requires
\begin{equation*}
    a_{dj} \coloneqq \frac{B_{dj}}{\theta_j}
\end{equation*}
units of~$d$.
We therefore give priority on~$d$ to jobs with smaller~$a_{dj}$.
At the proposed rates, serving~$j$ and all jobs with at least the same priority requires~$\sum_{i\in S_d : a_{di}\le a_{dj}} 2w_i a_{di}$ units of~$d$.

The difficulty with this sum is how it depends on the prices.
Suppose that we gradually lower the price of another job~$i$.
As~$a_{di}$ increases, we need more and more of~$d$ to serve~$i$.
Yet, as soon as~$a_{di}$ exceeds~$a_{dj}$, job~$i$ loses priority over~$j$ and its entire demand disappears from the sum.

With~\cref{m:price} in mind, we seek a continuous upper bound on this sum that never decreases as demand grows.
As long as~$a_{di}\le a_{dj}$, we count the full demand~$2w_i a_{di}$ of~$i$.
At the tie, this amounts to~$2w_i a_{dj}$.
Once~$i$ loses priority over~$j$, we need not count any further increase in its demand, but we must keep counting at least as much as we did at the tie.
This gives the load
\begin{equation*}
    L_{dj}(S)\coloneqq\sum_{i\in S_d} 2 w_i \min\{a_{di}, a_{dj}\}.
\end{equation*}
If job~$j$ does not use resource~$d$, then~$a_{dj}=0$ and we have~$L_{dj}(S) = 0$.
Different resources may give priority to different jobs.
We keep a job if its load is at most one on every resource, that is,
\begin{equation*}
    K 
    = K_\theta(S) 
    \coloneqq \bigl\{j\in S \mid L_{dj}(S) \leq 1 \text{ for every } d\in[D] \bigr\}.
\end{equation*}
To see that~$y^K$ is a feasible rate vector, fix any resource~$d$ with~$K_d \neq \emptyset$, where~$K_d \coloneqq K \cap S_d$.
Let~$j$ have the lowest priority on~$d$ among the jobs in~$K_d$.
Then~$a_{di}\leq a_{dj}$ for every~$i\in K_d$, so~$L_{dj}(S)$ counts the full demand on~$d$ of every job we keep.
Hence~$\sum_{i\in K} B_{di} y_i^K = \sum_{i\in K_d} 2 w_i a_{di} \leq L_{dj}(S) \leq 1$.

It is tempting to take~$F_\theta(S)=2w(K)$.
But even for~$S=\{j\}$, increasing~$\theta_j$ makes the marginal contribution of~$j$ jump from zero to~$2w_j$ when its rate first fits, violating~\cref{m:price}.
We therefore write~$2w(K)=2w(S)-2w(S\setminus K)$ and replace the loss in priced rate, $2w(S\setminus K)$, by a continuous upper bound~$E_\theta(S)$.

We charge each job~$j$ for the load it faces on each resource it uses, starting at zero and reaching~$2w_j$ at load one.
If we leave out~$j$, its charge on one resource alone covers the loss on~$j$.
We may charge a job several times or even charge a job we keep, since we only need an upper bound.
For~$F_\theta$ to be submodular, we need~$E_\theta$ to be supermodular.
We therefore make the charge convex in the load, so that the same additional demand costs at least as much at a higher load.
For a nondecreasing, convex and continuously differentiable function~$g\colon\RR_{\ge0}\to\RR_{\ge0}$ with~$g(0)=0$ and~$g(1)=2$, we define the \emph{total charge} and our lower bound by
\begin{equation}
    E_\theta(S) \coloneqq \sum_{d\in[D]}\sum_{j\in S_d} w_j g(L_{dj}(S))
    \qquad\text{and}\qquad
    F_\theta(S) \coloneqq 2w(S)-E_\theta(S).
    \label{eq:general-loss}
\end{equation}
We will see that any such~$g$ gives a monotone covering pricing scheme.
The particular choice of~$g$ will determine the factor~$c$ in the boundedness of the scheme.

\begin{lemma}
    \label{lem:general-marginal}
    Let~$g\colon\RR_{\ge0}\to\RR_{\ge0}$ be nondecreasing, convex and continuously differentiable with $g(0)=0$ and~$g(1)=2$.
    Then~$F_\theta(S)=2w(S)-E_\theta(S)$ satisfies the four properties of~\Cref{lem:marginal-pricing}.
\end{lemma}
\begin{proof}
    We have~\cref{m:locality} since~$F_\theta(\emptyset)=0$ and the loads depend only on the weights, prices and resource requirements of the jobs in~$S$.

    For~\cref{m:coverage}, recall that every job~$j\in S\setminus K$ faces a load exceeding one on some resource~$d$.
    Since~$g$ is nondecreasing and~$g(1)=2$, its charge on~$d$ alone is at least~$2w_j$.
    Hence~$E_\theta(S)\ge 2w(S\setminus K)$, and by feasibility of~$y^K$,
    \begin{equation*}
        F_\theta(S)
        \le 2w(S)-2w(S\setminus K)
        =2w(K)
        =\langle\theta,y^K\rangle
        \le H_\theta(S).
    \end{equation*}

    For~\cref{m:submodular}, we show that~$E_\theta$ is supermodular.
    Fix the prices and let~$S\subseteq T$ and~$j\notin T$.
    Adding~$j$ increases the load faced by each~$i\in S$ on resource~$d$ by the same amount~$2w_j\min\{a_{di},a_{dj}\}$ in both sets.
    Since~$L_{di}(S)\le L_{di}(T)$ and~$g$ is convex, the charge for~$i$ increases at least as much in~$T$.
    Moreover, the charge for~$j$ itself is at least as large in~$T\cup\{j\}$ as in~$S\cup\{j\}$, and the charges for the jobs in~$T\setminus S$ cannot decrease.
    Thus, adding~$j$ increases~$E_\theta$ at least as much in~$T$ as in~$S$, as desired.

    For~\cref{m:price}, fix~$j\notin S$ with~$\theta_j=0$ and give it price~$z>0$.
    As~$z$ increases, $a_{dj}=B_{dj}/z$ tends to zero.
    Thus, on every resource~$d$, both the load faced by~$j$ and the additional load it imposes on each~$i\in S$ are continuous and nonincreasing in~$z$ and tend to zero.
    Since~$g$ is continuous and nondecreasing with~$g(0)=0$, the same holds for the increase in the total charge.
    Consequently,
    \begin{equation*}
        F_{\theta+ze_j}(S\cup\{j\})-F_\theta(S)
        =2w_j-\bigl(E_{\theta+ze_j}(S\cup\{j\})-E_\theta(S)\bigr)
    \end{equation*}
    is continuous and nondecreasing in~$z$ and tends to~$2w_j>w_j$.
\end{proof}

By~\Cref{lem:marginal-pricing,lem:general-marginal}, the marginal pricing rule gives a monotone covering pricing scheme.
Moreover, the proof of~\cref{m:coverage} and~\eqref{eq:marginal-invariant} give~$2w(K_\theta(S))\ge F_\theta(S)\ge w(S)$ for every~$S\subseteq A$, so we keep at least half the weight of~$S$, as promised.

To establish boundedness, we examine how the pricing rule controls the charges.
An arriving job~$j$ adds~$2w_j$ to the first term of~$F_\theta$.
By~\eqref{eq:arrival-price}, we thus price~$j$ so that it increases the total charge by exactly~$w_j$, counting both its own charge and the increase in the charges for the other jobs.
Only the resources used by~$j$ can contribute to this increase.
In this way, the pricing rule distributes~$w_j$ over these resources.
For example, if the first job uses~$k$ resources in equal amount, it adds~$w_j/k$ to the charge on each of them.
Thereafter, tightness and~\eqref{eq:removal} give
\begin{equation}
    E_\theta(A) = w(A)
    \qquad\text{and}\qquad
    E_\theta(A) - E_\theta(A\setminus\{j\}) \geq w_j
    \quad\text{for every } j\in A.
    \label{eq:general-removal}
\end{equation}
This gives us a way to bound~$\theta_j$ from above.
The higher the price of~$j$, the less it needs of each resource to attain a priced rate of~$2w_j$.
Yet removing~$j$ at fixed prices must save at least~$w_j$ in charges.

Fix~$j\in A$.
At its proposed rate~$2w_j/\theta_j$, job~$j$ would use~$h_d\coloneqq 2w_j a_{dj}$ units of~$d$.
Removing~$j$ eliminates its own charge and reduces the load faced by each other job~$i$ on~$d$ by~$u_{di}\coloneqq 2w_j\min\{a_{di},a_{dj}\}\le h_d$.
Thus,
\begin{equation*}
    E_\theta(A) - E_\theta(A\setminus\{j\})
    = \sum_{d\in [D]} \Biggl(w_j g(L_{dj}(A)) + 
    \sum_{i\in A_d\setminus\{j\}} w_i \bigl( g(L_{di}(A)) - g(L_{di}(A) - u_{di}) \bigr) \Biggr).
\end{equation*}
By convexity, $g(x)-g(x-u)\le u g'(x)$ for~$0\le u\le x$.
Thus, for each~$i\in A_d\setminus \{j\}$, the savings on~$d$ satisfy
\begin{equation*}
    w_i \bigl( g(L_{di}(A)) - g(L_{di}(A)-u_{di})\bigr)
    \leq u_{di} w_i g'(L_{di}(A))
    \leq h_d w_i g'(L_{di}(A)).
\end{equation*}
We need to count the slope for~$i$ only if~$i\in A_d$.
Indeed, for~$i\notin A_d$ the load change~$u_{di}$ is zero, even though~$g'(0)$ may be positive.
This suggests valuing a unit of~$d$ at
\begin{equation*}
    v_d \coloneqq \sum_{i\in A_d} w_i g'(L_{di}(A)).
\end{equation*}
Thus, removing~$j$ saves at most~$h_d v_d$ on all other jobs together on~$d$.
We next show that~$h_d v_d$ also bounds the charge for~$j$ itself.

\begin{lemma}
    \label{lem:general-removal}
    For every~$j\in A$, we have~$\theta_j \leq 4 \sum_{d\in [D]} B_{dj} v_d$.
\end{lemma}
\begin{proof}
    Fix~$j\in A$ and a resource~$d$ used by~$j$.
    To bound~$w_j g(L_{dj}(A))$, we build up~$L_{dj}(A)$ one job at a time.
    We want to bound the increase in~$g$ due to each~$i$ using the slope~$g'(L_{di}(A))$ that appears in~$v_d$.
    By convexity, it suffices that the running sum just after adding~$i$ is at most~$L_{di}(A)$.
    Priority on~$d$ guarantees this.

    Indeed, let~$\preceq_d$ order~$A_d$ by nondecreasing~$a_{di}$, breaking ties arbitrarily.
    The running sum~$P_i$ just after adding~$i$ satisfies
    \begin{equation*}
        P_i
        \coloneqq \sum_{k\preceq_d i}2w_k\min\{a_{dk},a_{dj}\}
        \le\sum_{k\preceq_d i}2w_k a_{dk}
        \le L_{di}(A),
    \end{equation*}
    since~$L_{di}(A)$ counts the full demand of every~$k\preceq_d i$.
    Adding~$i$ increases the load by at most~$2w_i a_{dj}$, and the slope of~$g$ throughout this step is at most~$g'(P_i)\le g'(L_{di}(A))$.
    Summing the increases from~$g(0)=0$ to~$g(L_{dj}(A))$ and multiplying by~$w_j$ gives
    \begin{equation*}
        w_j g(L_{dj}(A))
        \leq 2 w_j a_{dj} \sum_{i\in A_d}w_i g'(L_{di}(A))
        = h_d v_d.
    \end{equation*}
    If~$j$ does not use~$d$, both sides are zero.
    Both savings on~$d$ are at most~$h_d v_d$, so summing over~$d$ and using~\eqref{eq:general-removal} gives
    \begin{equation*}
        w_j
        \leq E_\theta(A) - E_\theta(A\setminus\{j\})
        \leq 2\sum_d h_d v_d
        = \frac{4w_j}{\theta_j} \sum_d B_{dj}v_d.
        \qedhere
    \end{equation*}
\end{proof}

We now choose~$g$ to obtain a small factor~$c$ in the boundedness of the pricing scheme.
By~\Cref{lem:general-removal}, a unit of processing sells for at most four times the cost of its resources at prices~$v$.
Since we have only one unit of each resource available, every~$y\in\cP_A$ satisfies
\begin{equation*}
    \langle\theta,y\rangle
    \le 4\sum_d v_d\sum_{j\in A}B_{dj}y_j
    \le 4\sum_d v_d.
\end{equation*}
We bound the total value of the resources in terms of~$w(A)$.
By the definition of~$v_d$ and tightness, we have
\begin{equation*}
    \sum_{d\in [D]} v_d = \sum_{d\in [D]}\sum_{i\in A_d} w_i g'(L_{di}(A))
    \qquad\text{and}\qquad
    w(A) = \sum_{d\in [D]} \sum_{i\in A_d}w_i g(L_{di}(A)).
\end{equation*}
In other words, we know the sum of the charges and would like to bound the sum of their slopes.
We cannot require~$g'(x) \leq \mu g(x)$ for a constant~$\mu$, since then~$e^{-\mu x}g(x)$ could never increase from zero.

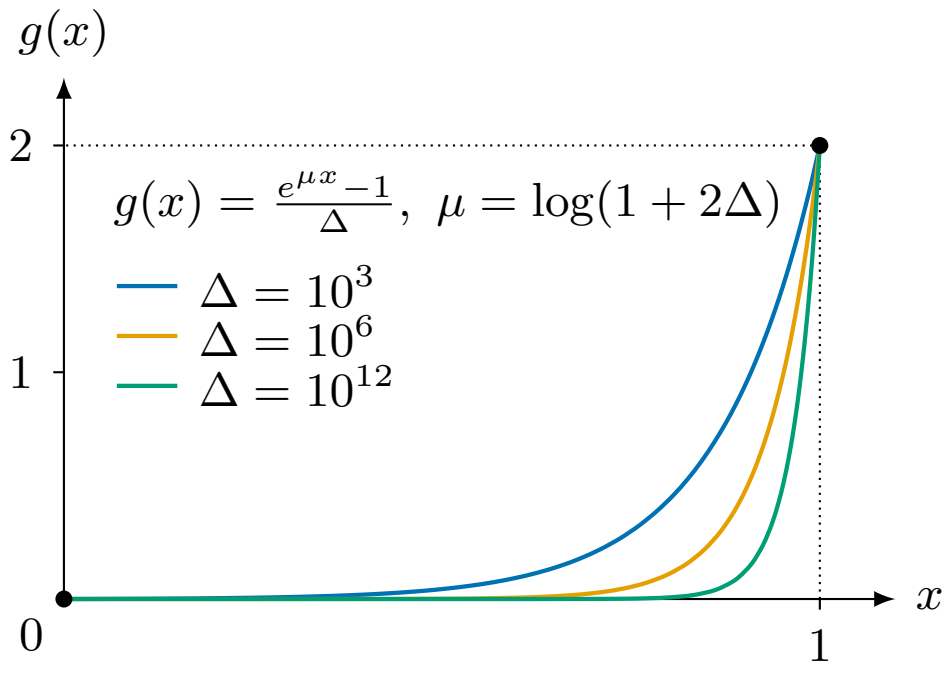
\begin{figure}[tb]
    \centering
    \begin{tikzpicture}[
        x=5cm, y=1.5cm, >=latex,
        curve/.style={thick},
        lab/.style={font=\footnotesize}
    ]
        \draw[->] (0,0) -- (1.10,0) node[lab,right] {$x$};
        \draw[->] (0,0) -- (0,2.30) node[lab,above] {$g(x)$};
        \node[lab,below left] at (0,0) {$0$};
        \draw (1,0) -- ++(0,-2pt) node[lab,below] {$1$};
        \foreach \y in {1,2}
            \draw (0,\y) -- ++(-2pt,0) node[lab,left] {$\y$};
        \draw[densely dotted] (1,0) -- (1,2) -- (0,2);

        \draw[curve,col6] plot[smooth] coordinates {
            (0.0000,0.0000) (0.0299,0.0003) (0.0598,0.0006) (0.0897,0.0010) (0.1196,0.0015) (0.1495,0.0021)
            (0.1795,0.0029) (0.2094,0.0039) (0.2393,0.0052) (0.2692,0.0067) (0.2991,0.0087) (0.3290,0.0112)
            (0.3589,0.0143) (0.3887,0.0182) (0.4186,0.0231) (0.4485,0.0292) (0.4783,0.0369) (0.5081,0.0466)
            (0.5377,0.0586) (0.5673,0.0736) (0.5967,0.0923) (0.6258,0.1154) (0.6545,0.1437) (0.6825,0.1781)
            (0.7097,0.2193) (0.7359,0.2677) (0.7607,0.3234) (0.7839,0.3862) (0.8055,0.4551) (0.8254,0.5296)
            (0.8436,0.6085) (0.8603,0.6912) (0.8757,0.7767) (0.8898,0.8647) (0.9028,0.9545) (0.9148,1.0458)
            (0.9259,1.1383) (0.9363,1.2318) (0.9460,1.3261) (0.9551,1.4211) (0.9636,1.5166) (0.9717,1.6126)
            (0.9793,1.7090) (0.9866,1.8057) (0.9934,1.9027) (1.0000,2.0000)
        };
        \draw[curve,col2] plot[smooth] coordinates {
            (0.0000,0.0000) (0.0297,0.0000) (0.0594,0.0000) (0.0891,0.0000) (0.1188,0.0000) (0.1485,0.0000)
            (0.1782,0.0000) (0.2079,0.0000) (0.2376,0.0000) (0.2673,0.0000) (0.2970,0.0001) (0.3267,0.0001)
            (0.3564,0.0002) (0.3861,0.0003) (0.4158,0.0004) (0.4456,0.0006) (0.4753,0.0010) (0.5050,0.0015)
            (0.5347,0.0023) (0.5644,0.0036) (0.5941,0.0055) (0.6237,0.0085) (0.6534,0.0131) (0.6830,0.0201)
            (0.7126,0.0309) (0.7419,0.0473) (0.7706,0.0717) (0.7983,0.1072) (0.8242,0.1560) (0.8472,0.2180)
            (0.8672,0.2913) (0.8842,0.3725) (0.8986,0.4590) (0.9109,0.5491) (0.9216,0.6414) (0.9310,0.7353)
            (0.9394,0.8303) (0.9469,0.9261) (0.9538,1.0224) (0.9600,1.1192) (0.9657,1.2164) (0.9710,1.3139)
            (0.9760,1.4115) (0.9806,1.5092) (0.9849,1.6072) (0.9890,1.7053) (0.9929,1.8034) (0.9965,1.9018)
            (1.0000,2.0000)
        };
        \draw[curve,col3] plot[smooth] coordinates {
            (0.0000,0.0000) (0.0298,0.0000) (0.0595,0.0000) (0.0893,0.0000) (0.1191,0.0000) (0.1488,0.0000)
            (0.1786,0.0000) (0.2083,0.0000) (0.2381,0.0000) (0.2679,0.0000) (0.2976,0.0000) (0.3274,0.0000)
            (0.3572,0.0000) (0.3869,0.0000) (0.4167,0.0000) (0.4464,0.0000) (0.4762,0.0000) (0.5060,0.0000)
            (0.5357,0.0000) (0.5655,0.0000) (0.5952,0.0000) (0.6250,0.0000) (0.6548,0.0001) (0.6845,0.0003)
            (0.7143,0.0006) (0.7441,0.0014) (0.7738,0.0033) (0.8035,0.0077) (0.8331,0.0177) (0.8621,0.0402)
            (0.8885,0.0851) (0.9096,0.1546) (0.9250,0.2392) (0.9365,0.3307) (0.9454,0.4254) (0.9526,0.5217)
            (0.9586,0.6188) (0.9638,0.7165) (0.9683,0.8146) (0.9723,0.9129) (0.9759,1.0113) (0.9792,1.1099)
            (0.9822,1.2087) (0.9850,1.3075) (0.9876,1.4063) (0.9900,1.5052) (0.9922,1.6042) (0.9943,1.7030)
            (0.9963,1.8020) (0.9982,1.9011) (1.0000,2.0000)
        };
        \fill (0,0) circle (1.6pt);
        \fill (1,2) circle (1.6pt);

        \node[lab,anchor=west,inner sep=2pt] at (0.05,1.75)
            {$g(x)=\frac{e^{\mu x}-1}{\Delta},\ \mu=\log(1+2\Delta)$};
        \draw[curve,col6] (0.07,1.38) -- ++(0.08,0) node[lab,right,text=black] {$\Delta=10^3$};
        \draw[curve,col2] (0.07,1.16) -- ++(0.08,0) node[lab,right,text=black] {$\Delta=10^6$};
        \draw[curve,col3] (0.07,0.94) -- ++(0.08,0) node[lab,right,text=black] {$\Delta=10^{12}$};
    \end{tikzpicture}
    \caption{The function~$g$ for~$\Delta\in\{10^3,10^6,10^{12}\}$ and~$0\le x\le1$.}
    \label{fig:g-plot}
\end{figure}

We therefore allow ourselves an additional~$w(A)$ in this comparison.
Each job~$i$ occurs in at most~$\Delta$ of the sets~$A_d$, so we can add~$w_i/\Delta$ to its charge on each resource it uses at a total cost of at most~$w_i$.
Thus we seek the smallest~$\mu$ for which~$g'(x) \leq \mu (g(x) + 1/\Delta)$.
Solving this differential equation with the boundary conditions~$g(0)=0$ and~$g(1)=2$, we obtain (see~\Cref{fig:g-plot})
\begin{equation}
    g(x)\coloneqq\frac{e^{\mu x}-1}{\Delta}
    \qquad\text{and}\qquad
    \mu\coloneqq\log(1+2\Delta).
    \label{eq:general-slope}
\end{equation}

\begin{lemma}
    \label{lem:general-prices}
    With~$g$ as in~\eqref{eq:general-slope}, marginal pricing is monotone, covering, and $8\mu$-bounded.
\end{lemma}
\begin{proof}
    Monotonicity and coverage follow from~\Cref{lem:marginal-pricing,lem:general-marginal}.
    Since each job belongs to at most~$\Delta$ sets~$A_d$, we have~$\sum_{d\in [D]} w(A_d) \leq \Delta w(A)$.
    Using~$g'=\mu(g+1/\Delta)$ and~\eqref{eq:general-removal}, we obtain
    \begin{equation*}
        \sum_{d\in [D]} v_d
        = \mu\sum_{d\in [D]} \sum_{i\in A_d} w_i\bigl(g(L_{di}(A))+1/\Delta\bigr)
        = \mu\bigl(E_\theta(A) + \frac{1}{\Delta} \sum_{d\in [D]} w(A_d)\bigr)
        \leq 2 \mu w(A).
    \end{equation*}
    We can therefore choose resource prices~$\beta_d \geq v_d/(2\mu)$ summing to~$w(A)$.
    Set~$\sigma_j\coloneqq\sum_d B_{dj}\beta_d$ for~$j\in A$ and~$\sigma_j=0$ otherwise.
    Every~$y\in\cP_A$ satisfies~$\langle\sigma,y\rangle=\langle\beta,By\rangle\le w(A)$.
    By~\Cref{lem:general-removal}, $\theta_j\le8\mu\sigma_j$ for every~$j\in A$, so~$H_\theta(A)\le8\mu H_\sigma(A)\le8\mu w(A)$.
\end{proof}

The next result proves~\Cref{thm:general}~\ref{thm:general-upper}.
\begin{corollary}
    \label{cor:power-prefix-flow}
    Let~$\Delta$ be a known upper bound on the column sparsity of the nonnegative constraint matrix~$B$.
    Then $\CPA_{1/2}$ with the prices of~\Cref{lem:general-prices} is $16\log(1+2\Delta)$-speed $4$-competitive for minimizing the total weighted flow time.
\end{corollary}
\begin{proof}
    The same rates that certify coverage also give the income bound.
    For~$K=K_\theta(A)$, we have~$y^K\in\cP_A$ and~$(\theta_j/2)y_j^K=w_j$ for every~$j\in K$.
    Thus~$y^K$ respects all caps at prices~$\theta/2$ and earns~$w(K)\ge w(A)/2$.
    Since~$\CPA_{1/2}$ maximizes income, it earns at least as much.

    By~\Cref{lem:cpa-feasible}, the schedule is feasible.
    By~\Cref{lem:general-prices}, the prices~$\theta/2$ are monotone and $4\mu$-bounded.
    Thus~\Cref{thm:framework} with~$\lambda=1/2$, $c=4\mu$ and~$\eta=16\mu$ gives the ratio~$\eta/(\lambda\eta-c)=4$.
\end{proof}

\paragraph{Dependence on the number of resources.}
Im, Kulkarni, and Munagala~\cite[Theorem~I.5]{ImKM15} gave a $(1+\eps)$-speed $O(M^3/\eps^3)$-competitive nonclairvoyant algorithm for PSP-Q, where feasibility depends only on the total rate assigned to each of~$M$ job types.
In the clairvoyant setting, they also discretize resource requirements to bound~$M$ in terms of~$D$ and~$\eps$ alone~\cite[Section~III.C]{ImKM15}.
In~\Cref{cor:power-prefix-flow}, the competitive ratio is~$4$ regardless of the number of job types, and the required speed is at most~$O(\log D)$.

Some growth in~$D$ is unavoidable.
Im, Kulkarni, and Munagala~\cite[Corollary~5.5]{ImKM18} show that every deterministic nonclairvoyant algorithm is $\Omega(\log\log D)$-competitive for total flow time when its speed is~$o(\sqrt{\log\log\log D})$, and $\Omega(\log D)$-competitive at every constant speed.
Thus, with constant speed, the competitive ratio must grow at least logarithmically in~$D$.
\Cref{cor:power-prefix-flow} instead uses speed~$O(\log D)$, and its constant competitive ratio does not depend on~$D$ at all.
Their result implies that every $O(1)$-competitive deterministic nonclairvoyant algorithm needs speed~$\Omega(\sqrt{\log\log\log D})$.
In~\Cref{sec:speed-lower-bound}, we improve this bound to~$\Omega(\sqrt{\log D})$ and extend it to randomized algorithms that know all release dates and processing requirements in advance.
Compared with our speed~$O(\log D)$, a quadratic gap remains.

\subsection{Intersections of Rate Regions}
\label{sec:price-intersections}

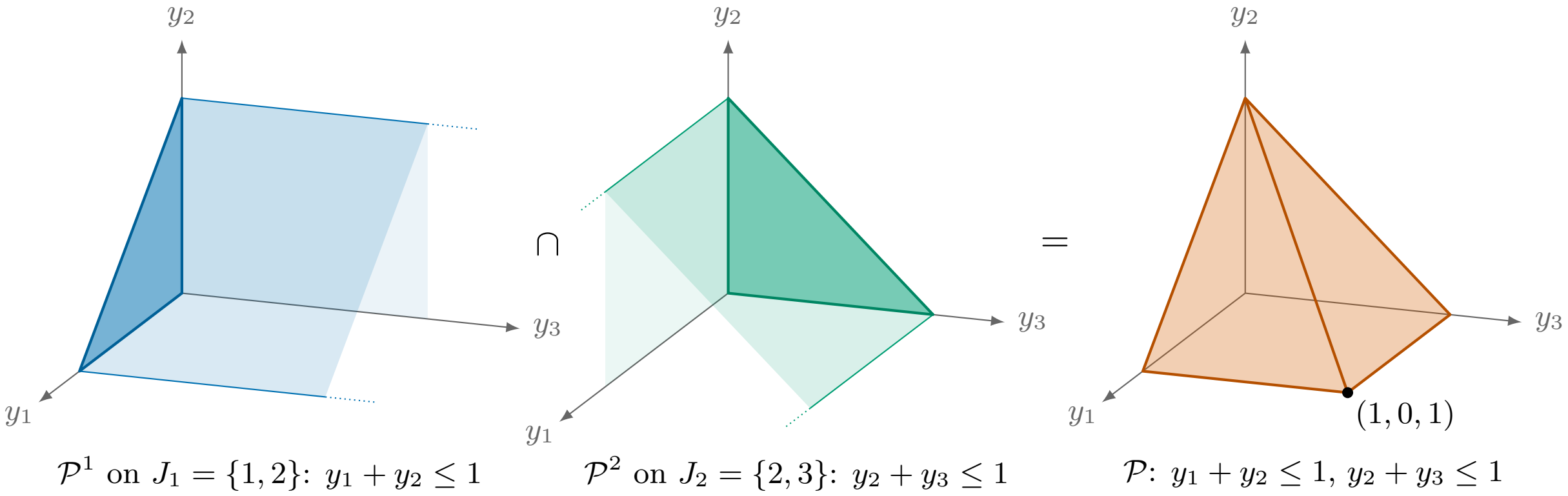
\begin{figure}[htb]
\centering
\begin{tikzpicture}[
    x={(-1.05cm,-0.8cm)}, y={(0cm,2.0cm)}, z={(2.1cm,-0.22cm)},
    ax/.style={-latex, thin, black!60},
    pedge/.style={thick, line join=round},
    cyl/.style={thin, line join=round},
    lab/.style={font=\footnotesize},
]
    \newcommand{\grpaxes}[3]{%
        \draw[ax] (0,0,0) -- (#1,0,0) node[lab, anchor=north east, inner sep=1pt] {$y_1$};
        \draw[ax] (0,0,0) -- (0,#2,0) node[lab, anchor=south] {$y_2$};
        \draw[ax] (0,0,0) -- (0,0,#3) node[lab, anchor=west] {$y_3$};
    }

    \grpaxes{1.4}{1.3}{1.65}
    \fill[col6, fill opacity=0.08] (0,0,0) -- (0,1,0) -- (0,1,1.2) -- (0,0,1.2) -- cycle;
    \fill[col6, fill opacity=0.15] (1,0,0) -- (0,1,0) -- (0,1,1.2) -- (1,0,1.2) -- cycle;
    \draw[cyl, col6] (1,0,0) -- (1,0,1.2) (0,1,0) -- (0,1,1.2);
    \draw[cyl, col6, densely dotted] (1,0,1.2) -- (1,0,1.45) (0,1,1.2) -- (0,1,1.45);
    \fill[col6, fill opacity=0.45] (0,0,0) -- (1,0,0) -- (0,1,0) -- cycle;
    \draw[pedge, col6!85!black] (0,0,0) -- (1,0,0) -- (0,1,0) -- cycle;
    \node[lab] at (0.9cm,-1.85cm) {$\cP^1$ on~$J_1 = \{1,2\}$: $y_1 + y_2 \leq 1$};

    \node at (3.75cm,0.5cm) {$\cap$};

    \begin{scope}[xshift=5.6cm]
        \grpaxes{1.65}{1.3}{1.35}
        \fill[col3, fill opacity=0.08] (0,0,0) -- (0,1,0) -- (1.2,1,0) -- (1.2,0,0) -- cycle;
        \fill[col3, fill opacity=0.15] (0,1,0) -- (0,0,1) -- (1.2,0,1) -- (1.2,1,0) -- cycle;
        \draw[cyl, col3] (0,1,0) -- (1.2,1,0) (0,0,1) -- (1.2,0,1);
        \draw[cyl, col3, densely dotted] (1.2,1,0) -- (1.45,1,0) (1.2,0,1) -- (1.45,0,1);
        \fill[col3, fill opacity=0.45] (0,0,0) -- (0,1,0) -- (0,0,1) -- cycle;
        \draw[pedge, col3!85!black] (0,0,0) -- (0,1,0) -- (0,0,1) -- cycle;
    \end{scope}
    \node[lab] at (6.3cm,-1.85cm) {$\cP^2$ on~$J_2 = \{2,3\}$: $y_2 + y_3 \leq 1$};

    \node at (8.95cm,0.5cm) {$=$};

    \begin{scope}[xshift=10.9cm]
        \grpaxes{1.4}{1.3}{1.35}
        \fill[col5, fill opacity=0.3] (1,0,0) -- (0,1,0) -- (1,0,1) -- cycle;
        \fill[col5, fill opacity=0.3] (0,1,0) -- (0,0,1) -- (1,0,1) -- cycle;
        \draw[pedge, col5!85!black] (1,0,0) -- (0,1,0) -- (0,0,1) -- (1,0,1) -- cycle
            (0,1,0) -- (1,0,1);
        \fill (1,0,1) circle (1.6pt)
            node[lab, anchor=north west, inner sep=2pt] {$(1,0,1)$};
    \end{scope}
    \node[lab] at (11.6cm,-1.85cm) {$\cP$: $y_1 + y_2 \leq 1$, $y_2 + y_3 \leq 1$};
\end{tikzpicture}
\caption{Two groups for three jobs, each a single machine: group~$1$ is used by jobs~$1$ and~$2$, and group~$2$ by jobs~$2$ and~$3$.
Their rate regions are cylinders in~$\RR^3$, and their intersection~$\cP$ is the matching polytope of a path with the edges~$1$, $2$, and~$3$.
It is not support submodular, since at unit prices, the vertex~$(1,0,1)$ gives~$\{1,2,3\}$ the value~$2$, whereas~$\{1,2\}$, $\{2,3\}$, and~$\{2\}$ have the value~$1$.
}
\label{fig:intersection-groups}
\end{figure}

Often, a job needs several kinds of resources, each with its own structure, so that the rate region is an intersection of simpler rate regions.
Even if each of them is support submodular, the intersection need not be (\Cref{fig:intersection-groups}), and the speed bound of~\Cref{sec:general-polytopes} grows with the number of resources that a job uses.
We instead obtain a bound in terms of the number of kinds of resources that a job uses.

Formally, we partition the resources into groups~$g \in [m]$, where group~$g$ is used by the jobs in~$J_g \subseteq J$ and has a convex rate region~$\cP^g \subseteq \RR^{J_g}_{\geq 0}$ as in~\Cref{sec:support-functions}.
Let~$\Gamma_j \coloneqq \{g \in [m] \mid j \in J_g\}$ be the nonempty set of groups that job~$j$ uses, and let~$y^g$ be the restriction of~$y$ to~$J_g$.
The rate region of the instance is the convex rate region~$\cP \coloneqq \{y \in \RR^n_{\geq 0} \mid y^g \in \cP^g \text{ for every } g \in [m]\}$, and on arrival, job~$j$ reveals~$\Gamma_j$ and its arrival data for these groups.
We write~$H^g_q(S)$ for the support value of~$S \subseteq J_g$ at the prices~$q$ in group~$g$.

We charge every job the sum of its prices in its groups.
The expenses are then easy to bound, whereas coverage needs care, since rates that attain the value of a set in one group may be infeasible in another.

\begin{lemma}
    \label{lem:price-intersections}
    Suppose that for every group~$g \in [m]$, the instances with rate region~$\cP^g$ admit a monotone covering $c_g$-bounded pricing scheme.
    Then the sums of the prices of these schemes form a monotone covering $c$-bounded pricing scheme on~$\cP$, where~$c \coloneqq \max_{j \in J} \sum_{g \in \Gamma_j} c_g$.
\end{lemma}
\begin{proof}
    We run the scheme of every group~$g$ on the arrivals and departures of the jobs in~$J_g$.
    This is possible since the restriction of a schedule on~$\cP$ to~$J_g$ is a schedule on~$\cP^g$.
    At a time with active set~$A$, let~$\theta^g$ be the prices of group~$g$, and let~$\theta_j \coloneqq \sum_{g \in \Gamma_j} \theta^g_j$.
    These prices are monotone, since the prices of every group are.

    For boundedness, let~$y \in \cP_A$.
    Since~$y^g \in \cP^g$ vanishes outside~$A \cap J_g$, boundedness in every group gives
    \begin{equation*}
        \langle \theta, y \rangle
        = \sum_{g \in [m]} \langle \theta^g, y^g \rangle
        \leq \sum_{g \in [m]} c_g \cdot w(A \cap J_g)
        = \sum_{j \in A} w_j \sum_{g \in \Gamma_j} c_g
        \leq c \cdot w(A).
    \end{equation*}

    For coverage, fix~$S \subseteq A$.
    A \emph{split}~$q$ distributes the price of every job~$j \in S$ among its groups in nonnegative amounts~$q^g_j$ such that~$\sum_{g \in \Gamma_j} q^g_j = \theta_j$.
    For a split~$q$ and a tuple of rates~$x = (x^g)_{g \in [m]}$ with~$x^g \in \cP^g$, let
    \begin{equation*}
        F(q,x) \coloneqq \sum_{j \in S} \sum_{g \in \Gamma_j} q^g_j x^g_j.
    \end{equation*}

    We first show that for every split~$q$, there is a tuple of rates~$x$ with~$F(q,x) \geq w(S)$.
    Indeed, for every~$j \in S$, we have
    \begin{equation*}
        \sum_{g \in \Gamma_j} q^g_j = \theta_j = \sum_{g \in \Gamma_j} \theta^g_j,
    \end{equation*}
    so we can assign~$j$ to a group~$g \in \Gamma_j$ with~$q^g_j \geq \theta^g_j$.
    Let~$S_g$ be the set of jobs assigned to group~$g$.
    Since~$S_g \subseteq A \cap J_g$, coverage in group~$g$ gives rates~$x^g \in \cP^g$ that vanish outside~$S_g$ and satisfy
    \begin{equation*}
        \sum_{j \in S_g} q^g_j x^g_j
        \geq \sum_{j \in S_g} \theta^g_j x^g_j
        \geq w(S_g).
    \end{equation*}
    Since the sets~$S_g$ partition~$S$, summing over the groups gives~$F(q,x) \geq w(S)$.

    Let~$\mathcal Q$ be the set of splits and~$\mathcal X \coloneqq \prod_{g \in [m]} \cP^g$ the set of tuples of rates.
    The set~$\mathcal Q$ is nonempty since every job uses at least one group, and it is compact and convex since it is defined by linear constraints with~$0 \leq q^g_j \leq \theta_j$.
    The set~$\mathcal X$ inherits these properties from the rate regions~$\cP^g$.
    Since~$F$ is bilinear, the minimax theorem~\cite{Sion58} gives
    \begin{equation*}
        \max_{x \in \mathcal X} \min_{q \in \mathcal Q} F(q,x)
        = \min_{q \in \mathcal Q} \max_{x \in \mathcal X} F(q,x)
        \geq w(S).
    \end{equation*}
    Hence there is a \emph{single} tuple~$x \in \mathcal X$ with~$F(q,x) \geq w(S)$ for every split~$q \in \mathcal Q$.

    Fix such a tuple~$x$, and let~$y_j \coloneqq \min_{g \in \Gamma_j} x^g_j$ for~$j \in S$ and~$y_j \coloneqq 0$ otherwise.
    Then~$0 \leq y^g \leq x^g$ for every group~$g$, so~$y^g \in \cP^g$ by downward-closedness and thus~$y \in \cP_S$.
    Now take the split~$q$ that assigns the entire price of every job~$j \in S$ to a group attaining this minimum.
    We obtain
    \begin{equation*}
        H_\theta(S)
        \geq \langle \theta, y \rangle
        = \sum_{j \in S} \theta_j \min_{g \in \Gamma_j} x^g_j
        = F(q,x)
        \geq w(S). \qedhere
    \end{equation*}
\end{proof}

In particular, if every~$\cP^g$ is a support-submodular polytope and every job uses at most~$k$ groups, then~$c \leq k$ by~\Cref{lem:price-monotone}, so Capped Price Allocation is $(1+\eps)k$-speed $O(1/\eps^2)$-competitive on~$\cP$ for every~$\eps \in (0,1]$ by~\Cref{cor:cpa-eps}.
For example, if every job needs a machine, as in unrelated machine scheduling, and bandwidth in a network that routes flow to a single sink, which forms a polymatroid, then~$k = 2$, independently of the size of the network.
If every resource forms its own group, then each group is a single machine with job-dependent speeds~$1/B_{dj}$, which is support submodular, and we obtain the following.

\begin{corollary}
    \label{cor:sparse}
    If every job uses at most~$\Delta$ resources, then Capped Price Allocation with suitable online prices is $(1+\eps)\Delta$-speed $O(1/\eps^2)$-competitive for minimizing the total weighted flow time, for every~$\eps \in (0,1]$.
\end{corollary}

In contrast to~\Cref{cor:flow-time-c-sparse-binary}, the matrix~$B$ need not be binary, but the result does not extend to integer hulls, whose description may need further constraints.
For graph scheduling, the degree constraints with~$\Delta=2$ thus suffice only for bipartite graphs, whose fractional matching polytope is integral.

\section{Known Algorithms}
\label{sec:known-algorithms}

The framework (\Cref{thm:framework}) applies to every schedule, so the prices of~\Cref{sec:pricing-schemes} also analyze algorithms that never compute a price.

\subsection{Proportional Fairness}
\label{sec:pf}

Capped Price Allocation needs the prices of a pricing scheme, so it must know which scheme applies to the instance.
Proportional Fairness uses no prices at all.
At every time~$t$, it uses the PF rates~$y(t) \coloneqq y^\pf(A(t))$ of~\Cref{subsec:PF-submodular}, and~$y(t) \coloneqq 0$ if~$A(t) = \emptyset$.
It is a nonclairvoyant online algorithm whose rates change only at arrivals and completions, and it completes every job, since all active jobs receive positive rates.
We show that every monotone covering $c$-bounded pricing scheme certifies its performance, at the cost of a factor~$2$ in the speed.
Our proof of~\Cref{thm:pf} uses only the first-order condition of the PF rates from~\Cref{subsec:PF-submodular}, that is, $\sum_{j \in A} w_j x_j / y_j^\pf(A) \leq w(A)$ for every nonempty~$A \subseteq J$ and every~$x \in \cP_A$.
With covering prices, this condition implies that Proportional Fairness earns at least half of the active weight.
Hence, \Cref{lem:pf-efficiency,thm:pf} also hold for every convex rate region.

\begin{lemma}
    \label{lem:pf-efficiency}
    Let~$\theta$ be a covering pricing scheme, and let~$\bm y$ be the $\eta$-speed schedule of Proportional Fairness for some~$\eta \geq 1$.
    Then~$\In(\theta(t), y(t)) \geq \frac12 \cdot w(A(t))$ for every time~$t \geq 0$.
\end{lemma}
\begin{proof}
    Fix a time~$t$, and write~$A$, $\theta$, and~$y$ for~$A(t)$, $\theta(t)$, and~$y(t)$.
    If~$A = \emptyset$, both sides are~$0$.
    Otherwise, let~$q_j \coloneqq \theta_j y_j / w_j$ be the priced rate of~$j \in A$ in units of its cap.
    For~$u \in [0,1]$, let~$S_u \coloneqq \{j \in A \mid q_j \leq u\}$ be the jobs that pay at most a fraction~$u$ of their caps, and let~$x \in \cP_{S_u}$ attain~$H_\theta(S_u)$.
    By coverage, the definition of~$S_u$, the identity~$y = y^\pf(A)$, and the first-order condition for~$A$, which applies to~$x$ since~$\cP_{S_u} \subseteq \cP_A$, we have
    \begin{equation*}
        w(S_u)
        \leq H_\theta(S_u)
        = \sum_{j \in S_u} \theta_j x_j
        \leq u \sum_{j \in S_u} w_j \frac{x_j}{y_j}
        = u \sum_{j \in A} w_j \frac{x_j}{y_j^\pf(A)}
        \leq u \cdot w(A).
    \end{equation*}
    Integrating this bound over~$u \in [0,1]$ gives
    \begin{equation*}
        \In(\theta, y)
        = \sum_{j \in A} w_j \min\{q_j, 1\}
        = \int_0^1 \bigl(w(A) - w(S_u)\bigr) \dd u
        \geq \int_0^1 (1-u) \cdot w(A) \dd u
        = \frac12 \cdot w(A).
        \qedhere
    \end{equation*}
\end{proof}

\begin{theorem}
    \label{thm:pf}
    Suppose that a class of PSP instances admits a monotone covering $c$-bounded pricing scheme, and let~$\eta > 2c$.
    Then Proportional Fairness is $\eta$-speed $\frac{2\eta}{\eta - 2c}$-competitive for minimizing the total weighted flow time on this class.
\end{theorem}
\begin{proof}
    Fix an instance of the class, let~$\bm y$ be the $\eta$-speed schedule of Proportional Fairness, and let~$\theta$ be the pricing scheme.
    The schedule~$\bm y$ is $\eta$-speed feasible since Proportional Fairness completes every job, \Cref{lem:pf-efficiency} gives~\cref{eq:efficient} of~\Cref{thm:framework} with~$\lambda = \frac12$, and~\cref{eq:expenses} holds since the scheme is $c$-bounded.
    Since~$\lambda \eta > c$, \Cref{thm:framework} bounds the weighted flow time of~$\bm y$ by~$\frac{\eta}{\eta/2 - c} \OPT = \frac{2\eta}{\eta - 2c} \OPT$.
\end{proof}

The factor~$2$ cannot be avoided in general.
A single machine is support submodular with~$c = 1$, and there, Proportional Fairness is Weighted Round Robin, which is not $O(1)$-competitive at any speed below~$2$~\cite{Edmonds00}.

On PF-submodular polytopes, \Cref{thm:pf} with the $e$-bounded PF prefix prices only gives the speed~$2e$.
Since Proportional Fairness already earns at least half of the active weight at half of these prices (\Cref{lem:monotone-psp-prices}), the expenses halve, and so does the speed.
Together with our pricing schemes, we obtain the following guarantees.

\begin{corollary}
    \label{cor:pf-all}
    For every~$\eps \in (0,1]$, Proportional Fairness is $(1+\eps) s$-speed $O(1/\eps)$-competitive for minimizing the total weighted flow time, where
    \begin{itemize}
        \item $s = 2$ on support-submodular polytopes,
        \item $s = e$ on PF-submodular polytopes,
        \item $s = \min\{2 c_\rho, e\}$ on RS-S,
        \item $s = 2\Delta$ on every polytope between a $\Delta$-sparse binary polytope and its integer hull, so~$s = 4$ for graph scheduling, and
        \item $s = O(\log \Delta)$ on general polytopes.
    \end{itemize}
\end{corollary}
\begin{proof}
    Support-submodular polytopes, RS-S, sparse binary polytopes, and general polytopes admit monotone covering $c$-bounded pricing schemes with~$c = 1$, $c = c_\rho$, $c = \Delta$, and~$c = O(\log \Delta)$, respectively, by~\Cref{lem:price-monotone}, \Cref{lem:rs-s-prices}, \Cref{lem:local-prefix-weights}, and~\Cref{lem:general-prices}.
    For~$s = 2c$, \Cref{thm:pf} with~$\eta = (1+\eps) s$ gives the ratio~$\frac{2\eta}{\eta - 2c} = \frac{2(1+\eps)}{\eps} \leq \frac{4}{\eps}$.

    On PF-submodular polytopes, let~$\theta$ be the PF prefix prices.
    By~\Cref{lem:monotone-psp-prices}, Proportional Fairness earns at least~$\frac12 \cdot w(A(t))$ at the prices~$\theta(t)/2$ at every time~$t$.
    These halved prices are monotone and $\frac{e}{2}$-bounded, so~\Cref{thm:framework} with~$\lambda = \frac12$, $\frac{e}{2}$ in place of~$c$, and~$\eta = (1+\eps) e$ gives the ratio~$\frac{\eta}{\eta/2 - e/2} = \frac{2(1+\eps)}{\eps}$.
    Finally, every RS-S instance is PF-monotone~\cite{ImKM18} and thus PF-submodular by~\Cref{lem:pf-monotone-submodular}, so~$s = e$ also holds on RS-S.
\end{proof}

Compared with Capped Price Allocation, which is $(1+\eps) c$-speed $O(1/\eps^2)$-competitive with a monotone covering $c$-bounded pricing scheme (\Cref{cor:cpa-eps}), Proportional Fairness needs twice the speed.
In return, its competitive ratio is~$O(1/\eps)$, and it needs to know neither the pricing scheme nor parameters such as~$\Delta$ or~$\rho$.
On PF-submodular polytopes, the factor~$2$ disappears, and both algorithms are $(e+\eps)$-speed $O(1/\eps)$-competitive (\Cref{cor:monotone-psp-cpa}).

For PF-monotone polytopes, \Cref{cor:pf-all} recovers the speed~$e + \eps$ of Im, Kulkarni, and Munagala~\cite{ImKM18}, improves their competitive ratio from~$O(1/\eps^2)$ to~$O(1/\eps)$, and extends the result to PF-submodular polytopes.
On sparse binary polytopes, the potential function analysis of~\cite[Section~6.2]{JagerLZ26} needs the same speed~$2\Delta$, and its ratio~$\frac{\eta}{\eta - 2\Delta}$ is smaller than ours by a factor~$2$.

\subsection{Recency-Based Sharing}
\label{sec:recency}

Throughout this subsection, we consider a single machine, and~$\theta(t)$ denotes the  active prefix prices from~\Cref{sec:single-machine}.
By~\Cref{lem:single-machine}, they are the prices of a monotone $1$-bounded pricing scheme, and the highest price is~$w(A(t))$, which is what the machine costs at unit speed.
The algorithms of this subsection favor the most recently released jobs, which have the highest prices.
At every time~$t$, the jobs~$j\in A(t)$ occupy the intervals~$I_j(t)\coloneqq(\theta_j(t)-w_j,\theta_j(t)]$, which partition~$(0,w(A(t))]$.

\subsubsection{Latest Arrival Processor Sharing}
\label{sec:laps}

Latest Arrival Processor Sharing~\cite{EdmondsP12,ChanLL10,BansalKN14} shares the machine among the most recently released active jobs that make up a fraction~$\gamma$ of the active weight.
In terms of the intervals~$I_j(t)$, it processes every job in proportion to its part of the top~$\gamma$ fraction of~$(0,w(A(t))]$.

\begin{definition}[LAPS]
    \label{def:laps}
    Let~$\gamma\in(0,1]$.
    At every time~$t$ with~$A(t)\neq\emptyset$, let~$o_j(t)$ be the length of~$I_j(t)\cap\bigl((1-\gamma)\cdot w(A(t)),w(A(t))\bigr]$ for~$j\in A(t)$.
    \emph{Latest Arrival Processor Sharing} with weight fraction~$\gamma$, denoted by~$\LAPS_\gamma$, processes every job~$j\in A(t)$ at rate~$y_j(t)\coloneqq o_j(t)/(\gamma\cdot w(A(t)))$, and~$y(t)=0$ if~$A(t)=\emptyset$.
\end{definition}

The rates sum to~$1$, and for~$\gamma=1$, we have~$o_j(t)=w_j$, so~$\LAPS_1$ is Weighted Round Robin.

\begin{lemma}
    \label{lem:laps-efficiency}
    Let~$\gamma\in(0,1]$, and let~$\bm y$ be the $\eta$-speed schedule of~$\LAPS_\gamma$ for some~$\eta\ge1$.
    Then, for every time~$t\ge0$, we have~$\gamma\theta_j(t)y_j(t)\le w_j$ for all~$j\in A(t)$, and~$\In(\gamma\theta(t),y(t))\ge\gamma(1-\frac\gamma2)\cdot w(A(t))$.
\end{lemma}
\begin{proof}
    Fix a time~$t\ge0$.
    If~$A(t)=\emptyset$, then~$y(t)=0$, and both claims hold trivially.
    Otherwise, every job~$j\in A(t)$ satisfies~$\theta_j(t)\le w(A(t))$ and~$o_j(t)\le w_j$, so~$\gamma\theta_j(t)y_j(t)=\theta_j(t)o_j(t)/w(A(t))\le w_j$.
    Hence no job exceeds its cap at the prices~$\gamma\theta(t)$, and~$\In(\gamma\theta(t),y(t))=\sum_{j\in A(t)}\theta_j(t)o_j(t)/w(A(t))$.
    Every point~$u\in I_j(t)$ satisfies~$u\le\theta_j(t)$, so~$\theta_j(t)o_j(t)\ge\int_{I_j(t)\cap((1-\gamma)w(A(t)),w(A(t))]}u\dd u$.
    Summing over all~$j\in A(t)$ gives
    \begin{equation*}
        \sum_{j\in A(t)}\theta_j(t)o_j(t)
        \ge\int_{(1-\gamma)w(A(t))}^{w(A(t))}u\dd u
        =\frac{1-(1-\gamma)^2}{2}\cdot w(A(t))^2
        =\gamma\Bigl(1-\frac\gamma2\Bigr)w(A(t))^2,
    \end{equation*}
    and dividing by~$w(A(t))$ proves the claim.
\end{proof}

\begin{theorem}
    \label{thm:laps}
    Let~$\gamma\in(0,1]$ and~$\eta>\frac{2}{2-\gamma}$.
    On a single machine,~$\LAPS_\gamma$ is $\eta$-speed $\frac{\eta}{\gamma((1-\gamma/2)\eta-1)}$-competitive for minimizing the total weighted flow time.
\end{theorem}
\begin{proof}
    The rates of~$\LAPS_\gamma$ change only at event times, and its schedule~$\bm y$ completes every job, because the most recently released active job always receives a positive rate.
    The active prefix prices~$\theta$ are the prices of a monotone $1$-bounded pricing scheme.
    We apply~\Cref{thm:framework} to the prices~$\gamma\theta(t)$, that is, at the price level~$\gamma$.
    \Cref{lem:laps-efficiency} gives~\cref{eq:efficient} with~$\lambda=\gamma(1-\frac\gamma2)$, and since~$H_{\gamma\theta(t)}(A(t))=\gamma\cdot w(A(t))$, \cref{eq:expenses} holds with~$\gamma$ in place of~$c$.
    By the choice of~$\eta$, we have~$\lambda\eta>\gamma$, and \Cref{thm:framework} bounds the weighted flow time by~$\frac{\eta}{\lambda\eta-\gamma}\cdot\OPT=\frac{\eta}{\gamma((1-\gamma/2)\eta-1)}\cdot\OPT$.
\end{proof}

\begin{corollary}
    \label{cor:laps-eps}
    For every~$\eps\in(0,1]$, $\LAPS_{\eps/2}$ is $(1+\eps)$-speed $O(1/\eps^2)$-competitive for minimizing the total weighted flow time on a single machine, and Weighted Round Robin is $(2+\eps)$-speed $O(1/\eps)$-competitive.
\end{corollary}
\begin{proof}
    For~$\gamma=\eps/2$ and~$\eta=1+\eps$, we have~$(1-\frac\gamma2)\eta-1=(1-\frac\eps4)(1+\eps)-1=\frac{\eps(3-\eps)}{4}>0$, so~$\eta>\frac{2}{2-\gamma}$.
    \Cref{thm:laps} thus bounds the competitive ratio by~$\frac{1+\eps}{\frac\eps2\cdot\frac{\eps(3-\eps)}{4}}=\frac{8(1+\eps)}{\eps^2(3-\eps)}\le\frac{4(1+\eps)}{\eps^2}\le\frac{8}{\eps^2}$, since~$3-\eps\ge2$.
    For~$\gamma=1$ and~$\eta=2+\eps>2$, \Cref{thm:laps} gives the ratio~$\frac{\eta}{\eta/2-1}=\frac{2(2+\eps)}{\eps}\le\frac6\eps$.
\end{proof}

In economic terms, $\LAPS_\gamma$ processes only the most recently released jobs, which have the highest prices, so without caps, it collects at least a~$1-\frac\gamma2$ fraction of the highest price, whereas Weighted Round Robin guarantees only half of it.
The price for this concentration is the cap.
Since~$\LAPS_\gamma$ processes few jobs fast, namely up to~$1/\gamma$ times faster than Weighted Round Robin, these jobs may exceed their caps at the active prefix prices, so all prices have to be lowered to the price level~$\gamma$.
Then no job exceeds its cap, so this lowers the uncapped income and the expenses by the same factor, and the required speed depends only on their ratio~$\frac{1}{1-\gamma/2}$, which tends to~$1$ as~$\gamma\to0$.
The bound on the competitive ratio, however, is the inverse of the guaranteed profit~$\gamma(1-\frac\gamma2-\frac1\eta)$ per unit of active weight, which shrinks with~$\gamma$.

\subsubsection{Weighted Ranked Processor Sharing}
\label{sec:wrps}

Weighted Ranked Processor Sharing~\cite{ImKMP14} processes all active jobs, but it gives a job a larger share the more active weight was released before it.

\begin{definition}[WRPS]
    \label{def:wrps}
    Let~$q\ge1$.
    \emph{Weighted Ranked Processor Sharing} with parameter~$q-1$, denoted by~$\WRPS_{q-1}$, processes at every time~$t$ with~$A(t)\neq\emptyset$ every job~$j\in A(t)$ at rate
    \begin{equation*}
        y_j(t)\coloneqq\frac{\theta_j(t)^q-(\theta_j(t)-w_j)^q}{w(A(t))^q},
    \end{equation*}
    and~$y(t)=0$ if~$A(t)=\emptyset$.
\end{definition}

The rates telescope to~$\sum_{j\in A(t)}y_j(t)=1$, and for~$q=1$, we have~$y_j(t)=w_j/w(A(t))$, so~$\WRPS_0$ is Weighted Round Robin.

\begin{lemma}
    \label{lem:wrps-efficiency}
    Let~$q\ge1$, and let~$\bm y$ be the $\eta$-speed schedule of~$\WRPS_{q-1}$ for some~$\eta\ge1$.
    Then, for every time~$t\ge0$, we have~$\frac1q\cdot\theta_j(t)y_j(t)\le w_j$ for all~$j\in A(t)$, and~$\In(\theta(t)/q,y(t))\ge\frac{1}{q+1}\cdot w(A(t))$.
\end{lemma}
\begin{proof}
    Fix a time~$t\ge0$.
    If~$A(t)=\emptyset$, then~$y(t)=0$, and both claims hold trivially.
    Otherwise, fix a job~$j\in A(t)$.
    Since~$u\mapsto qu^{q-1}$ is nondecreasing on~$\RR_{\ge0}$, we have
    \begin{equation*}
        \theta_j(t)^q-(\theta_j(t)-w_j)^q
        =\int_{I_j(t)}qu^{q-1}\dd u
        \le qw_j\theta_j(t)^{q-1},
    \end{equation*}
    and hence~$\theta_j(t)y_j(t)\le qw_j\cdot(\theta_j(t)/w(A(t)))^q\le qw_j$, as~$\theta_j(t)\le w(A(t))$.
    Thus no job exceeds its cap at the prices~$\theta(t)/q$, and~$\In(\theta(t)/q,y(t))=\frac1q\sum_{j\in A(t)}\theta_j(t)y_j(t)$.
    Every point~$u\in I_j(t)$ satisfies~$u\le\theta_j(t)$, and the intervals~$I_j(t)$ partition~$(0,w(A(t))]$, so
    \begin{equation*}
        \sum_{j\in A(t)}\theta_j(t)y_j(t)
        =\frac{q}{w(A(t))^q}\sum_{j\in A(t)}\int_{I_j(t)}\theta_j(t)u^{q-1}\dd u
        \ge\frac{q}{w(A(t))^q}\int_0^{w(A(t))}u^q\dd u
        =\frac{q}{q+1}\cdot w(A(t)).
    \end{equation*}
    Dividing by~$q$ completes the proof.
\end{proof}

\begin{theorem}
    \label{thm:wrps}
    Let~$q\ge1$ and~$\eta>\frac{q+1}{q}$.
    On a single machine,~$\WRPS_{q-1}$ is $\eta$-speed $\frac{q(q+1)\eta}{q\eta-(q+1)}$-competitive for minimizing the total weighted flow time.
\end{theorem}
\begin{proof}
    The rates of~$\WRPS_{q-1}$ change only at event times, and its schedule~$\bm y$ completes every job, because all active jobs receive positive rates.
    The active prefix prices~$\theta$ are the prices of a monotone $1$-bounded pricing scheme.
    We apply~\Cref{thm:framework} to the prices~$\theta(t)/q$, that is, at the price level~$\frac1q$.
    \Cref{lem:wrps-efficiency} gives~\cref{eq:efficient} with~$\lambda=\frac{1}{q+1}$, and since~$H_{\theta(t)/q}(A(t))=\frac1q\cdot w(A(t))$, \cref{eq:expenses} holds with~$\frac1q$ in place of~$c$.
    By the choice of~$\eta$, we have~$\lambda\eta>\frac1q$, and \Cref{thm:framework} bounds the weighted flow time by~$\frac{\eta}{\lambda\eta-1/q}\cdot\OPT=\frac{q(q+1)\eta}{q\eta-(q+1)}\cdot\OPT$.
\end{proof}

\begin{corollary}
    \label{cor:wrps-eps}
    For every~$\eps\in(0,1]$ and~$q=\ceil{2/\eps}$, $\WRPS_{q-1}$ is $(1+\eps)$-speed $O(1/\eps^2)$-competitive for minimizing the total weighted flow time on a single machine.
\end{corollary}
\begin{proof}
    For~$q=\ceil{2/\eps}$ and~$\eta=1+\eps$, we have~$q\eps\ge2$, so~$q\eta-(q+1)=q\eps-1\ge\frac{q\eps}{2}>0$, that is,~$\eta>\frac{q+1}{q}$.
    Moreover,~$q+1\le\frac2\eps+2=\frac{2(1+\eps)}{\eps}$.
    \Cref{thm:wrps} thus bounds the competitive ratio by
    \begin{equation*}
        \frac{q(q+1)(1+\eps)}{q\eps-1}
        \le\frac{2(q+1)(1+\eps)}{\eps}
        \le\frac{4(1+\eps)^2}{\eps^2}
        \le\frac{16}{\eps^2}. \qedhere
    \end{equation*}
\end{proof}

In economic terms, $\WRPS_{q-1}$ serves all active jobs, but it shifts the rates towards the expensive ones, so without caps, it collects at least a~$\frac{q}{q+1}$ fraction of the highest price.
Its rates exceed those of Weighted Round Robin by at most the factor~$q$, so no job exceeds its cap at the price level~$\frac1q$.
As for~$\LAPS_\gamma$, the required speed~$\frac{q+1}{q}$ tends to~$1$ as the price level decreases, whereas the profit shrinks with it.

\section{A Speed Lower Bound for General Polytopes}
\label{sec:speed-lower-bound}

We have seen that on every polytope with~$D$ resources, Capped Price Allocation is $O(1)$-competitive at speed~$O(\log D)$.
In this section, we prove~\Cref{thm:general}~\ref{thm:general-lower}, that is, we show that a constant competitive ratio on all such polytopes requires speed~$\Omega(\sqrt{\log D})$.

Throughout this section, all weights are~$1$, so we minimize the total flow time~$\sum_{j\in J}(C_j-r_j)$.
The constraint matrix~$B$ is binary, and we say that a job~$j$ \emph{uses} a resource~$d$ if~$B_{dj}=1$.
Hence the jobs that use the same resource have a total rate of at most~$1$.
A \emph{randomized} online algorithm draws random bits that are independent of the instance, and its rates~$y(t)$ may depend on these bits and on everything that is revealed up to time~$t$.
We write~$\ALG$ for the total flow time of the algorithm, which is a random variable, and call the algorithm $\eta$-speed $\kappa$-competitive if~$\ex[\ALG]\le\kappa\cdot\OPT$ on every instance.

\begin{theorem}
    \label{thm:speed-lower-bound}
    Let~$b\ge8$ be a power of two, let~$h\ge2\log_2b$ and~$D\ge b\cdot2^{2bh}$ be integers, and let~$1\le\eta\le b/8$.
    For every randomized online algorithm with speed~$\eta$, there is a PSP instance with unit weights, a binary constraint matrix, and~$D$ resources on which
    \begin{equation*}
        \ex[\ALG]\ge\frac{h}{8b}\cdot\OPT.
    \end{equation*}
    This holds even if the algorithm knows the release dates and processing requirements in advance and learns only the column~$B_j$ of each job~$j$ at time~$r_j$.
\end{theorem}

The smallest number~$D$ of resources that the theorem permits satisfies~$\log D=\Theta(bh)$.
Choosing~$b$ proportional to~$\eta$ and~$h$ proportional to~$\kappa b$ gives the following tradeoff between speed, competitive ratio, and number of resources.

\begin{corollary}
    \label{cor:speed-lower-bound}
    Let~$D\ge2$ be an integer, and let~$\eta\ge1$ and~$\kappa\ge1$.
    Suppose that a randomized online algorithm is $\eta$-speed $\kappa$-competitive for minimizing the total flow time on all PSP instances with unit weights and a binary constraint matrix with~$D$ rows.
    Then
    \begin{equation}
        \log_2D\le4352\cdot\kappa\eta^2,
        \label{eq:lb-tradeoff}
    \end{equation}
    even if the algorithm knows the release dates and processing requirements in advance.
    In particular, such an algorithm needs speed~$\Omega(\sqrt{\log D})$ if~$\kappa$ is constant, and its competitive ratio is~$\Omega(\log D)$ if~$\eta$ is constant.
\end{corollary}

For comparison, Im, Kulkarni, and Munagala~\cite{ImKM18} show that no deterministic nonclairvoyant algorithm is $O(1)$-competitive at speed~$o(\sqrt{\log\log\log D})$, and that every such algorithm has competitive ratio~$\Omega(\log D)$ at constant speed.
\Cref{cor:speed-lower-bound} improves the first bound and extends both to randomized algorithms that know the release dates and processing requirements in advance.

\subsection{Overview}

We prove~\Cref{thm:speed-lower-bound} by Yao's principle~\cite{Yao77}.
We construct a random instance on which every online algorithm with speed~$\eta\le b/8$ has expected total flow time at least~$b^2h/4$ (\Cref{sec:lb-online}), whereas for every outcome, an offline schedule of speed~$1$ has total flow time at most~$2b^3$ (\Cref{sec:lb-offline}).
For each algorithm, there is an outcome for which its expected total flow time is at least the average over all outcomes, and this outcome gives the desired instance.

\paragraph{Marked rows.}
We divide the interval~$[0,1)$ into~$2h$ slots, divide each slot in the same way, and repeat this for~$b$ levels of intervals.
At the start of each of the first~$h$ slots of every interval, we release a~$b\times b$ array of jobs and \emph{mark} one of its rows at random.
The resources are chosen such that the marked row continues to share resources with the jobs released in later slots of the same interval, whereas the other rows soon stop doing so.
A good schedule should therefore finish the marked row within the slot in which it is released, and process the other rows later.
The offline schedule knows the marks and does exactly this.
This leaves enough capacity for the jobs of deeper levels that are released during this slot, because every resource that they share with the array is used by only one marked job of the array.

The online algorithm cannot tell which row is marked when an array is released, because the mark affects only which resources the jobs released later use.
In fact, for every time~$t\in[0,1)$, we can choose a random resource such that, given what the algorithm knows, each job of the arrays released so far in the intervals containing~$t$ is as likely to use this resource as to be marked.
Since the jobs that use this resource have a total rate of at most~$1$, the marked jobs of these arrays, on all~$b$ levels together, have an expected total rate of at most~$1$.
However, all marked jobs of the instance together need~$\frac14$ unit of processing on each of the~$b$ levels, and thus~$\frac b4$ units in total.
With speed~$\eta\le\frac b8$, they receive at most half of this during their own intervals in expectation, and a marked job that is unfinished at the end of its interval has a flow time of at least half the length of the interval.

\paragraph{Overlapping marks.}
For this argument, we need a resource for every possible outcome of the marks of up to~$h$ arrays on each of the~$b$ levels.
Independent marks would have~$b^{\Theta(bh)}$ outcomes and would cost a factor of~$\log b$ in~$\log D$.
Instead, we draw one random bit string per interval, and the marked rows of its arrays~$1,2,\dots,h$ are the windows of~$k\coloneqq\log_2b$ bits that start at the positions~$1,2,\dots,h$ of this string.
Then each further array adds only one new bit, and~$2^{O(bh)}$ resources suffice.
The downside is that the resources of later jobs may reveal the bits of a mark, one per slot.
An unmarked row that first differs from the marked row in the~$m$th bit may share resources with new jobs for~$m$ slots, so the offline schedule postpones it by~$O(m)$ slots.
However, half of the rows already differ in the first bit, a quarter differ for the first time in the second bit, and so on, so the average delay is only a constant number of slots.

\subsection{Instance Construction}
\label{sec:lb-instances}

Fix a power of two~$b=2^k\ge8$ and integers~$h\ge2k$ and~$D\ge b\cdot2^{2bh}$.
We construct a random instance.
Its release dates and processing requirements are fixed, and only the constraint matrix~$B$ is random.

\paragraph{Intervals.}
We divide an interval~$I$ into~$2h$ \emph{slots}~$I^{(1)},\dots,I^{(2h)}$ of equal length~$\tau_I\coloneqq\frac{\abs{I}}{2h}$, numbered from left to right, where~$\abs{I}$ denotes the length of~$I$.
All intervals and slots are closed on the left and open on the right.
Level~$1$ consists of the interval~$[0,1)$, and for~$\ell<b$, the intervals of level~$\ell+1$ are the slots of all intervals of level~$\ell$.
Let~$\mathcal I$ be the set of the intervals of all~$b$ levels.
Each level partitions~$[0,1)$.
Hence every time~$t\in[0,1)$ lies in exactly one interval of each level, and~$\sum_{I\in\mathcal I}\abs{I}=b$.

\paragraph{Jobs.}
At the start of each of the first~$h$ slots of every interval~$I\in\mathcal I$, we release~$b^2$ jobs.
We arrange the~$b^2$ jobs released for~$I$ at the start of~$I^{(i)}$ in a~$b\times b$ array, which we call \emph{array~$i$ of~$I$}.
Its rows and columns are indexed by the~$b$ bit strings of length~$k$, and we denote the job in row~$v\in\{0,1\}^k$ and column~$c\in\{0,1\}^k$ by~$(I,i,v,c)$ and call it a \emph{job of~$I$}.
Each such job has weight~$1$ and processing requirement
\begin{equation}
    p_I\coloneqq\frac{\abs{I}}{4bh}=\frac{\tau_I}{2b}.
    \label{eq:lb-size}
\end{equation}
Since only the first~$h$ slots of~$I$ have arrays, every job of~$I$ is released at least~$\frac{\abs{I}}2$ time units before the end of~$I$.

\begin{figure}[tb]
    \centering
    \begin{tikzpicture}[
        x=1.12cm,y=1cm,
        lab/.style={font=\footnotesize},
        win/.style={fill=col1!50,draw=black!65}
    ]
        \foreach \i/\m in {1/5,2/3,3/6,4/5,5/2,6/4}{
            \begin{scope}[shift={({\i-1},0.95)}]
                \fill[col1!50] (0,{0.7-\m*0.0875}) rectangle +(0.625,-0.0875);
                \foreach \n in {1,...,7}{\draw[black!35,very thin] (0.078125*\n,0) -- +(0,0.7) (0,0.0875*\n) -- +(0.625,0);}
                \draw[black!65] (0,0) rectangle (0.625,0.7);
                \draw[black!65] (0,0) -- (0,-0.35);
            \end{scope}
        }
        \node[lab,anchor=east] at (-0.1,1.3) {arrays};
        \foreach \i/\x in {1/1,2/0,3/1,4/1,5/0,6/1,7/0,8/0,9/1,10/1,11/1,12/0}{
            \draw[black!65] ({\i-1},0) rectangle (\i,0.6);
            \node[lab] at ({\i-0.5},0.3) {$\mathtt{\x}$};
        }
        \draw[thick] (0,0) rectangle (12,0.6);
        \node[lab,anchor=east] at (-0.1,0.3) {$X^I$};
        \foreach \i/\x/\y/\z in {1/1/0/1,2/0/1/1,3/1/1/0}{
            \begin{scope}[shift={({\i-1},{-0.12-0.42*\i})}]
                \draw[win] (0.05,0) rectangle (2.95,0.34);
                \node[lab] at (0.5,0.17) {$\mathtt{\x}$};
                \node[lab] at (1.5,0.17) {$\mathtt{\y}$};
                \node[lab] at (2.5,0.17) {$\mathtt{\z}$};
                \node[lab,anchor=west] at (2.95,0.17) {array~$\i$};
            \end{scope}
        }
        \node[lab,anchor=east,align=right] at (-0.1,-0.79) {marked\\[-2pt]rows};
        \draw[densely dotted] (8,0) -- (6.5,-0.75);
        \draw[densely dotted] (9,0) -- (12,-0.75);
        \draw[fill=black!8,thick] (6.5,-1.1) rectangle (12,-0.75);
        \foreach \i in {1,...,11}{\draw[black!65] ({6.5+\i*5.5/12},-1.1) -- ({6.5+\i*5.5/12},-0.75);}
        \node[lab,anchor=north] at (9.25,-1.1) {slot~$I^{(9)}$ as an interval of the next level};
    \end{tikzpicture}
    \caption{An interval~$I$ with its~$2h$ slots for~$k=3$, $b=8$, and~$h=6$ (schematic).
    The number in slot~$I^{(i)}$ is the bit~$X^I_i$.
    An array is released at the start of each of the first~$h$ slots, and its marked row (shaded) is given by the~$k$ bits that start in this slot.
    On all but the last level, every slot is an interval of the next level, in which the construction repeats with a new random string.}
    \label{fig:lb-interval}
\end{figure}
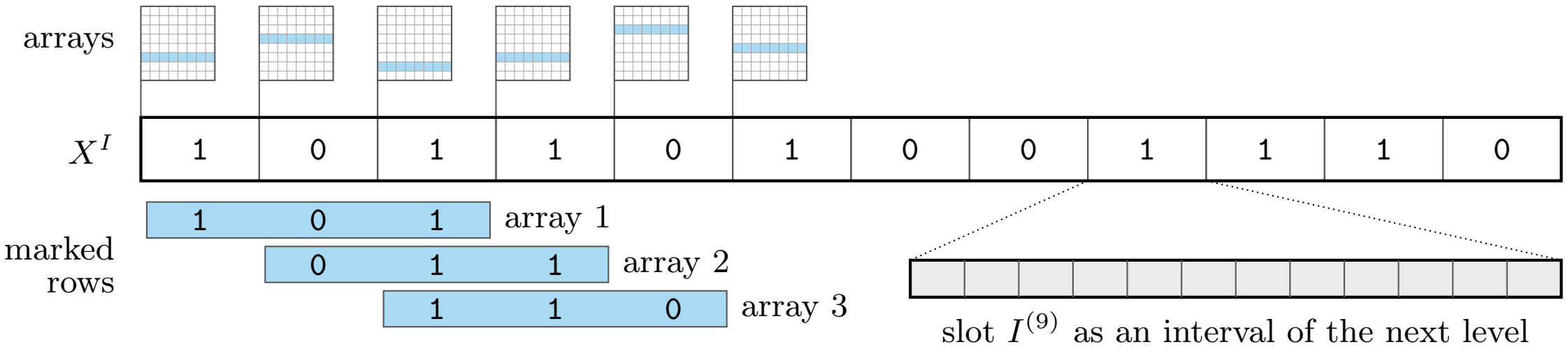

\paragraph{Marks.}
For every interval~$I\in\mathcal I$, we draw a string~$X^I=X^I_1X^I_2\cdots X^I_{2h}$ of independent uniformly random bits, one for each slot, independently of all other intervals.
For a string~$Y$ and a position~$i$, let~$Y[i]\coloneqq Y_iY_{i+1}\cdots Y_{i+k-1}$ be the \emph{window} of~$k$ bits that starts at position~$i$.
The \emph{mark} of array~$i$ of~$I$ is the window~$X^I[i]$, the row with this index is the \emph{marked row}, and its~$b$ jobs are the \emph{marked jobs} of this array.
The window exists because~$i+k-1\le h+k-1\le2h$.
Every single mark is uniformly distributed over the~$b$ rows, but the marks of two consecutive arrays have~$k-1$ bits in common (\Cref{fig:lb-interval}).
The algorithm does not observe the strings.
They influence the instance only through the resources, which we define such that the bit~$X^I_i$ affects only jobs that are released at or after the end of slot~$I^{(i)}$ (\Cref{lem:lb-hidden}).

\paragraph{Resources.}
There is one resource for every tuple~$\omega=(z,g^1,\dots,g^b)$ that consists of a \emph{guess}~$g^\ell$ for every level~$\ell\in[b]$, which is a possibly empty bit string of length less than~$2h$, and a \emph{shift}~$z\in\{0,1\}^k$.
There are~$2^{2h}-1$ possible guesses for each level, so there are~$b\cdot(2^{2h}-1)^b\le D$ such tuples.
We add resources that no job uses until there are exactly~$D$ resources in total.

Fix a tuple~$\omega=(z,g^1,\dots,g^b)$.
To define which jobs use the resource~$\omega$, we first define its \emph{path}, which is a sequence of nested intervals with at most one interval of each level.
Only jobs of intervals on the path can use~$\omega$.
The path starts with the interval~$[0,1)$ of level~$1$.
Suppose that it has reached an interval~$I$ of level~$\ell$, and let~$q-1$ be the length of the guess~$g^\ell$, so~$q\in[2h]$.
If~$\ell<b$ and the guess is correct, that is, $g^\ell=X^I_1\cdots X^I_{q-1}$, then the path continues with the slot~$I^{(q)}$, which is an interval of level~$\ell+1$.
Otherwise, the path ends with~$I$.

We now define which jobs of these intervals use~$\omega$.
Let~$I$ be any interval on the path, and let~$\ell$ and~$q$ be as above.
The resource~$\omega$ \emph{meets} array~$i$ of~$I$ if~$i\le\min\{q,h\}$ and the first~$i-1$ bits of the guess are correct, that is, $g^\ell_j=X^I_j$ for all~$j<i$.
In this case, exactly one job in every column~$c$ of the array uses~$\omega$, namely the job in row~$Y^c[i]$, where
\begin{equation}
    Y^c\coloneqq g^\ell(z\oplus c)
    \label{eq:lb-strand}
\end{equation}
is the string that consists of the guess~$g^\ell$ followed by the~$k$ bits of the bitwise exclusive or~$z\oplus c$.
It has length~$q-1+k$, so the window~$Y^c[i]$ exists for every~$i\le q$.
No other jobs use~$\omega$.

\begin{figure}[tb]
    \centering
    \begin{tikzpicture}[x=0.335cm,y=0.335cm,lab/.style={font=\footnotesize}]
        \foreach \i/\offset/\marked/\rows in {
            1/0.0/5/{5,5,5,5,5,5,5,5},
            2/9.3/3/{2,2,2,2,3,3,3,3},
            3/18.6/6/{4,4,5,5,6,6,7,7},
            4/27.9/5/{0,1,2,3,4,5,6,7}%
        }{
            \begin{scope}[shift={(\offset,0)}]
                \fill[col1!50] (0,-\marked) rectangle (8,{-\marked-1});
                \foreach \n in {1,...,7}{\draw[black!38] (\n,0) -- (\n,-8) (0,-\n) -- (8,-\n);}
                \draw[black!65] (0,0) rectangle (8,-8);
                \foreach \r [count=\j from 0] in \rows {
                    \fill (\j+0.5,{-\r-0.5}) circle (1.6pt);
                }
                \node[lab] at (4,0.8) {array~$\i$};
            \end{scope}
        }
        \foreach \r/\bits in {0/000,1/001,2/010,3/011,4/100,5/101,6/110,7/111}{
            \node[lab,left,inner sep=2pt] at (0,{-\r-0.5}) {$\mathtt{\bits}$};
        }
        \node[lab] at (17.95,-10.2) {(a) The jobs that use~$\omega$};
        \begin{scope}[shift={(39.2,0)}]
            \fill[black!12] (0,-3) rectangle (8,-4);
            \foreach \c/\s/\a in {0/1/1,1/1/1,2/1/1,3/1/1,4/1/1,5/1/1,6/1/1,7/1/1,4/2/2,5/2/2,6/2/2,7/2/2,4/3/3,5/3/3,5/4/4}{
                \fill[col1!50] (\c,-\s) rectangle +(1,1);
                \node[lab] at (\c+0.5,{-\s+0.5}) {$\a$};
            }
            \foreach \c/\s/\a in {0/5/4,1/5/4,2/5/4,3/5/4,0/6/3,1/6/3,2/6/3,3/6/3,0/7/2,1/7/2,2/7/2,3/7/2,6/7/4,7/7/4,6/8/3,7/8/3,4/9/4}{
                \node[lab] at (\c+0.5,{-\s+0.5}) {$\a$};
            }
            \foreach \n in {1,...,7}{\draw[black!38] (\n,0) -- (\n,-9);}
            \foreach \n in {1,...,8}{\draw[black!38] (0,-\n) -- (8,-\n);}
            \draw[black!65] (0,0) rectangle (8,-9);
            \foreach \s in {1,...,9}{\node[lab,left,inner sep=2pt] at (0,{-\s+0.5}) {$\s$};}
            \node[lab,left,inner sep=2pt] at (0,0.8) {slot}; \node[lab] at (4,0.8) {column~$c$};
            \node[lab] at (2.4,-10.2) {(b) The offline schedule};
        \end{scope}
    \end{tikzpicture}
    \caption{The jobs of the interval~$I$ from~\Cref{fig:lb-interval} that use a resource~$\omega$ whose path contains~$I$, with~$g^\ell=\mathtt{101}$ and~$z=\mathtt{000}$, so~$q=4$ and~$Y^c=\mathtt{101}\,c$.
    The columns are ordered from~$\mathtt{000}$ to~$\mathtt{111}$.
    (a)~The dots show the jobs that use~$\omega$, and the marked rows are shaded blue.
    The guess is correct, so~$\omega$ meets these four arrays.
    (b)~The slots in which the offline schedule of~\Cref{sec:lb-offline} processes these~$32$ jobs.
    An entry~$i$ in column~$c$ stands for the job in this column of array~$i$, and it is shaded blue if the job is marked.
    No column has two entries in the same slot, and slot~$4$ (gray), with which the path continues if~$\ell<b$, has only one entry.}
    \label{fig:lb-resource}
\end{figure}
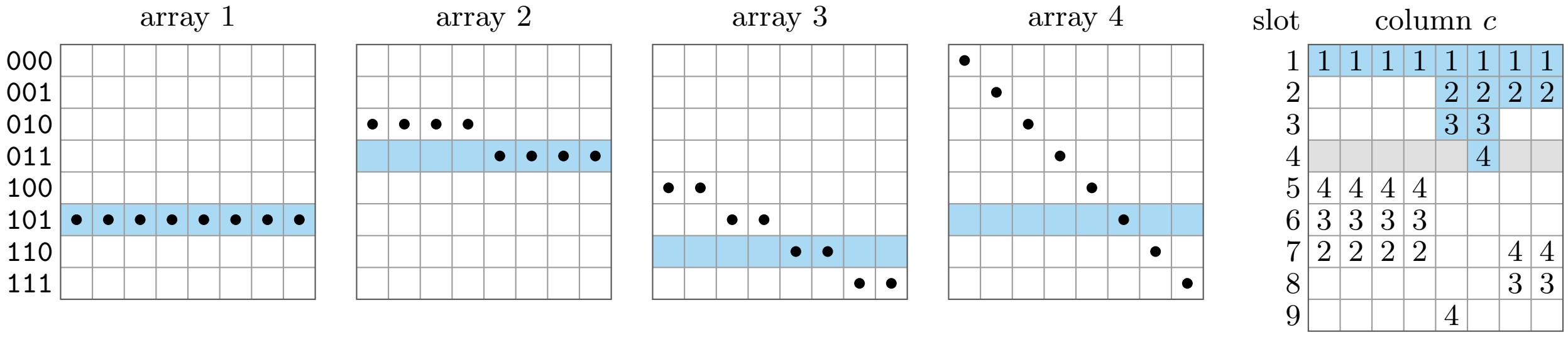

\Cref{fig:lb-resource}(a) shows an example with~$q=4$.
In array~$1$, the window~$Y^c[1]$ is part of the guess, so all~$b$ jobs that use~$\omega$ are in the same row, and since the guess is correct, this is the marked row.
In array~$4$, the guess is used up, so the~$b$ jobs that use~$\omega$ are in the pairwise different rows~$z\oplus c$.

The constraint matrix~$B$ has a row for every resource and a column for every job, and the entry is~$1$ if the job uses the resource and~$0$ otherwise.
Every job~$(I,i,v,c)$ uses at least one resource.
Indeed, take correct guesses of suitable lengths at the levels above, such that the path contains~$I$, the guess~$X^I_1\cdots X^I_{i-1}$ at the level of~$I$, arbitrary guesses at the levels below, and the shift~$z\coloneqq v\oplus c$.
Then~$q=i$, so this resource meets array~$i$ of~$I$, and~$Y^c[i]=z\oplus c=v$.
Therefore, every job has a maximum rate of exactly~$1$, and the instance satisfies the assumptions on PSP.

\subsection{Lower Bound on the Total Flow Time of Online Algorithms}
\label{sec:lb-online}

Fix a randomized online algorithm with speed~$1\le\eta\le\frac b8$ that may know the release dates and processing requirements in advance, and let~$y(t)$ be its rates on the random instance.
The random bits of the algorithm are independent of the strings~$X^I$, and we take expectations over both.

Every interval~$I$ has~$h$ arrays with~$b$ marked jobs each.
By definition of~$p_I$ (i.e.,~\eqref{eq:lb-size}) and~$\sum_{I\in\mathcal I}\abs{I}=b$, the marked jobs have total processing requirement
\begin{equation*}
    \sum_{I\in\mathcal I}bh\cdot p_I=\frac14\sum_{I\in\mathcal I}\abs{I}=\frac b4\ge2\eta.
\end{equation*}
We show that at every time~$t$, the marked jobs that are released by time~$t$ and belong to an interval containing~$t$ have an expected total rate of at most~$1$ (\Cref{lem:lb-hidden,lem:lb-one-resource}), so they receive at most~$\eta$ units in expectation during their own intervals.
This shortfall causes an expected total flow time of at least~$\frac{b^2h}4$ (\Cref{lem:lb-alg}).

We say that the bit~$X^I_i$ is \emph{revealed} at the end of slot~$I^{(i)}$ and \emph{hidden} before.
The algorithm need not learn every revealed bit, but it has no information about the hidden ones.

\begin{lemma}
    \label{lem:lb-hidden}
    For every time~$t\in[0,1)$, the rates~$y(t)$ are determined by the random bits of the algorithm and the bits~$X^I_i$ that are revealed by time~$t$.
    In particular, conditioned on these random bits and revealed bits, $y(t)$ is fixed, and the hidden bits are still independent and uniformly random.
\end{lemma}
\begin{proof}
    No job uses the resources that do not belong to a tuple, so fix a bit~$X^I_i$ and a resource~$\omega=(z,g^1,\dots,g^b)$.
    Whether the path of~$\omega$ contains~$I$ does not depend on~$X^I$, and if the path does not contain~$I$, then the bit~$X^I_i$ does not affect which jobs use~$\omega$.
    Otherwise, let~$q-1$ be the length of the guess of~$\omega$ for the level of~$I$.
    The bit~$X^I_i$ only affects whether~$\omega$ meets the arrays~$i+1,\dots,h$ of~$I$ and, if~$q>i$, whether the path continues with the slot~$I^{(q)}$.
    The rows~$Y^c[a]$ of the jobs that use~$\omega$ in an array~$a$ do not depend on the strings.
    Thus the bit~$X^I_i$ only affects which jobs of the arrays~$i+1,\dots,h$ and of intervals inside the slots~$I^{(i+1)},\dots,I^{(2h)}$ use~$\omega$, and these jobs are all released at or after the end of slot~$I^{(i)}$.
    Hence, if the bit~$X^I_i$ is still hidden at time~$t$, then it does not affect the columns of~$B$ for the jobs released by time~$t$, and the algorithm knows no other columns at this time.
    The release dates and the processing requirements do not depend on the strings at all.
    Therefore, the input up to time~$t$ is determined by the revealed bits, and the rates~$y(t)$ are determined by this input and the random bits of the algorithm.
    The last claim follows because all bits are independent and~$t$ determines which are revealed.
\end{proof}

For~$t\in[0,1)$, let~$Z(t)$ be the total rate at time~$t$ of all marked jobs that are released by time~$t$ and belong to an interval containing~$t$.

\begin{lemma}
    \label{lem:lb-one-resource}
    For every~$t\in[0,1)$, we have~$\ex[Z(t)]\le1$.
\end{lemma}
\begin{proof}
    Fix~$t\in[0,1)$.
    For every level~$\ell\in[b]$, let~$I_\ell$ be the interval of this level that contains~$t$, and let~$s_\ell$ be the index of the slot of~$I_\ell$ that contains~$t$.
    The arrays of~$I_\ell$ released by time~$t$ are the arrays~$i\le\min\{s_\ell,h\}$, and the revealed bits of~$X^{I_\ell}$ are its first~$s_\ell-1$ bits.

    We choose one resource~$\omega$ whose path consists of all intervals~$I_1,\dots,I_b$.
    It guesses exactly the revealed bits, that is, $g^\ell\coloneqq X^{I_\ell}_1\cdots X^{I_\ell}_{s_\ell-1}$ for every level~$\ell$, and we draw its shift~$z$ uniformly at random, independently of everything else.
    All guesses are correct and~$I_\ell^{(s_\ell)}=I_{\ell+1}$ for~$\ell<b$, so this is indeed the path of~$\omega$, and~$\omega$ meets the arrays~$i\le\min\{s_\ell,h\}$ of each interval~$I_\ell$.
    Let~$Y^{\ell,c}\coloneqq g^\ell(z\oplus c)$ be the string~\eqref{eq:lb-strand} of~$\omega$ for level~$\ell$ and column~$c$, so in each of these arrays, the job in row~$Y^{\ell,c}[i]$ and column~$c$ uses~$\omega$.
    Since~$\omega$ has capacity~$1$ and~$y(t)$ is feasible, we obtain
    \begin{equation}
        \sum_{\ell\in[b]}\ \sum_{i=1}^{\min\{s_\ell,h\}}\ \sum_{c\in\{0,1\}^k}y_{(I_\ell,\,i,\,Y^{\ell,c}[i],\,c)}(t)\le1.
        \label{eq:lb-load}
    \end{equation}
    The resource~$\omega$ depends on the strings~$X^I$ and on~$z$, but~\eqref{eq:lb-load} holds for every outcome.

    If we replace every row~$Y^{\ell,c}[i]$ by the marked row~$X^{I_\ell}[i]$, then the left-hand side of~\eqref{eq:lb-load} becomes~$Z(t)$.
    It remains to show that this does not change the expectation of any term.
    Fix~$\ell$, $i\le\min\{s_\ell,h\}$, and~$c$, and condition on the random bits of the algorithm and on all revealed bits.
    By~\Cref{lem:lb-hidden}, the rates~$y(t)$ are then fixed.
    In the positions before~$s_\ell$, the strings~$X^{I_\ell}$ and~$Y^{\ell,c}$ have the same revealed bits.
    Since~$i\le s_\ell$, all other positions of the window at position~$i$ are among~$s_\ell,\dots,s_\ell+k-1$.
    There, $X^{I_\ell}$ has hidden bits and~$Y^{\ell,c}$ has bits of~$z\oplus c$, and in both strings, these bits are independent and uniformly random.
    Hence the rows~$X^{I_\ell}[i]$ and~$Y^{\ell,c}[i]$ have the same conditional distribution, and the rates of the jobs in these two rows of column~$c$ have the same conditional expectation.
    Taking the expectation over the random bits of the algorithm and the revealed bits and summing over all terms, we conclude that~$\ex[Z(t)]$ is the expectation of the left-hand side of~\eqref{eq:lb-load}, which is at most~$1$.
\end{proof}

A marked job of~$I$ has a flow time of at least~$\frac{\abs I}2$ unless it receives all its~$p_I=\frac{\abs{I}}{4bh}$ units of processing during~$I$.
The expected shortfall of processing therefore gives a lower bound on the expected total flow time.

\begin{lemma}
    \label{lem:lb-alg}
    We have~$\ex[\ALG]\ge\frac{b^2h}4$.
\end{lemma}
\begin{proof}
    For a marked job~$j$ of an interval~$I\in\mathcal I$, let~$V_j\coloneqq\eta\int_{I\cap[r_j,\infty)}y_j(t)\dd t$ be the amount of processing that it receives during~$I$.
    By the definition of~$Z(t)$, the amounts~$V_j$ of all marked jobs sum to~$V\coloneqq\eta\int_0^1Z(t)\dd t$.
    Since the rates are nonnegative, \Cref{lem:lb-one-resource} gives~$\ex[V]\le\eta$.

    We claim that every marked job~$j$ of an interval~$I\in\mathcal I$ satisfies
    \begin{equation}
        C_j-r_j\ge\frac{\abs{I}}2-2bh\cdot V_j.
        \label{eq:lb-flow}
    \end{equation}
    If~$j$ is still unfinished at the end of~$I$, then~$C_j-r_j\ge\frac{\abs{I}}2$ because~$j$ was released in the first half of~$I$.
    Otherwise~$V_j\ge p_I=\frac{\abs{I}}{4bh}$, so the right-hand side of~\eqref{eq:lb-flow} is nonpositive.

    The flow times of the unmarked jobs are nonnegative.
    Summing~\eqref{eq:lb-flow} over the~$bh$ marked jobs of every interval~$I\in\mathcal I$ and using~$\sum_{I\in\mathcal I}\abs{I}=b$ therefore gives
    \begin{equation*}
        \ALG
        \ge\sum_{I\in\mathcal I}bh\cdot\frac{\abs{I}}2-2bh\cdot V
        =\frac{b^2h}2-2bh\cdot V.
    \end{equation*}
    Using~$\ex[V]\le\eta$ and~$\eta\le\frac b8$, we conclude that
    \begin{equation*}
        \ex[\ALG]
        \ge\frac{b^2h}2-2bh\cdot\eta
        \ge\frac{b^2h}2-\frac{b^2h}4
        =\frac{b^2h}4.
        \qedhere
    \end{equation*}
\end{proof}

\subsection{The Offline Schedule}
\label{sec:lb-offline}

For every outcome of the strings, we define a schedule of speed~$1$ and show that its total flow time is at most~$2b^3$.
It processes every job of an interval~$I$ at rate~$\frac1{2b}$ during a single slot of~$I$, which has length~$\tau_I$.
By~\eqref{eq:lb-size}, the job then receives~$\frac{\tau_I}{2b}=p_I$ units of processing and completes.
The slot of a job in row~$v$ and column~$c$ of array~$i$ depends on how long~$v$ agrees with the marked row~$X^I[i]$.
\begin{itemize}
    \item If~$v$ is the marked row, then the job runs in slot~$I^{(i)}$, immediately after its release.
    \item Otherwise, let~$m\in[k]$ be the index of the first bit in which~$v$ differs from the marked row.
    This is the bit~$X^I_u$ of the string for~$u\coloneqq i+m-1$, and the job runs in slot~$I^{(u+m)}$.
\end{itemize}
The slot~$I^{(u+m)}$ lies in~$I$ and after the release of the job because~$h\ge2k$ implies~$i<u+m\le h+2k-1<2h$.

We wait until the end of slot~$I^{(u)}$, because until then, jobs of deeper levels may use the same resources as this job.
Jobs released later do not.
Indeed, for every resource that our job uses, the row~$v$ is the window~$Y^c[i]$ of the string~$Y^c$ from~\eqref{eq:lb-strand}, so~$Y^c$ differs from~$X^I$ in position~$u$.
Hence the~$u$th bit of the guess is wrong or does not exist, and in both cases, no job released at or after the end of slot~$I^{(u)}$ uses this resource.
We wait for~$m-1$ further slots to separate the jobs of~$I$ in the same column~$c$ that use the same resource.
We show below that the unmarked ones all wait for the same bit~$X^I_u$, the first one in which~$X^I$ differs from~$Y^c$.
They belong to different arrays~$i$, so they have different values of~$m=u-i+1$ and run in different slots (\Cref{fig:lb-resource}(b)).

\begin{lemma}
    \label{lem:lb-opt}
    For every outcome of the strings, we have~$\OPT\le2b^3$.
\end{lemma}
\begin{proof}
    We first show that the schedule respects the resource capacities.
    This is clear for resources that no job uses, so fix a resource~$\omega=(z,g^1,\dots,g^b)$ and a time~$t\in[0,1)$.
    We show that fewer than~$2b$ jobs that use~$\omega$ are processed at time~$t$.
    Since each of them has rate~$\frac1{2b}$, the capacity of~$\omega$ is then respected.

    Every job is processed within its own interval, so we only need to consider the intervals on the path of~$\omega$ that contain~$t$.
    Let these intervals be~$I_1\supset I_2\supset\dots\supset I_r$.
    The path starts with~$[0,1)$ and its intervals are nested, so~$I_\ell$ has level~$\ell$, and the path continues from~$I_\ell$ with~$I_{\ell+1}$ for every~$\ell<r$.
    We show that at most~$b$ jobs of~$I_r$ and at most one job of each~$I_\ell$ with~$\ell<r$ use~$\omega$ and are processed at time~$t$.
    This suffices, because~$r\le b$, so these are at most~$b+(b-1)<2b$ jobs in total.

    Let~$I=I_\ell$ with~$\ell\le r$, and fix a column~$c$.
    We compare the string~$Y^c=g^\ell(z\oplus c)$ from~\eqref{eq:lb-strand} with~$X^I$.
    Let~$u$ be the first position in which they differ, where~$u\coloneqq\infty$ if they agree in all positions that both strings have.
    Consider an array~$i$ of~$I$ that~$\omega$ meets, so its job in row~$Y^c[i]$ and column~$c$ uses~$\omega$.
    Then the first~$i-1$ bits of~$g^\ell$, which are also the first bits of~$Y^c$, are correct, and hence~$i\le u$.
    \begin{itemize}[nosep]
        \item If~$i+k-1<u$, then~$Y^c[i]=X^I[i]$, so the job is marked and runs in slot~$i<u$.
        \item If~$i+k-1\ge u$, then the row~$Y^c[i]$ first differs from the marked row in the bit~$X^I_u$, which is its~$m$th bit for~$m=u-i+1$, so the job runs in slot~$u+m=2u-i+1>u$.
    \end{itemize}
    Since~$u$ does not depend on~$i$, different arrays~$i$ give different slots.
    Therefore, at most one job in column~$c$ of the arrays of~$I$ uses~$\omega$ and is processed at time~$t$.
    Summing over the~$b$ columns gives at most~$b$ jobs of~$I$, which proves the claim for~$I_r$.

    Now let~$\ell<r$.
    Then the path continues from~$I=I_\ell$ with~$I_{\ell+1}=I^{(q)}$, where~$q-1$ is the length of~$g^\ell$, so~$t\in I^{(q)}$ and the guess~$g^\ell$ is correct.
    Hence~$Y^c$ and~$X^I$ agree in the first~$q-1$ positions, and~$u\ge q$ for every column~$c$.
    By the case distinction above, every unmarked job of~$I$ that uses~$\omega$ runs in a slot with an index larger than the position~$u\ge q$ of its column, and thus after~$I^{(q)}$.
    The marked jobs run in the slot in which they are released.
    So only marked jobs of array~$q$ can use~$\omega$ and be processed at time~$t$.
    If~$q>h$, there is no such array.
    Otherwise, the~$b$ jobs of array~$q$ that use~$\omega$ are in the pairwise different rows~$Y^c[q]=z\oplus c$, so there is one in each of the~$b$ rows, and exactly one of them is marked.

    We now bound the total flow time of this schedule.
    Consider array~$i$ of an interval~$I$.
    For each~$m\in[k]$, a~$2^{-m}$ fraction of its rows first differ from the marked row in the~$m$th bit.
    Their jobs are released at the start of slot~$i$ and complete at the end of slot~$i+2m-1$, so their flow time is~$2m\cdot\tau_I$.
    The remaining~$2^{-k}$ fraction is the marked row, whose jobs have flow time~$\tau_I$.
    Since~$2^{-k}=\sum_{m>k}2^{-m}\le\sum_{m>k}2^{-m}\cdot2m$, the average flow time of the~$b^2$ jobs of this array is at most~$\tau_I\sum_{m\ge1}2^{-m}\cdot2m=4\tau_I$.
    Since~$I$ has~$h$ arrays, $\tau_I=\frac{\abs{I}}{2h}$, and~$\sum_{I\in\mathcal I}\abs{I}=b$, the total flow time of the schedule is at most
    \begin{equation*}
        \sum_{I\in\mathcal I}h\cdot b^2\cdot4\tau_I
        =2b^2\sum_{I\in\mathcal I}\abs{I}
        =2b^3.
        \qedhere
    \end{equation*}
\end{proof}

\subsection{Proofs of the Lower Bounds}
\label{sec:lb-proofs}

\begin{proof}[Proof of~\Cref{thm:speed-lower-bound}]
    By~\Cref{lem:lb-alg}, the expectation of~$\ALG$ over the strings and the random bits of the algorithm is at least~$\frac{b^2h}4$.
    Hence, by Yao's principle~\cite{Yao77}, there is an outcome of the strings for which the expectation of~$\ALG$ over the random bits alone is at least~$\frac{b^2h}4$.
    For this outcome, \Cref{lem:lb-opt} gives~$\OPT\le2b^3$, and therefore
    \begin{equation*}
        \ex[\ALG]\ge\frac{b^2h}4=\frac h{8b}\cdot2b^3\ge\frac h{8b}\cdot\OPT.
    \end{equation*}
    The instance with these strings has the claimed properties.
\end{proof}

Finally, we prove~\Cref{cor:speed-lower-bound}, which implies~\Cref{thm:general}~\ref{thm:general-lower}.

\begin{proof}[Proof of~\Cref{cor:speed-lower-bound}]
    Let~$b=2^k$ be the smallest power of two with~$b\ge8\eta$, and let~$h\coloneqq\floor{8\kappa b}+1$.
    Then~$8\le b<16\eta$ and~$h>8b\ge2k$.
    If~$D\ge b\cdot2^{2bh}$, then~\Cref{thm:speed-lower-bound} provides an instance with~$D$ resources on which the algorithm satisfies~$\ex[\ALG]\ge\frac h{8b}\cdot\OPT>\kappa\cdot\OPT$, because~$h>8\kappa b$ and~$\OPT\ge\sum_{j\in J}p_j>0$ (all maximum rates are~$1$).
    This contradicts the assumption that the algorithm is $\eta$-speed $\kappa$-competitive.
    Hence~$D<b\cdot2^{2bh}$.
    Using~$h\le8\kappa b+1$, then~$2b+k\le3b\le\kappa b^2$, and finally~$b<16\eta$, we conclude that
    \begin{equation*}
        \log_2D
        <2bh+k
        \le16\kappa b^2+2b+k
        \le17\kappa b^2
        \le4352\cdot\kappa\eta^2.
        \qedhere
    \end{equation*}
\end{proof}

The instances of~\Cref{thm:speed-lower-bound} have~$n=hb^2\sum_{\ell=1}^{b}(2h)^{\ell-1}\le b^2(2h)^b$ jobs, so~$\log n=O(b\log h)$.
With the choice of~$b$ and~$h$ in the proof of~\Cref{cor:speed-lower-bound}, every randomized online algorithm that is $\eta$-speed $\kappa$-competitive on all instances with at most~$n$ jobs satisfies~$\eta\log(\kappa\eta)=\Omega(\log n)$, even if it knows the release dates and processing requirements in advance.
Hence it needs speed~$\Omega(\log n/\log\log n)$ if~$\kappa$ is constant, which also improves the bound~$\Omega(\sqrt{\log n})$ of Im, Kulkarni, and Munagala~\cite[Section~5]{ImKM18} for deterministic nonclairvoyant algorithms.

\appendix
\crefalias{section}{appendix}
\crefalias{subsection}{appendix}
\crefalias{subsubsection}{appendix}
\section{Fixed Prices for Optimal Schedules}
\label{app:offline-prices}

\begin{proposition}
    \label{prop:offline-prices}
    Let~$\bm y^*$ be a $1$-speed feasible schedule with weighted flow time~$\OPT$, and let~$A(t)$ be its set of active jobs at time~$t$.
    Then there is a price vector~$\theta \in \RR^n_{>0}$ such that, for almost every~$t \geq 0$,
    \begin{equation*}
        \sum_{j\in A(t)} \theta_j y_j^*(t) = H_\theta(A(t)) .
    \end{equation*}
\end{proposition}
\begin{proof}
    Let~$C_j$ be the completion time of job~$j$ in~$\bm y^*$.
    The release dates and completion times cut the time from the first release date to the last completion time into finitely many half-open intervals of positive length.
    Let~$\mathcal I$ be the set of these intervals, and for~$I\in\mathcal I$, let~$A_I\coloneqq\{j\in J\mid I\subseteq[r_j,C_j)\}$, so that~$A(t)=A_I$ for all~$t\in I$.
    Consider the following linear program, which chooses rates~$x^I$ for every interval~$I\in\mathcal I$ and maximizes the total service subject to every job receiving at least its processing requirement:
    \begin{alignat*}{2}
        \text{maximize}\quad
            & \sum_{j\in J} \sum_{I\in\mathcal I} \abs{I}\cdot x^I_j \\
        \text{subject to} \quad
            & \sum_{I\in\mathcal I} \abs{I}\cdot x^I_j \geq p_j
            &&\quad\forall j\in J, \\
            & x^I\in\cP_{A_I}
            &&\quad\forall I\in\mathcal I.
    \end{alignat*}

    This program is feasible.
    Indeed, for~$I\in\mathcal I$, let~$\bar x^I_j \coloneqq \frac{1}{\abs{I}} \int_I y^*_j(t)\dd t$ for~$j\in A_I$ and~$\bar x^I_j \coloneqq 0$ for~$j\notin A_I$.
    Then~$\bar x^I\in\cP_{A_I}$, because~$B\ge0$ gives~$B\bar x^I \leq \frac{1}{\abs{I}}\int_I By^*(t)\dd t\le\ones$.
    For every job~$j$, the intervals~$I\in\mathcal I$ with~$j\in A_I$ partition~$[r_j,C_j)$, so~$\sum_{I\in\mathcal I}\abs{I}\cdot \bar x^I_j = \int_{r_j}^{C_j}y^*_j(t)\dd t = p_j$ by the definition of~$C_j$.

    Every feasible solution satisfies the first constraints with equality.
    To see this, let~$(x^I)_{I\in\mathcal I}$ be feasible, let~$z_j\coloneqq \sum_{I\in\mathcal I}\abs{I}\cdot x^I_j\ge p_j$ for~$j\in J$, and consider the schedule~$\bm x$ with~$x(t)\coloneqq x^I$ for~$t\in I$ and~$x(t)\coloneqq0$ at all other times~$t$.
    Since~$x^I_i=0$ for~$i\notin A_I$, every job~$i$ is served by~$\bm x$ only during~$[r_i,C_i)$ and receives~$z_i\ge p_i$ units of service there, so it completes in~$\bm x$ no later than~$C_i$.
    Hence~$\bm x$ is $1$-speed feasible, and its weighted flow time is at most that of~$\bm y^*$.
    Suppose that~$z_j > p_j$ for some job~$j$.
    The service~$\int_{r_j}^t x_j(s)\dd s$ that job~$j$ has received by time~$t$ is continuous in~$t$ and equals~$z_j>p_j$ at~$t=C_j$, so it reaches~$p_j$ strictly before~$C_j$.
    Thus job~$j$ completes strictly earlier in~$\bm x$ than in~$\bm y^*$, and since~$w_j>0$, the weighted flow time of~$\bm x$ is strictly smaller than~$\OPT$, a contradiction.
    Consequently, every feasible solution has objective value~$\sum_{j\in J} p_j$, which is therefore the optimal value.

    In the dual program, we write~$\abs{I}\cdot \beta^I_d$ for the multiplier of the constraint~$\sum_{j\in A_I} B_{dj} x^I_j \leq 1$ of~$x^I\in\cP_{A_I}$, and~$\theta_j-1$ for the multiplier of the first constraint for job~$j$.
    The dual then reads
    \begin{alignat*}{2}
        \text{minimize}\quad
            & \sum_{I\in\mathcal I} \abs{I}\sum_{d\in[D]} \beta^I_d - \sum_{j\in J}(\theta_j-1)\cdot p_j \\
        \text{subject to}\quad
            & \sum_{d\in[D]}B_{dj}\beta^I_d\ge\theta_j
            &&\quad\forall I\in\mathcal I,\ j\in A_I, \\
            & \theta_j\ge1
            &&\quad\forall j\in J, \\
            & \beta^I_d\ge0
            &&\quad\forall I\in\mathcal I,\ d\in[D].
    \end{alignat*}
    Since the primal program is feasible and its optimal value is finite, we can apply strong duality to conclude that the dual has an optimal solution~$(\theta,\beta)$ with the same objective value~$\sum_{j\in J}p_j$, that is, with~$\sum_{I\in\mathcal I}\abs{I} \sum_{d\in[D]}\beta^I_d=\sum_{j\in J} \theta_j p_j$.
    Since~$\theta\geq \ones$, we have~$\theta\in\RR^n_{>0}$.

    For every~$I\in\mathcal I$, the vector~$\beta^I$ is feasible for the minimization in~\Cref{fact:resource-prices} for~$H_\theta(A_I)$, so~$H_\theta(A_I)\le\sum_{d\in[D]}\beta^I_d$.
    Moreover, for every~$t\in I$, setting the coordinates of~$y^*(t)$ outside~$A_I$ to zero gives a vector in~$\cP_{A_I}$, so~$\sum_{j\in A_I}\theta_jy^*_j(t)\le H_\theta(A_I)$.
    Using~$p_j=\int_{r_j}^{C_j}y^*_j(t)\dd t$ once more, we obtain
    \begin{equation*}
        \sum_{j\in J}\theta_j p_j
        = \sum_{I\in\mathcal I}\int_I \sum_{j\in A_I} \theta_j y^*_j(t)\dd t
        \leq \sum_{I\in\mathcal I} \abs{I} \cdot H_\theta(A_I)
        \leq \sum_{I\in\mathcal I} \abs{I} \sum_{d\in[D]} \beta^I_d
        = \sum_{j\in J}\theta_jp_j.
    \end{equation*}
    Both inequalities therefore hold with equality.
    For the first one, this means that~$\sum_{j\in A_I}\theta_jy^*_j(t)=H_\theta(A_I)$ for every~$I\in\mathcal I$ and almost every~$t\in I$, which is the claimed identity, because~$A(t)=A_I$.
    At all times~$t$ outside these intervals, we have~$A(t)=\emptyset$, and both sides of the identity are zero.
\end{proof}

\section{Necessity of Support Submodularity}
\label{app:support-submodular-necessary}

In~\Cref{sec:support-submodular}, we showed that every support-submodular polytope admits a monotone covering $1$-bounded pricing scheme.
We now prove the converse using only arrivals.

\begin{theorem}
    \label{thm:support-submodular-necessary}
    If the class of all PSP instances with rate polytope~$\cP$ admits a monotone covering $1$-bounded pricing scheme, then~$\cP$ is support submodular.
\end{theorem}
\begin{proof}
    Fix such a pricing scheme and an arbitrary vector of target prices~$\theta\in\RR_{\ge0}^n$.
    To prove that~$H_\theta$ is submodular, it suffices to show that for every~$S\subseteq J$ and distinct~$i,j\in J\setminus S$, we have
    \begin{equation*}
        H_\theta(S\cup\{i,j\})+H_\theta(S)
        \leq H_\theta(S\cup\{i\})+H_\theta(S\cup\{j\}).
    \end{equation*}

    We choose the weights so that after all jobs in~$S\cup\{i,j\}$ have arrived, the scheme must assign each of them at least its target price.
    Ideally, we would give each arriving job its marginal value under~$H_\theta$ as its weight.
    Since weights must be positive, we first release jobs in~$S$ for which this marginal value is positive.

    Start with~$T=\emptyset$.
    As long as some~$k\in S\setminus T$ satisfies~$H_\theta(T\cup\{k\})>H_\theta(T)$, release~$k$ with weight
    \begin{equation*}
        w_k \coloneqq H_\theta(T\cup\{k\}) - H_\theta(T)
    \end{equation*}
    and add it to~$T$.
    Once no such job remains, fix~$\eps>0$ and give each~$k\in(S\setminus T)\cup\{i,j\}$ weight
    \begin{equation*}
        w_k \coloneqq H_\theta(T\cup\{k\}) - H_\theta(T)+\eps .
    \end{equation*}
    Here we measure all marginal values relative to the same set~$T$.
    In particular, every job in~$S\setminus T$ has weight~$\eps$.
    Release the jobs in~$S\setminus T$ in any order, followed by~$i$ and then~$j$.
    We postpone all processing and all other arrivals until after~$j$ arrives.

    Let~$\widehat\theta$ denote the prices assigned by the scheme immediately after~$j$ arrives.
    Every prefix~$P$ of the arrival sequence satisfies~$H_{\widehat\theta}(P)=w(P)$.
    Indeed, each nonempty prefix was the entire active set when its last job arrived, so coverage and $1$-boundedness made it tight.
    It stayed tight because prices could only decrease and coverage continued to hold.
    For each prefix~$P\subseteq T$, the weights also telescope to~$H_\theta(P)$, so
    \begin{equation*}
        H_{\widehat\theta}(P) = w(P) = H_\theta(P).
    \end{equation*}

    We claim that~$\widehat\theta$ and~$\theta$ agree on~$T$.
    Otherwise, let~$k$ be the first job in~$T$ on which they differ and let~$P$ be the prefix ending at~$k$.
    Since~$P\setminus\{k\}$ is also a prefix,
    \begin{equation*}
        H_{\widehat\theta}(P\setminus\{k\})
        = H_\theta(P\setminus\{k\})
        = w(P) - w_k
        < w(P).
    \end{equation*}
    Thus every maximizer on~$P$ under either price vector must serve~$k$ at a positive rate.
    Let~$y$ be a maximizer under the vector with the smaller price for~$k$.
    Since the two vectors agree on~$P\setminus\{k\}$, the priced rate of~$y$ under the other vector is
    \begin{equation*}
        w(P) + |\widehat\theta_k-\theta_k|\cdot y_k>w(P),
    \end{equation*}
    contradicting the fact that the maximum priced rate on~$P$ equals~$w(P)$ under both vectors.

    For each~$k\in(S\setminus T)\cup\{i,j\}$, coverage of~$T\cup\{k\}$ gives
    \begin{equation*}
        H_{\widehat\theta}(T\cup\{k\})
        \geq w(T)+w_k
        =H_\theta(T\cup\{k\})+\eps.
    \end{equation*}
    Since~$\widehat\theta$ and~$\theta$ agree on~$T$, this forces~$\widehat\theta_k>\theta_k$.
    Thus~$\widehat\theta_k\geq\theta_k$ for every active job~$k$.
    By monotonicity of the support value in the prices and tightness of the prefixes~$S$ and~$S\cup\{i,j\}$,
    \begin{align*}
        H_\theta(S\cup\{i,j\})+H_\theta(S)
        &\leq H_{\widehat\theta}(S\cup\{i,j\})+H_{\widehat\theta}(S)\\
        &=w(S\cup\{i,j\})+w(S)
        =w(S\cup\{i\})+w(S\cup\{j\}).
    \end{align*}
    For~$k\in\{i,j\}$, the choice of weights and~$T\subseteq S$ give
    \begin{equation*}
        w(S\cup\{k\})
        = H_\theta(T\cup\{k\}) + (|S\setminus T|+1)\eps
        \leq H_\theta(S\cup\{k\}) + (|S\setminus T|+1)\eps.
    \end{equation*}
    Combining these inequalities and letting~$\eps$ tend to zero proves the desired inequality.
\end{proof}

\section*{Acknowledgments}

SJ and AL were supported by the Deutsche Forschungsgemeinschaft (DFG, German Research Foundation) under Germany’s Excellence Strategy -- The Berlin Mathematics Research Center MATH$^+$ (EXC-2046/1, EXC-2046/2, project ID: 390685689).
BZ was supported by the Deutsche Forschungsgemeinschaft (DFG, German Research Foundation), project ID 517912373.

\section*{AI Methodology Statement}

The pricing framework and its analysis (\Cref{sec:framework}), the algorithm Capped Price Allocation (\Cref{sec:cpa}), the pricing schemes for a single machine (\Cref{sec:single-machine}), for support-submodular polytopes (\Cref{sec:support-submodular}), and for graph scheduling and sparse binary polytopes (\Cref{sec:sparse-binary}), and the analysis of known algorithms (\Cref{sec:known-algorithms}), are developed by us without the use of AI.

ChatGPT-Astra-6.2 found the results on RS-S (\Cref{sec:rs-s}), on PF-monotone and PF-submodular polytopes (\Cref{subsec:PF-submodular}), on general polytopes (\Cref{sec:general-polytopes}), and on intersections of polytopes (\Cref{sec:price-intersections}), the connection to online hypergraph matching~(\Cref{sec:sparse-binary}), and the lower bound construction of~\Cref{sec:speed-lower-bound}.
We modified and simplified many of the proofs found by these models.
ChatGPT-Astra-6.2/6.3, Claude Opus~5.5/5.6, and Claude Fable~5.2 assisted with writing parts of this paper, and Claude Opus~5.5/5.6 created the figures.
The authors have verified all results and proofs in this paper and take full responsibility for its content.

\begin{refcontext}[sorting=nyt] 
\printbibliography
\end{refcontext}

\end{document}